\documentclass[a4paper,onecolumn,unpublished,11pt]{quantumarticle}
\pdfoutput=1

\makeatletter
\@namedef{ver@lmodern.sty}{}
\makeatother

\usepackage[T1]{fontenc}
\usepackage{amsmath,amsthm}
\usepackage{XCharter}
\usepackage[charter]{newtxmath}

\usepackage{microtype}

\usepackage{xcolor}
\definecolor{accent}{HTML}{00598B}
 
\usepackage{hyperref}
\hypersetup{allcolors=accent}

\usepackage{silence}
\usepackage{caption}
\usepackage[caption=false]{subfig}

\usepackage[backend=biber,style=phys,biblabel=brackets,articletitle=true,sorting=none,eprint=true,url=false]{biblatex}
\AtEveryBibitem{\clearlist{language}}
\usepackage{tabularx}
\usepackage{slashed}
\usepackage{graphicx}
\usepackage[table]{colortbl}
\usepackage{physics}
\usepackage{tikz-cd}
\usetikzlibrary{decorations.pathreplacing}
\usepackage{multirow}
\usepackage{array}
\usepackage{enumitem}
\usepackage{booktabs}
\usepackage{hyphenat}
\usepackage{subfiles}
\usepackage{lineno}
\usepackage[british]{babel} 
\usepackage{csquotes}
\usepackage[capitalise]{cleveref}
\crefname{section}{Sec.}{Secs.}
\Crefname{section}{Section}{Sections}

\makeatletter
\patchcmd{\@maketitle}{\huge}{\huge\raggedright}{}{}
\makeatother

\graphicspath{{figs/}{}}

\newtheorem*{lemma*}{Lemma}

\theoremstyle{definition}

\newtheorem*{claim*}{Claim}

\newcommand{\conf}{\ensuremath{\operatorname{conf}}}

\newcommand{\mat}{\ensuremath{\operatorname{\mathfrak{mat}}}}
\newcommand{\eigval}{\ensuremath{\mathfrak{val}}}
\newcommand{\evec}{\ensuremath{\mathfrak{vec}}}
\newcommand{\permutations}{\ensuremath{\mathfrak{perm}}}

\newcommand{\diag}{\operatorname{diag}}

\newcommand{\im}{\operatorname{im}}

\newcommand{\R}{\ensuremath{\mathbb{R}}}
\newcommand{\C}{\ensuremath{\mathbb{C}}}
\newcommand{\Z}{\ensuremath{\mathbb{Z}}}
\newcommand{\N}{\ensuremath{\mathbb{N}}}
\newcommand{\bk}{\ensuremath{\mathbf{k}}}
\newcommand{\B}{\ensuremath{\mathbb{B}}}
\newcommand{\PB}{\ensuremath{\mathbb{PB}}}
\newcommand{\GL}{\ensuremath{\operatorname{GL}}}
\newcommand{\U}{\ensuremath{\operatorname{U}}}
\usepackage{dsfont}
\newcommand{\id}{\ensuremath{\mathds{1}}}
\newcommand{\sh}[1]{\ensuremath{\operatorname{sh}_{#1}}}

\newcommand{\nslice}[1]{\ensuremath{H^{\text{norm}}_{#1}}}

\makeatletter
\renewcommand*\section{\@startsection{section}{1}{\z@}%
  {-3.5ex \@plus -1ex \@minus -.2ex}{2.3ex \@plus.2ex}%
  {\normalfont\Large\sffamily\color{accent}}}
\renewcommand*\subsection{\@startsection{subsection}{2}{\z@}%
  {-3.25ex\@plus -1ex \@minus -.2ex}{1.5ex \@plus .2ex}%
  {\normalfont\large\sffamily\color{accent}}}
\makeatother

\begin{document}

\title{Stratification Topology\newline of Non-Hermitian Degeneracies:\newline A Universal Degree and Its Shadows}
\hypersetup{pdftitle={Stratification Topology
of Non-Hermitian Degeneracies:
A Universal Degree and Its Shadows}}

\author{J. Lukas K. König}
\orcid{0000-0002-1784-4619}
\email{lukas.k.konig@jyu.fi}
\affiliation{University of Jyväskylä, Jyväskylä, Finland}
\affiliation{Stockholm University, Stockholm, Sweden}
\thanks{contributed equally}
 
\author{Lukas Rødland}
\orcid{0000-0001-7065-5828}
\email{lukas.rodland@mpl.mpg.de}
\affiliation{Max Planck Institute for the Science of Light, Erlangen, Germany}
\affiliation{Stockholm University, Stockholm, Sweden}
\thanks{contributed equally}
 
\author{Marcus Stålhammar}
\orcid{0000-0003-4326-7293}
\email{marcus.backlund@physics.uu.se}
\affiliation{Institute of Theoretical Physics, Utrecht University, Princetonplein 5, Utrecht, The Netherlands}
\affiliation{Department of Physics and Astronomy, Uppsala University, Box 524, 75120 Uppsala, Sweden}
 
\maketitle
\hypersetup{pdftitle={Stratification Topology
of Non-Hermitian Degeneracies:
A Universal Degree and Its Shadows}}

\begin{abstract}
    Established topological methods classify twofold exceptional points (EP$2$s), but do not extend to the higher-order degeneracies that recent experiments realize at orders up to extensive in system size.
    Here, we construct topological invariants for all non-Hermitian degeneracies without symmetries, by refining the question of whether a gap closes to a hierarchy of Jordan types, the \emph{stratification}, which also includes previously unexplored degeneracies such as fragmented EPs.
    We show that every degeneracy, whatever its Jordan type, carries a \emph{universal degree}, an integer invariant that is stable under the addition of bands, conserved, and complete beyond EP$2$s, so that higher degeneracies occur in pairs that can annihilate if and only if the involved degrees cancel.
    This degree is witnessed by the \emph{shadows} that each degeneracy leaves in its less degenerate neighbourhood.
    Braids, Berry phases, and Chern numbers reappear as shadow invariants, and find their natural extensions, such as coloured braids and Berry phases quantized in fractions of $2\pi$.
    Their common origin relates and constrains such disparate invariants as the Berry phase and the Chern number of exceptional rings.
    It further yields non-abelian fusion rules: two EP$3$s of opposite degree can annihilate only by leaving behind a pair of bi-exceptional points, a process within reach of current experiments.
    We illustrate all results in explicit models with two, three, and four bands, and show how shadows make degeneracies such as EP$3$s detectable from the eigenvalues along a single loop, as routinely tracked in photonic, acoustic, and electrical experiments.
\end{abstract}

\setcounter{tocdepth}{2}
\tableofcontents

%\linenumbers

\section*{Introduction}
\addcontentsline{toc}{section}{Introduction}

\begin{figure}[tbp]
    \centering
    \includegraphics[width=\linewidth]{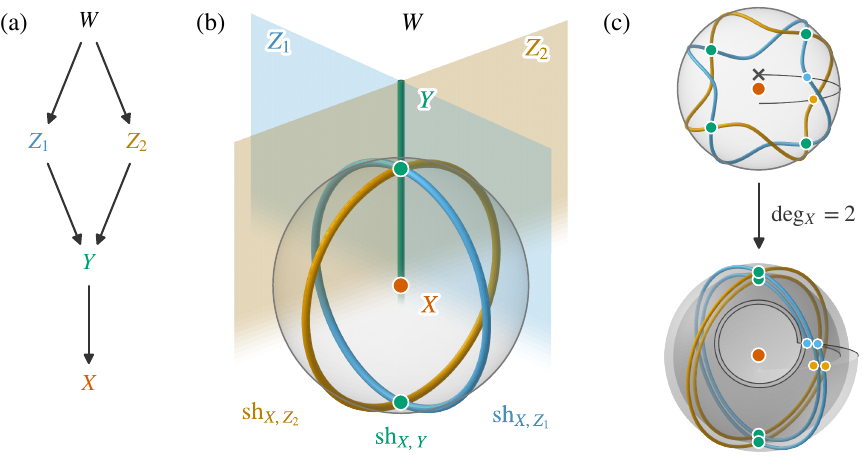}
\caption{Stratification topology.
Matrices of the same Jordan type form \emph{strata}, and more degenerate strata are surrounded by less degenerate ones. In this illustration, the neighbourhood of a point $X$ (red) is a line $Y$ (green), and two planes $Z_1$ and $Z_2$, all within the generic matrices $W$.
(a)~The corresponding stratification diagram, with arrows pointing towards deeper strata.
(b)~Every stratum $X$ carries a \emph{universal degree} $\deg_X\in\Z$, a conserved and stable homotopy invariant that counts how often a small sphere (grey) in the generic neighbourhood of a point of $X$ wraps around it.
\emph{Stratum invariants}, such as eigenvalue braids, Berry phases, and Chern numbers, are defined on individual strata, say $Y$.
They arise as \emph{shadow invariants}, sourced by deeper strata: the sphere around $X$ meets each surrounding stratum in a lower-dimensional \emph{shadow} of $X$, here the rings $\sh{X,Z_1}$ and $\sh{X,Z_2}$ and the poles $\sh{X,Y}$, on which these invariants detect $X$. This is treated in detail in \cref{sec:shadows}.
(c)~The shadows witness the degree.
Top: a sphere around a point with $\deg_X=2$ in the parameter space of a model, on which each shadow pulls back to a single closed curve. 
Bottom: its image in the generic neighbourhood winds twice around $X$, drawn slightly unfolded into two layers, illustrating $\deg_X=2$.
Each shadow is traversed twice, and its shadow invariants are doubled.
The blue and orange dots mark where the two ends of each curve meet.
In actual stratifications, all codimensions are even, so that spheres and shadows have higher dimensions than drawn here.}
    \label{fig:hero}
\end{figure}

Topology has become an organizing principle of band theory~\cite{hasanColloquiumTopologicalInsulators2010,qiTopologicalInsulatorsSuperconductors2011}.
Beyond classifying insulators, it explains why certain band crossings are robust: a Weyl point in three dimensions can be enclosed in a sphere on which the spectrum is gapped, and a nonzero Chern number on that sphere prevents any sufficiently small perturbation from removing the crossing~\cite{armitageWeylDiracSemimetals2018}.
In systems with gain and loss, with coupling to an environment, or with quasiparticles of finite lifetime, \emph{exceptional} band structures arise from non-Hermitian operators~\cite{bergholtzExceptionalTopologyNonHermitian2021,ashidaNonHermitianPhysics2020,dingNonHermitianTopologyExceptionalpoint2022}.
These operators may, e.g., be Hamiltonians, Liouvillians, or the dynamical matrices of classical systems.
Broadly, exceptional band structures are realized in photonic~\cite{miriExceptionalPointsOptics2019,ozdemirParityTimeSymmetry2019,zhenSpawningRingsExceptional2015,cerjanExperimentalRealizationWeyl2019} and acoustic~\cite{dingEmergenceCoalescenceTopological2016} settings, in open quantum systems~\cite{mingantiQuantumExceptionalPoints2019,naghilooQuantumStateTomography2019}, and in correlated materials~\cite{yoshidaNonHermitianPerspectiveBand2018,michishitaEquivalenceEffectiveNonHermitian2020}.
Such band structures host degeneracies with no Hermitian counterpart, the so-called \emph{exceptional points} (EPs), at which the eigenvectors coalesce along with the eigenvalues and the operator can no longer be diagonalized~\cite{katoPerturbationTheoryLinear1995,heissPhysicsExceptionalPoints2012}.

The most abundant EPs are twofold (EP$2$s), which occur at codimension two~\cite{heissPhysicsExceptionalPoints2012,bergholtzExceptionalTopologyNonHermitian2021}, i.e., generically as points in two-dimensional parameter spaces, curves in three dimensions, and so on.
The spectrum around them is singular: the complex energy splits as a square root of the perturbation, and the eigenvalues and eigenvectors exchange places along a loop that encircles the EP$2$~\cite{dopplerDynamicallyEncirclingExceptional2016,xuTopologicalEnergyTransfer2016}.
This exchange is the topological source of their robustness.
The winding of the eigenvalues around each other along such a loop is a topological invariant; in systems with more bands this becomes a braid of all eigenvalues~\cite{huKnotTopologyExceptional2022,wojcikEigenvalueTopologyNonHermitian2022,wangTopologicalComplexenergyBraiding2021,patilMeasuringKnotNonHermitian2022,huKnotsNonHermitianBloch2021}.
The traditional approach to band topology, K-theory, which underlies the periodic table of topological insulators and superconductors~\cite{schnyderClassificationTopologicalInsulators2008,kitaevPeriodicTableTopological2009,chiuClassificationTopologicalQuantum2016} and its non-Hermitian extension~\cite{gongTopologicalPhasesNonHermitian2018,kawabataSymmetryTopologyNonHermitian2019}, concerns invariants stable under the addition of trivial bands, and gives rise to abelian invariants exclusively.
Braids of three or more bands are non-abelian and therefore not captured, even though they determine the outcome of merging EPs, which depends on the path along which the EPs are brought together~\cite{patilMeasuringKnotNonHermitian2022,konigBraidprotectedTopologicalBand2023,wangObservationBraidProtectedUnpaired2026,guoExceptionalNonAbelianTopology2023}.
This is why homotopy theory has become the tool of choice for exceptional band topology~\cite{wojcikHomotopyCharacterizationNonHermitian2020,liHomotopicalCharacterizationNonHermitian2021,yangHomotopySymmetryNonHermitian2024}.
All EP$2$ homotopy invariants arise in the same way, by enclosing EP$2$s in a sphere on which the bands are separable~\cite{wojcikEigenvalueTopologyNonHermitian2022}, i.e., on which no two eigenvalues coincide: braids live on loops (one-spheres), the Chern numbers familiar from Weyl points on two-spheres around exceptional rings, and higher homotopy invariants on higher spheres.
The entire classification, which we review in \cref{sec:EP2Review}, rests on the existence of these spheres.

One would expect higher-order degeneracies to be out of reach: an $n$-fold degeneracy, at which $n$ eigenvalues coalesce, requires at least $2n-2$ tuning parameters.
Yet such degeneracies abound~\cite{dingEmergenceCoalescenceTopological2016,hodaeiEnhancedSensitivityHigherorder2017,xiaoEnhancedSensingNondegraded2019}: chiral symmetry, parity-time symmetry, pseudo-Hermiticity, and related symmetries halve the number of required parameters~\cite{mandalSymmetryHigherOrderExceptional2021,delplaceSymmetryProtectedMultifoldExceptional2021,sayyadRealizingExceptionalPoints2022,montagSymmetryinducedHigherorderExceptional2024,sayyadSymmetryprotectedExceptionalNodal2023,crippaFourthorderExceptionalPoints2021}, while coupling geometry can raise $n$ to the size of the system itself~\cite{zhongHierarchicalConstructionHigherOrder2020,arkhipovGeneratingHighorderQuantum2021,martinezalvarezNonHermitianRobustEdge2018,yangAnatomyHigherorderNonHermitian2025,zhangHigherOrderExceptionalPoint2026}.
Either way, the resulting degeneracies come not only as EP$n$s, at which a single eigenvector remains for $n$ involved bands, but also as so-called fragmented EPs (FEPs), at which several remain~\cite{bidFragmentedExceptionalPoints2025,wiersigHigherorderExceptionalPoints2025}; these are also known as multiblock~\cite{shiralievaMultiblockExceptionalPoints2026} or derogatory~\cite{sayyadCharacterizingAllNonHermitian2026,starkovConvertingNonHermitianDegeneracies2026} EPs.
The Jordan form makes this precise by arranging a degenerate eigenvalue into so-called Jordan blocks, one per remaining eigenvector.
The block sizes set the generic dispersion around such degeneracies~\cite{lidskiiPerturbationTheoryNonconjugate1966,sayyadCharacterizingAllNonHermitian2026,bidUniformResponseTheory2025}.
Beyond just whether the gap closes and how many bands meet, a degeneracy is thus characterized by these block sizes, its \emph{Jordan type}.

Unlike EP$2$s, however, stable higher degeneracies are never isolated.
Already an EP$3$ marks a cusp in a surface of less degenerate EP$2$s~\cite{arnoldMatricesDependingParameters1971,dingEmergenceCoalescenceTopological2016,tangExceptionalNexusHybrid2020}, so that no sphere around it is fully gapped.
Spheres of non-degenerate operators are then too large: they enclose the entire surface of EP$2$s and are thus blind to the presence or absence of EP$3$s on it.
Other existing invariants that do not require a fully gapped sphere are tied only to the two extremes of the Jordan type, diagonalizable degeneracies~\cite{iliasovTopologicalCharacterizationMultifold2026,sayyadProtectionAllNondefective2022,sayyadSymmetryprotectedExceptionalNodal2023} and EP$n$s~\cite{delplaceSymmetryProtectedMultifoldExceptional2021,yoshidaWindingTopologyMultifold2025,stalhammarAbelianSpectralTopology2025,hollerNonHermitianAdiabaticTransport2020}, and are hard to generalize beyond $n$-fold degeneracies in $n$-band models~\cite{iliasovTopologicalCharacterizationMultifold2026}.
FEPs are captured by none of them.

Here, we replace the binary question of whether the gap closes by the hierarchy of Jordan types, as illustrated in \cref{fig:hero}.
All operators of one Jordan type form a \emph{stratum}, and by constructing a directed graph of limits, we show how less degenerate strata surround every degeneracy (\cref{sec:stratification}).
We then introduce the \emph{universal degree}, an integer topological invariant defined in the same way for every stratum.
This generalizes the winding numbers of EP$2$s, EP$n$s, and diabolic points to every Jordan type, including FEPs.
We prove that it is stable under the addition of bands, and conserved as a global topological charge, so that degeneracies can only annihilate if their degrees cancel (\cref{sec:universal-degree}).
It thus also satisfies a Nielsen--Ninomiya-type fermion-doubling theorem; in Brillouin zones, all degeneracies occur in pairs of opposite degree.
We continue to present a second set of invariants, which live on the strata, and come in a rich variety of shapes, including
coloured braids, which on degenerate strata are non-abelian from four bands on, Berry phases quantized in units of $2\pi/\gcd(m_1,\dots,m_q)$, with $m_i$ the Jordan block sizes, and Chern numbers (\cref{sec:stratum-homotopy}).
Relating the two, we show that the stratum invariants are \emph{shadow invariants}: they are sourced by deeper strata, and around point degeneracies witness their universal degree on lower-dimensional loops and spheres (\cref{ssec:shadow-invariants}).
This allows us to relate different types of degeneracies, so that the annihilation of one type of degeneracy can require pair-creation of another type (\cref{ssec:different-sources}).
Two EP$3$s of opposite degree, for instance, may annihilate, but then have to leave behind a pair of bi-exceptional points, at which two distinct pairs of eigenvalues each form an EP$2$.
Even when the underlying source is hidden, the shadow picture allows us to relate entirely different invariants, which we show explicitly for the case of exceptional rings, where Berry phase and braid combined fix the parity of the Chern number on an enclosing sphere (\cref{ssec:same-source}).

Stratifying matrices by their degeneracy goes back to Arnold, who related the Berry cur\-va\-tu\-re of Hermitian matrices to the strata of degenerate ones~\cite{arnoldRemarksEigenvaluesEigenvectors1995}, and to Shapiro and Vainshtein, who studied the topology of these strata~\cite{shapiroStratificationHermitianMatrices1995}.
For Hermitian matrices, every Jordan block has size one, so that the stratification reduces to one by eigenvalue multiplicity alone, and in this setting the idea has recently been taken up again for band degeneracies.
There, the local geometry and global constraints of degeneracies have been worked out~\cite{kaufmannLocalModelsGlobal2020,frankMultifoldDegeneracyPoints2026}, and multifold nodes have been diagnosed through the lower degeneracies around them, by invariants on these loci and their linking~\cite{iliasovTopologicalCharacterizationMultifold2026}.
Non-Hermitian work has so far taken a local view of the hierarchy: degeneracies have been observed in up to three bands~\cite{huNonHermitianSwallowtailCatastrophe2023}, and the hierarchy at a single eigenvalue, including its pseudo-Hermitian refinement~\cite{starkovConvertingNonHermitianDegeneracies2026}, and the splitting exponents out of each of its strata~\cite{sayyadCharacterizingAllNonHermitian2026} have been charted.
By taking a stratified vantage point, our work brings all previously known non-Hermitian topological invariants in the absence of symmetries into a single framework:
the braids and Chern numbers around EP$2$s, the windings of EP$n$s and diabolic points, and the quantized Berry phases all appear as invariants of strata or as instances of the universal degree.

The same framework extends to every Jordan type, including FEPs, which no previous invariant captures, and shows how the topology of each stratum is sourced by the strata it surrounds.
This makes the protection of higher-order degeneracies measurable within the strata surrounding them, on loops and spheres of lower dimension than those that define their degree.
For instance, measuring the universal degree of an EP$3$ requires mapping a sphere around it in four parameters, as achieved in Ref.~\cite{patilMeasuringKnotNonHermitian2022}, whereas its shadow invariant, a coloured braid, requires only the eigenvalues along a single loop within the surrounding surface of EP$2$s, as tracked in existing experiments on eigenvalue braiding~\cite{wangTopologicalComplexenergyBraiding2021,patilMeasuringKnotNonHermitian2022,wangObservationBraidProtectedUnpaired2026}.
An FEP, whose degree requires a sphere in eight parameters, likewise leaves a braid along a loop of diabolic points, and a Berry phase quantized in units of $2\pi/3$ along a loop of EP$3$s.
The relations between strata, in turn, provide non-abelian fusion rules, i.e., they decide what remains when degeneracies merge, which brings the fusion of EP$3$s within reach of the same platforms.
Exceptional points are pursued for sensing, where higher orders enhance the response~\cite{hodaeiEnhancedSensitivityHigherorder2017,xiaoEnhancedSensingNondegraded2019}, and for mode switching~\cite{dopplerDynamicallyEncirclingExceptional2016,xuTopologicalEnergyTransfer2016}.
The stratification explains when degeneracies -- of any type -- are stable, how their protection can be detected, and how fusion rules govern their mergers.

\section{Established Homotopy Invariants and Their Limitations}
\label{sec:EP2Review}

We introduce the formalism and notation used in the remainder of this article by reviewing the homotopy classification of twofold exceptional points (EP$2$s).
We start from a Hermitian Weyl point (\cref{sec:ep2exam}), which a non-Hermitian perturbation inflates into an exceptional ring of EP$2$s (\cref{sec:ep2ring}).
We derive the homotopy invariants of two-level systems and show how they arise in this model (\cref{sec:ep2hom}).
We then show that this scheme reaches its limits at higher degeneracies, using the example of the EP$3$ (\cref{ssec:obstruction-ep3}).
We conclude by showing how the EP$3$ may nevertheless be detected from the surrounding surface of EP$2$s (\cref{sec:detecting-ep3-coloured-braid}), heralding our later, more general, results.

\subsection{Example: Weyl Point}
\label{sec:ep2exam}
A prototypical example of topologically robust gapless points can be found already in the Hermitian regime: Weyl points occur generically in three-dimensional Hermitian systems and are topologically protected by Chern numbers~\cite{armitageWeylDiracSemimetals2018}.
Locally, they are described by the minimal model
\begin{equation} \label{eq:WeylHam}
H_{\text{W}}(\bk) = k_x\sigma_x+k_y\sigma_y+k_z\sigma_z,
\end{equation}
where $\bk=(k_x,k_y,k_z)$ denotes system parameters, often a lattice momentum, and $\sigma_i$ are the Pauli matrices.

The gap closing at the point $\bk=\mathbf{0}$ is topologically protected for the following reason:
A parametric sphere around the origin maps to a sphere of gapped operators, and topological arguments show that this sphere can never be deformed to a point while moving only through gapped operators.
This is the role of topological invariants, e.g., a nonzero Chern number on spheres enclosing the parametric origin in \cref{eq:WeylHam} means that these spheres cannot be contracted without crossing a gap closing.
This topological statement is derived for operators in general and does not depend on the parametrization. 
We infer that this sphere encloses at least one gapless point in parameter space that persists under arbitrary deformations, which makes the origin robust.

In the language of homotopy theory, this means that the Weyl point is topologically classified by a $\pi_2$-invariant---it can be non-trivially enclosed by a two-sphere.
This is the homotopy constraint of lowest dimension:
The Weyl point does not split parameter space in two like a wall would, so there is no invariant stemming from \(\pi_0\).
Similarly, there are no circles (one-spheres) that can wind around the Weyl point in a non-trivial way: all circles in parameter space can be contracted to a point without coming close to the origin.
This observation corresponds to the absence of a topological $\pi_1$-invariant for Weyl points.

\subsection{Example: Exceptional Ring}
\label{sec:ep2ring}

\begin{figure}[htbp]
    \centering
    \includegraphics[width=0.75\linewidth]{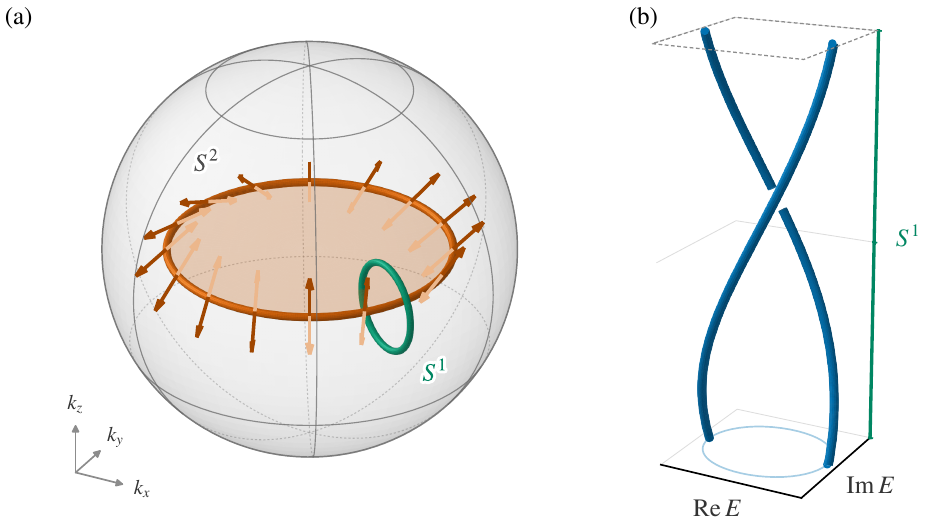}
    \caption{Established topological invariants.
    (a)~The exceptional ring (orange) of the operator given in \cref{eq:exceptionalRing} can be enclosed by a two-sphere $S^2$ (grey) that detects the Chern number.
    The frame of generalized eigenvectors (arrows) picks up a $\pi$ Berry phase along the exceptional ring.
    The ring can also be threaded by a small loop $S^1$ that detects the spectral winding. The Fermi disc (opaque orange) inside the ring is the region where $\mathrm{Re}(E) = 0$.
    (b)~The eigenvalues, seen as complex numbers varying along $S^1$ form the braid.}
    \label{fig:exceptional_ring}
\end{figure}

Moving into the non-Hermitian realm, the story becomes richer from a topological point of view.
The two-band model in \cref{eq:WeylHam} accesses three additional parametric directions, \(i\sigma_{x,y,z}\).
For illustration purposes of the topology it is sufficiently generic to keep two of these at zero, and consider
\begin{align}\label{eq:exceptionalRing}
    H_{\text{ER}}(\bk) = k_x\sigma_x + k_y \sigma_y + (k_z+i\epsilon)\sigma_z.
\end{align}
In this system, the Weyl point inflates into a ring of EP$2$s, defined by $k_x^2 + k_y^2 = \epsilon^2, k_z = 0$, as shown in \cref{fig:exceptional_ring}.
The exceptional ring may still be enclosed by a two-sphere and thus carries the same invariant as the parent Weyl point.
While we will begin our discussion with homotopy theory, where this is a nameless, integer-valued $\pi_2$-invariant, it remains possible to calculate this integer as a Chern number using cohomology theory.
We will therefore proceed to use this terminology here, and also for related invariants in higher-band systems.

The exceptional ring can furthermore be non-trivially linked with a circle, along which an additional topological invariant may be calculated.
The intuition behind this invariant is understood as follows. 
The disc bounded by the exceptional ring, defined by $k_x^2 + k_y^2 \leq \epsilon^2$, comprises a region where the real part of the eigenvalues of the operator in \cref{eq:exceptionalRing} vanish, commonly referred to as a (real) Fermi surface~\cite{yangFermionDoublingTheorems2021}.
A loop winding once around the exceptional ring will intersect the Fermi surface once, meaning that the real parts of the eigenvalues change sign when being tracked along this loop; the eigenvalues are interchanged, or \emph{braided}.
This is an example of the \emph{spectral winding} of non-Hermitian systems, where the complex eigenvalues can be braided among each other when moving around an EP.
Since this invariant is induced by the existence of topologically distinct one-spheres within the Brillouin zone, it corresponds to a $\pi_1$-invariant.

A third invariant lives on the exceptional ring itself.
There, the two eigenvectors coalesce, and are completed by a generalized eigenvector to a frame, which picks up a quantized Berry phase $\pi$ when transported once around the ring~\cite{hollerNonHermitianAdiabaticTransport2020} [\cref{fig:exceptional_ring}(a)].
Unlike the Chern number and the braid, which are measured on spheres and loops around the ring, this Berry phase is measured along it, within the EP$2$s, and how it relates to the other two invariants has not been understood.
We resolve this in \cref{ssec:same-source}.

\subsection{Topology of \texorpdfstring{EP$2$}{EP2}s: Homotopy Classification Scheme}
\label{sec:ep2hom}

The observations made above may be described within general classification schemes, where the invariants formally arise as homotopy classes in a common classification space~\cite{wojcikHomotopyCharacterizationNonHermitian2020,wojcikEigenvalueTopologyNonHermitian2022, huKnotTopologyExceptional2022, liHomotopicalCharacterizationNonHermitian2021}.
We now turn to review these classification schemes but refer the reader to, e.g., Refs.~\cite{wojcikHomotopyCharacterizationNonHermitian2020,wojcikEigenvalueTopologyNonHermitian2022, huKnotTopologyExceptional2022, liHomotopicalCharacterizationNonHermitian2021} for a complete and detailed treatment thereof.

Topologically classifying exceptional points is closely related to the classification of \emph{non-degenerate operators}.
We here refer to a operator as non-degenerate if and only if all its eigenvalues are non-degenerate within a given parameter space, something commonly referred to as the eigenvalues (bands) being separable~\cite{liHomotopicalCharacterizationNonHermitian2021}.
In the case of two bands, non-degenerate operators $H$ defined on a parameter space $P$ are continuous maps 
\begin{equation}
    H: P \to \mat(\lambda\mu): p\mapsto H(p), \nonumber
\end{equation}
where $\mat(\lambda\mu)$ denotes the space of $2\times2$ matrices with distinct eigenvalues.
The parameter space $P$ can, in principle, be any smooth space, but two sets of such spaces are of particular interest.
First, classifying maps from spheres $S^d$ leads to the so-called homotopy groups.
As spheres can be chosen to enclose degeneracies in a parameter space, this further corresponds to a classification of degeneracies.
Second, the torus $\mathbb T^d$ arises as the quasimomentum space in $d$-dimensional crystalline systems; classifying maps from tori amounts to classifying non-degenerate two-band Bloch Hamiltonians (i.e., Hamiltonians without EPs).
Our main interest here will be homotopy groups and the classification of degeneracies, and we thus focus on the former, deriving mainly homotopy groups.
We note that classifications of maps from tori and other spaces can be constructed from homotopy groups \cite{davisLectureNotesAlgebraic2001,hatcherAlgebraicTopology2002}.

The next step is to explicitly construct $\mat(\lambda\mu)$ as a topological space.
We begin by recalling that a non-degenerate operator can be diagonalized as
\begin{align}\label{eq:eigendecomp}
    H = V \mqty(E_1&0 \\ 0&E_2) V^{-1},
\end{align}
with $E_i\in\C$ the distinct eigenvalues of $H$, and $V\in\GL_2(\C)$ an invertible matrix  made up of the eigenvectors of $H$.
For fixed parameter value $p\in P$, the set of eigenvalues consists of two distinct complex points,
\begin{equation}
    \eigval := \{E_1,E_2|E_1\neq E_2\},
\end{equation}
also called the configuration space $\conf_2(\C)$.
To construct the eigenvector contribution, we note that \cref{eq:eigendecomp} does not give a unique representation of the operator; rescaling the eigenvectors by nonzero complex numbers, $(a_1,a_2)\in(\C^{\times})^2$, results in an equivalent representation. 
The corresponding gauge degree of freedom, specified by the transformation,
\begin{align}
    V\to V \begin{pmatrix}a_1&0\\0&a_2\end{pmatrix}, \quad \text{for }a_i\in \C^\times,
\end{align}
has to be quotiented out to recover uniqueness.
Taking this redundancy into account, the eigenvector part of $\mat(\lambda\mu)$ becomes 
\begin{align}
    \evec = \frac{\GL_2(\C)}{\left(\C^\times\right)^2}.
\end{align}

Finally, we note that interchanging a pair of eigenvalues and eigenvectors also leaves the representation of the operator unchanged.
Upon quotienting out the corresponding permutation degree of freedom, $S_2$, we conclude that the final form of the classification space reads
\begin{align}\label{eq:conf-EP2}
   \mat(\lambda\mu) = \frac{\eigval\times\evec}{S_2}.
\end{align}
Having constructed $\mat(\lambda\mu)$ as a quotient, we are ready to compute the homotopy groups describing the topological invariants of twofold exceptional points in two-band systems.

We start with the fundamental group $\pi_1\left[\mat(\lambda\mu)\right]$, for which we shorten the notation to $\pi_1(\lambda\mu)$. 
Following the works of Refs.~\cite{wojcikEigenvalueTopologyNonHermitian2022, huKnotTopologyExceptional2022, liHomotopicalCharacterizationNonHermitian2021}, we find that the only non-trivial contribution comes from the eigenvalues,
\begin{align}
    \pi_1(\lambda\mu) = \pi_1\left(\eigval/S_2\right) := \B_2,
\end{align}
where $\B_2$ denotes the braid group of two strands~\cite{artinTheorieZoepfe1925}.
This means that an EP is assigned a topological charge determined by how the eigenvalues braid upon encircling the EP.
Recalling the example in \cref{eq:exceptionalRing}, this is the formal description of the exchange of the two eigenvalues when tracked along a loop winding around the exceptional ring; see \cref{fig:exceptional_ring}.
In the case of two bands, the braiding group $\B_2\cong \Z$ is abelian, and the corresponding topological invariant is integer-valued.

The eigenvalue part of $\mat(\lambda\mu)$ does not contribute to the higher homotopy groups \cite{liHomotopicalCharacterizationNonHermitian2021}, and the second homotopy group is therefore given by
\begin{equation}
    \pi_2(\lambda\mu) = \pi_2(\evec) = \Z.
\end{equation}
That this group is $\Z$ becomes clear when noting that $\evec$ can deformation retract to $\U(2)/\U(1)^2$, which is the eigenvector space for the corresponding Hermitian system.
Consequently, the $\pi_2$-invariants of Hermitian and non-Hermitian non-degenerate operators coincide in two bands, and the classification in terms of Chern numbers carries over into the non-Hermitian realm.

We emphasize that the topological invariants not only classify the EPs but also provide information about what to expect when they are brought together.
Upon merging two EPs, the resulting topological invariant is the composition of the two individual invariants, and if it is trivial, the EPs annihilate.
For two bands, the invariants are integers and simply add up.
From three bands on, however, the braids are non-abelian: the invariant of an EP, measured from a fixed base point, changes by conjugation when the EP is moved around others, so that whether two EPs annihilate depends on the path along which they are brought together~\cite{patilMeasuringKnotNonHermitian2022,konigBraidprotectedTopologicalBand2023,wangObservationBraidProtectedUnpaired2026}, just as for non-abelian defects in ordered media~\cite{merminTopologicalTheoryDefects1979}.

Finally, we note that the above reasoning, specifically carried out for the case of two bands, generalizes in a straight-forward manner to an arbitrary number, $n$, of bands.
The corresponding classification space then takes the form
\begin{equation}
    \mat(\lambda\mu\nu\ldots) = \frac{\conf_n(\C) \times \frac{\GL_n(\C)}{(\C^\times)^n}}{S_n}.
\end{equation}
Also here, the only non-trivial contribution to the fundamental group comes from the eigenvalue part.
A notable difference is, however, that the fundamental group $\pi_1(\lambda\mu\nu\ldots)$ is given by $\B_n$, the braid group of $n$ strands, which in general is non-abelian (the exception being the above-mentioned $\B_2\cong\Z$).
For higher homotopy groups \(\pi_{j>1}\), only the eigenvector part contributes, and is homotopy equivalent to $\U(n)/\U(1)^n$, equalling the contribution in the Hermitian case. In particular, $\pi_3(\lambda\mu\nu\ldots)=\pi_3\left[\U(n)\right]=\Z$ for every $n\geq2$~\cite{liHomotopicalCharacterizationNonHermitian2021}.

\subsection{Obstruction at the \texorpdfstring{EP$3$}{EP3}}\label{ssec:obstruction-ep3} 

The established homotopy classification scheme of \cref{sec:ep2hom} does not extend beyond EP$2$s, as all higher degeneracies are screened off by a surrounding surface of lower ones.
For $n>2$, EP$n$s are non-isolated singularities, since they emerge as special submanifolds of EP$(n-1)$s.
We illustrate this for the simplest case, the EP$3$, by na\"ively generalizing the scheme in a minimal model.
An operator \(H\) with an EP$3$ at \(k_0\) in parameter space can be brought into the Jordan form
\begin{equation}
    H(k_0) = V J_3 V^{-1}, \qq{where} J_3 = \begin{pmatrix} 0&1&0\\0&0&1\\0&0&0 \end{pmatrix}
\end{equation} 
by a choice \(V\) of basis comprised of generalized eigenvectors, and ignoring its traceful part.
Similarly, in a neighbourhood of \(k_0\), there exists a basis in which this operator reads
\begin{align}
\label{eq:ArnoldNF}
    \nslice{\lambda^3}[k_0+(z_1,z_2)] = \mqty(
        0&1&0\\
        0&0&1\\
        z_1&z_2&0
    ),
\end{align}
known as Arnold's miniversal deformation~\cite{arnoldMatricesDependingParameters1971}, we call it the \emph{normal slice} of the EP$3$ and define it for all strata in \cref{sec:universal-degree}.
This normal slice is illustrated in \cref{fig:ep3}.
This form makes it apparent that EP$3$s are of codimension four; the EP$3$ emerges as the two complex variables $z_1$ and $z_2$ are simultaneously $0$, necessitating the tuning of $4$ real parameters.
 
However, the resultant of the characteristic polynomial reveals that this operator is not necessarily diagonalizable in the described neighbourhood:
whenever \(4z_2^3 = 27 z_1^2\), the operator is twofold degenerate.
Parametrizing solutions to this equation as
\begin{equation}
\label{eq:ep3-ep2-parametrization}
z_1 = 2 a^3,\quad z_2 = 3 a^2, \quad a\in\C,
\end{equation}
shows that every EP$3$ comprises a special point in a surface of EP$2$s.
A loop $|a|=\rho$ around this origin is where the surface meets a small three-sphere around the EP$3$; in the full normal slice, it is knotted into a trefoil [\cref{fig:ep3}(b)].
This knot has been measured experimentally, by mapping the EP$2$s on a three-sphere around an EP$3$~\cite{patilMeasuringKnotNonHermitian2022}.
This constitutes a geometric explanation for the failure of our previous approach: any parametric three-sphere enclosing an EP$3$ does consist \emph{mostly} of diagonalizable matrices, yet must necessarily intersect this surface of EP$2$s, as shown in \cref{fig:ep3}.
Therefore, conversely, spheres in the space of diagonalizable operators cannot enclose EP$3$s and can therefore not be used to assign a topological invariant to EP$3$s.
Algebraically, a threefold degeneracy requires a second constraint on the characteristic polynomial in addition to its vanishing resultant~\cite{yoshidaWindingTopologyMultifold2025}, so that an EP$3$ is always a special case of EP$2$s, and there is always a direction away from it along which a surface of EP$2$s extends.

One way around this obstruction is to replace the matrices on the sphere by Hermitian ones that remain gapped.
In Refs.~\cite{delplaceSymmetryProtectedMultifoldExceptional2021, yoshidaWindingTopologyMultifold2025,stalhammarAbelianSpectralTopology2025}, a topological invariant of EP$3$s, an integer degree, was defined in this way, by mapping their surroundings to a Hermitian Hamiltonian and using the well-known topology of the Hermitian system.
This method only works when the order of the exceptional points equals the number of bands.
It is therefore not known whether this degree remains stable when bands are added, nor how it extends to other types of degeneracies.

\subsection{Detecting the \texorpdfstring{EP$3$}{EP3}: Coloured Braids}\label{sec:detecting-ep3-coloured-braid}
 
The surface of EP$2$s itself offers a second way, which the minimal model of \cref{eq:ArnoldNF} makes explicit.
While the EP$3$ is hard to find from the space of non-degenerate matrices, it sticks out as a cuspidal point in the surface of EP$2$s.
In the parametrization of \cref{eq:ep3-ep2-parametrization}, the EP$3$ simply forms the origin in a surface of EP$2$s that is otherwise topologically equivalent to \(\C\).
It is therefore natural to expect a winding number of \(a\in\C\setminus\{0\}\) to detect this point.

Indeed, \cref{eq:ArnoldNF} makes apparent how this winding number can be obtained in practice:
on the surface parametrized by \cref{eq:ep3-ep2-parametrization}, its eigenvalues are simply \(-a,~-a,~\text{and}~2a\).
Hence, the abstract winding number of \(a\) around the origin corresponds directly to winding, or braiding, of the eigenvalues around each other, which constitutes the topological invariant of the EP$3$.
As a spectral invariant, this braid is a first hint that higher degeneracies carry invariants of the familiar kind too, which, to our knowledge, was not known before.

\begin{figure}[tbp]
    \centering
    \includegraphics[width=\linewidth]{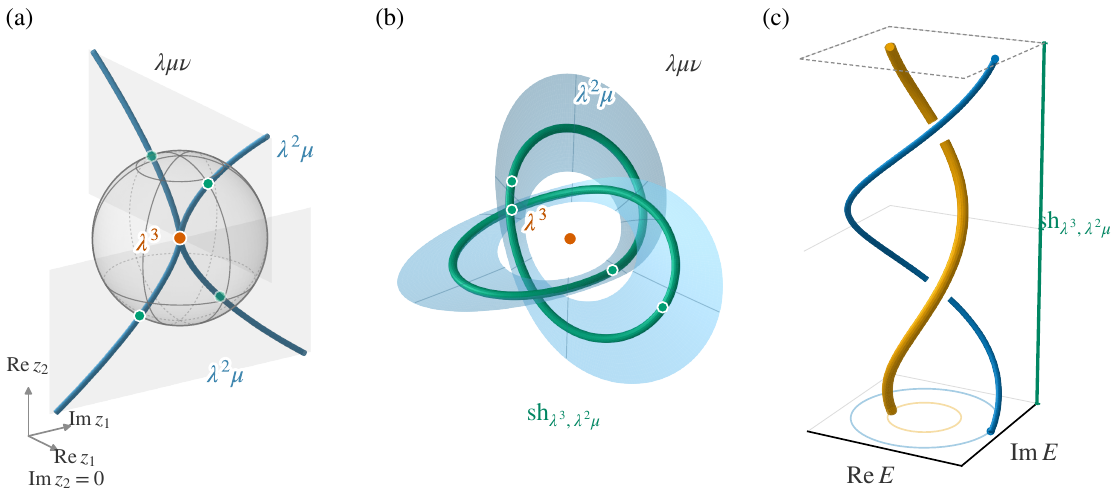}
    \caption{The EP$3$ and its shadow.
    (a)~A three-dimensional real slice, $\mathrm{Im}\,z_2=0$, of the normal slice $\nslice{\lambda^3}(z)$ of \cref{eq:ArnoldNF}.
    The EP$2$s (blue) form a cusp at the EP$3$ (red).
    Any sphere around the EP$3$ meets the EP$2$s, in this slice in four points (green), so that no sphere around an EP$3$ is gapped.
    (b)~The EP$2$ surface of \cref{eq:ep3-ep2-parametrization} in the full normal slice, shown on an annulus of radii $|a|$, with each small three-sphere $|z|=r$ projected stereographically.
    Its intersection with one such sphere (green), forms the loop $|a|=\rho$ (identified in \cref{sec:shadows} as the shadow of the EP$3$), knotted into a trefoil, which pierces the real slice of (a) in the four marked points.
    (c)~Along the shadow, the eigenvalues $-a$ (twofold, orange) and $2a$ (blue) wind once around each other.
    This full twist is the simplest braid in $\B_{(1,1)}$, as the forbidden single exchange would end with the two colours swapped.}
    \label{fig:ep3}
\end{figure}

This invariant is reminiscent of the winding of eigenvalues around an EP$2$, as discussed in \cref{sec:EP2Review}.
Just as along a loop of non-degenerate matrices, two eigenvalues can wind around each other, protecting an EP$2$ in the loop's interior, so are the eigenvalues along a loop of twofold degenerate matrices free to wind around a third eigenvalue, protecting an enclosed EP$3$.
Intuitively, the EP$2$ surface resembles an effective non-Hermitian two-band model, in which the EP$3$s are the degeneracies of the two effective bands.
A caveat of this intuition is that one of the bands is twofold degenerate and can thus be distinguished from the other.
A single exchange of eigenvalues is therefore impossible, as it would connect a doubly degenerate band to a single one along a loop.
The simplest winding is a double exchange, as illustrated in \cref{fig:ep3}.
This distinction between different strands is captured in the so-called \emph{coloured braid group}, in which strands of different colour may not be permuted at the end of a given braid.
We denote the coloured braid group in which $n_i$ strands share colour $i$ as \(\B_{(n_1,\ldots)}\).%
\footnote{\(\B_{(n)}=\B_n\) is the ordinary braid group, and \(\B_{(1,1,\ldots)}=\PB_n\) the pure braid group, where each strand returns to its original position.}
This braid also reflects the degree of the EP$3$: around an EP$3$ of degree two, which under generic perturbation splits into two EP$3$s, the eigenvalues wind twice around each other.
In \cref{subsec:local}, we introduce a generalization of this degree to every Jordan type, the universal degree, which is stable by construction.
We show in \cref{sec:shadows} that braids like this one witness it in general, which makes the braid the first instance of what we call a shadow invariant.

Having exemplified the source of the difficulties in classifying EP$n$s through the case of EP$3$s, for which we have also provided an intuitive solution, we now set up a framework for the general case.

\section{Stratification}
\label{sec:stratification}
The EP$3$ of \cref{ssec:obstruction-ep3} is surrounded by a surface of EP$2$s, which obstructs the established invariants but also carries a new one.
To characterize any degeneracy, it is therefore necessary to understand the (generally less degenerate) neighbourhood.
We approach this by classifying matrices into \emph{strata} based on their degeneracy structure, or Jordan type, and understanding how the different strata relate to each other.
In \cref{ssec:jordan-strata}, we sort matrices by their Jordan type (non-degenerate, EP$2$, diabolic, etc.) into strata.
We find that the codimension of a stratum alone does not determine which strata surround it.
We resolve this in \cref{ssec:connecting-strata} by constructing connecting arrows between strata from two classes of limits, block-reshaping and eigenvalue-merging.
We illustrate the resulting stratification diagrams for up to four bands in \cref{sec:low-band-stratification}.
These diagrams are the framework within which we construct topological invariants in \cref{sec:topology}.

\subsection{Jordan Strata}
\label{ssec:jordan-strata}

To understand how different degeneracy structures enclose each other, as in the case of EP$2$s around EP$3$s, we begin by listing out all possible such structures.

The natural starting point to do this is the Jordan form: by an appropriate choice of basis built from generalized eigenvectors, any matrix $H$ can be written in Jordan form,
\begin{equation}\label{eq:JordanForm}
    H = V 
    \left[
    J_{n_1}(\lambda_1) \oplus\dots\oplus J_{n_p}(\lambda_p) 
    \right]V^{-1},
    \qq{where}
    J_n(\lambda) = \underbrace{ \mqty(
        \lambda&1&&0\\
        & \lambda & 1&\\
        0&&\ddots&\ddots
    ) }_{n\times n}.
\end{equation}
We denote all matrices of a particular Jordan type by \(\mat(\lambda_1^{n_1}\ldots\lambda_p^{n_p})\), which generalizes the previous definition of non-degenerate matrices \(\mat(\lambda\mu\ldots)\) to also include eigenvalue degeneracies.
Since every matrix allows a Jordan form, the space of all matrices splits neatly into different \emph{strata} \(\mat(\lambda^n\ldots)\).
This is known as the \emph{Jordan stratification} or \emph{Segre stratification}, and provides a natural generalization of the characterization of EP$3$s outlined in \cref{sec:detecting-ep3-coloured-braid}.
Note that the labels $\lambda$ etc. do not denote a fixed complex value: a stratum contains matrices of a fixed Jordan type with arbitrary eigenvalues.
In what follows, we drop $\mat$ whenever no confusion can arise, writing, e.g., $\lambda^2\mu$ for the stratum $\mat(\lambda^2\mu)$, or $\pi_d(\lambda^2\mu)$ for its homotopy groups. 

As mentioned in the introduction, these different strata appear under a host of names in the literature.
Strata with one non-trivial block \(\lambda^{n}\) are the usual exceptional points; called higher-order or multifold for $n > 2$.
Strata with multiple Jordan blocks of the same eigenvalue, e.g. \(\lambda^n\lambda^m\), are called fragmented, 
multiblock, or 
derogatory. 
The special case where all Jordan blocks are of size one, leaving the matrix diagonalizable, is sometimes called diabolic or non-defective EPs~\cite{sayyadSymmetryprotectedExceptionalNodal2023}.
Lastly, degeneracies with non-trivial blocks at different eigenvalues, e.g., \(\lambda^n\mu^m\), have no established name so far; we refer to the simplest case, \(\lambda^2\mu^2\), with an EP$2$ at each of two distinct eigenvalues, as bi-exceptional points.
In this manuscript we mainly use the Jordan type itself to refer to these various cases, as a unified description that avoids confusion.

To see how this formalism is used in practice, we begin by considering the two-band case studied in \cref{sec:EP2Review}.
$2\times 2$ matrices may take three different Jordan types: the non-degenerate case $\lambda\mu$, and the two different degenerate cases $\lambda^2$ and $\lambda\lambda$, where the former accounts for EP$2$s, while the latter includes the conventional diagonalizable diabolic points known from the Hermitian regime.
Notably, and very similar to EP$3$s in three-band systems, these emerge as special points on surrounding surfaces of EP$2$s.

The three-band case is somewhat more involved.
In this case, there are six Jordan types. 
Adding to non-degenerate matrices, $\lambda\mu\nu$, there exist both twofold and threefold EPs, given by the spaces $\lambda^2\mu$ and $\lambda^3$, respectively. 
Similarly, $\lambda\lambda\mu$ and $\lambda\lambda\lambda$ account for diabolic and 3-diabolic points, i.e., Hermitian-like twofold and threefold degeneracies, respectively.
Finally, stratum $\lambda^2\lambda$ is the first example of a FEP, where a Jordan block of size two and of size one occur at the same degenerate eigenvalue.

The enumeration of strata suffices to classify any matrix, e.g., an operator at a single point in parameter space, by its Jordan type.
However, it alone does not indicate how these points or strata enclose and surround each other.
This becomes apparent when considering the low-band examples of the preceding sections, where the Jordan form can change discontinuously, e.g., when tuning away from an EP$2$.
To this end, the codimension
\begin{equation}\label{eq:codim}
    c(\text{strat}) 
    = \sum_{\text{eigenvalues } \lambda} 2\left(\sum_{k=0}     (2k+1) n_k -1 \right),
\end{equation}
of a stratum \(\lambda^{n_0}\lambda^{n_1}\ldots\), with block sizes \(n_j\) sorted descending per eigenvalue, provides a first hint.
In a generic parameter space, one must tune $c(\text{strat})$ real parameters to run into the stratum considered.
In our examples, more generic strata surround less generic ones, indeed the converse would be nonsensical.
The EP$3$, for example, occurs with codimension four. 
The surrounding EP$2$s are the only stratum that occurs with codimension two (in any number of bands).
Both strata are in turn surrounded by non-degenerate matrices with codimension zero.

However, this codimension argument is incomplete; diabolic points (in stratum \(\lambda\lambda\mu\)) occur at codimension six but no EP$3$s are in their neighbourhood even though, at codimension four, they are more generic.
The reason is that, at a diabolic point, there is a finite gap between the degenerate eigenvalues \(\lambda\lambda\) and the third band \(\mu\). 
This gap remains finite when perturbing away from such a point, mandating the absence of EP$3$s.
We call these two strata \emph{incomparable}, since neither bounds the other.
We now address this complication, resolving the relations between different strata.

\subsection{Connecting Strata}
\label{ssec:connecting-strata}

The topologically natural way to approach the question how different strata bound each other is by considering the closure of the strata, which we here primarily address in terms of limit points.
The preceding example in \cref{eq:ArnoldNF} is an example of this line of thought; 
an EP$3$ surrounded by the space of EP$2$s is, in other words, \(\lambda^3\) occurring as a limit point of \(\lambda^2\mu\).
We denote this as \(\lambda^2\mu \to \lambda^3\), resembling the underlying limit.
The goal of this section is then to construct all of these arrow relations, which we term the Jordan stratification diagram, the directed graph made from all strata and their connecting arrows.

This is simplified by the transitivity of the limit property (\(a\to b\to c \implies a\to c\)).
We therefore only need to construct a minimal skeleton of the diagram, from which all other arrows follow.
Only two classes of arrows turn out to be necessary for these skeleta.

We term the first class the \emph{block-reshaping} arrows.
It concerns operations in which distinct eigenvalues are kept separate, but where the Jordan blocks within an eigenvalue are reshaped.
That means the algebraic multiplicities are unaffected, while the geometric structure, e.g., geometric multiplicity, changes.
For these arrows, we may constrain our analysis to the subspace of a single eigenvalue and keep it at a fixed value \(\lambda\in\C\) throughout the procedure.
The simplest example of this class is the limit
\begin{equation}
\label{eq:to-diagonal}
    \mqty(\lambda&\epsilon\\0&\lambda) \overset{\epsilon\to0}{\to} \mqty (\lambda& 0 \\ 0 & \lambda),
\end{equation}
where a Jordan block of size two splits into two size-one blocks, representing \(\lambda^2 \to \lambda\lambda\).
This intuition generalizes in a straight-forward manner to also include arrows of the form \(\lambda^{n+m} \to \lambda^n\lambda^m\).

The full constraint, which we discuss in \cref{app:weyr} in more detail, is that for every number $k\in\N$, the $k$ largest Jordan block sizes taken together cannot increase.
In other words, Jordan block size can only even out by passing size from larger blocks to smaller (or new) blocks.
This captures also more complicated allowed eigenvector manoeuvres such as \(\lambda^3\lambda \to \lambda^2\lambda^2\) that go beyond the breaking of Jordan blocks.

The second class, \emph{eigenvalue-merging} arrows, concerns changes in the algebraic multiplicities.
While more than two eigenvalues can merge in a limit, the skeleton is made up of pairwise convergence.
The simplest example is the limit
\begin{equation} \label{eq:toJordan}
    \mqty(\lambda&1\\0&\mu) \overset{\mu\to\lambda}{\to} \mqty (\lambda& 1 \\ 0 & \lambda),
\end{equation}
merging two size-one blocks at different eigenvalues to a single size-two block, representing \(\lambda\mu\to\lambda^2\).
This intuition generalizes to also include arrows of the form \(\lambda^n\mu^m\to\lambda^{n+m}\).

For the full stratification diagram skeleton, we only need one such arrow per pair of merging eigenvalues:
Since the other class -- block-reshaping arrows -- decreases the size of the large Jordan blocks, the arrows relevant under eigenvalue merging are those that lead to the largest blocks.
These consist of pairwise mergers of each eigenvalue's $k$-th largest block.

\subsection{Low-Band Stratification}
\label{sec:low-band-stratification}
 
Using the minimal considerations of \cref{eq:to-diagonal,eq:toJordan}, we find the two- and three-band stratification diagrams
\begin{equation}
\label{eq:ThreeBandStrat}
\begin{tikzcd}
	{\lambda\mu} \\
	 {\lambda^2} &
	 {\lambda\lambda}
	\arrow[from=1-1, to=2-1]
	\arrow[from=2-1, to=2-2]
\end{tikzcd}
\qq{and}
\begin{tikzcd}
    {\lambda\mu\nu} \\ {\lambda^2\mu} &{\lambda\lambda\mu} \\
    {\lambda^3}& 
    {\lambda^2\lambda}&
    {\lambda\lambda\lambda.}
	\arrow[from=1-1, to=2-1]
	\arrow[from=2-1, to=2-2]
	\arrow[from=2-1, to=3-1]
	\arrow[from=2-2, to=3-2]
	\arrow[from=3-1, to=3-2]
	\arrow[from=3-2, to=3-3]
\end{tikzcd}
\end{equation}
We show block-reshaping arrows and eigenvalue-merging arrows horizontally and vertically, respectively.
 
The first two rows of the three-band diagram, $\lambda\mu\nu\to\lambda^2\mu\to\lambda\lambda\mu$, reproduce the two-band diagram, with a separate simple eigenvalue added to every stratum.
This holds generally: adding a separate simple eigenvalue, $X\mapsto X\mu$, embeds the $n$-band diagram into the $(n+1)$-band one, preserving codimensions and arrows, since a simple eigenvalue does not contribute to the codimension in \cref{eq:codim}, and limits can be taken with $\mu$ held apart.
The aforementioned obstruction \(\lambda^3 \not\to \lambda\lambda\mu\), which is not obvious from codimension arguments, is the only incomparable pair in the diagram.
 
We note that reversing the arrows in the stratification diagram gives a diagram of perturbations:
an arrow from $X$ to $Y$ means that a matrix of type $X$ can be obtained from an infinitesimal perturbation of a matrix of type $Y$.
This echoes the fact that higher degenerate Jordan types are generically unstable; a generic small perturbation will move the matrix backwards up the diagram. 
To understand how the stratification diagrams are built up, one may equivalently consider how small perturbations of a matrix can change its Jordan type \cite{markusChangeJordanStructure1983,denboerSemistabilitySumsPartial1980, klimenkoInformalIntroductionPerturbations2014}.
As we discuss in \cref{app:strata}, the strata are homogeneous, meaning that they, and perturbations around them, look the same everywhere.
We use this in the next section to derive topological invariants.

The number of distinct strata, and hence of possible types of degeneracies, grows quickly with the addition of bands. 
The diagram for four-band systems reads
\begin{equation}
\label{eq:fourbandstrat}
\begin{tikzcd}[column sep=small, row sep=small]
	{\lambda\mu\nu\rho} \\
	{\lambda^2\mu\nu} && {\lambda\lambda\mu\nu} \\
	{\lambda^3\mu} && {\lambda^2\lambda\mu} &&&&& {\lambda\lambda\lambda\mu} \\
	& {\lambda^2\mu^2} && {\lambda^2\mu\mu} && {\lambda\lambda\mu\mu} \\
	{\lambda^4} && {\lambda^3\lambda} && & {\lambda^2\lambda^2} && {\lambda^2\lambda\lambda} & {\lambda\lambda\lambda\lambda.}
	\arrow[from=1-1, to=2-1]
	\arrow[from=2-1, to=2-3]
	\arrow[from=2-1, to=3-1]
	\arrow[from=2-1, to=4-2]
	\arrow[from=2-3, to=3-3]
	\arrow[from=2-3, to=4-4]
	\arrow[from=3-1, to=3-3]
	\arrow[from=3-3, to=3-8]
	\arrow[from=3-1, to=5-1]
	\arrow[from=3-3, to=5-3]
	\arrow[from=3-8, to=5-8]
	\arrow[from=4-2, to=4-4]
	\arrow[from=4-4, to=4-6]
	\arrow[from=4-2, to=5-1]
	\arrow[from=4-4, to=5-3]
	\arrow[from=4-6, to=5-6]
	\arrow[from=5-1, to=5-3]
	\arrow[from=5-3, to=5-6]
	\arrow[from=5-6, to=5-8]
	\arrow[from=5-8, to=5-9]
\end{tikzcd}
\end{equation}
It is worth noting that many of the new types of degeneracies that show up with the addition of more bands are of high codimension, meaning that a high-dimensional parameter space is necessary for their emergence, unless symmetries or similar constraints lower their codimension.
Of the strata that do not arise from three bands as $X\mu$, only the bi-exceptional points, $\lambda^2\mu^2$, and the EP$4$s, $\lambda^4$, of codimension four and six, occur generically in models with fewer than eight parameters.
The codimensions of all four-band strata are listed in \cref{tab:4band-invariants}.

\section{Topology I: Invariants}
\label{sec:topology}

In \cref{sec:EP2Review}, we classified EP$2$s by the simple procedure of surrounding a degeneracy by a sphere in parameter space, and considering whether the model on this sphere can be deformed to a point without closing the gap.
We then found an obstruction to this procedure for EP$3$s, namely that every sphere around an EP$3$ meets EP$2$s.
At these EP$2$s, eigenvalues and eigenvectors coalesce, so that invariants built from eigenvectors, such as the Berry phase, are not defined on the whole sphere.

In \cref{sec:universal-degree}, we therefore keep the procedure of an enclosing sphere, but avoid the eigenvector obstruction by working in the normal slice.
We find a complete and stable integer invariant for every Jordan type, which protects it in generic families, and which we therefore call the universal degree.
\Cref{sec:detecting-ep3-coloured-braid} also contains a hint at an alternative approach, namely that around an EP$3$ the eigenvalues form pure braids along the surface of EP$2$s.
Following this hint, we determine in \cref{sec:stratum-homotopy} the invariants of individual strata, and find eigenvalue braids, quantized Berry phases, and Chern numbers.

\subsection{A Universal Degree Invariant}
\label{sec:universal-degree}

Beyond EP$2$s, no sphere around a degeneracy in a stratum $X$ is gapped, as it must intersect with the surrounding, less degenerate, strata (recall the case of EP$3$s in \cref{ssec:obstruction-ep3}).
This means that the Jordan form and eigenvector behaviour are ill-conditioned on this sphere, as different Jordan types coexist in any neighbourhood.
Nevertheless, we find an integer invariant protecting the degeneracy.
Though this holds for each starting point $X$, we begin with the established case of the EP$3$.
Up to similarity and a common shift of the eigenvalues, every matrix near an EP$3$ takes the form of the normal slice \cref{eq:ArnoldNF}, with the EP$3$ at the origin of $(z_1,z_2)\in\C^2$.
A sphere around the EP$3$ in parameter space thus becomes a three-sphere in four-dimensional $\C^2\setminus\{0\}\cong \R^4\setminus\{0\}$.
This space can be retracted to the unit sphere, \(\R^4\setminus\{0\}\simeq S^3\), for which it is known that there are \(\Z\) many distinct ways of mapping three-spheres into the space, indexed by an integer \emph{degree} or wrapping number.
We now show that a similar argument holds for arbitrary strata $X$, that this is stable to the addition of further bands, and that the integer invariant is a global feature rather than just emerging locally around a degeneracy.

\subsubsection{Local: Normal Slices}\label{subsec:local}
The normal slice of the EP$3$~\cref{eq:ArnoldNF} generalizes to every stratum.
For any stratum $X$ with codimension $c$ [recall \cref{eq:codim}], the normal slice is a matrix model $\nslice{X}(z)$ with parameter space \(z\in\C^{c/2}\cong\R^c\), that describes generic perturbations away from $X$: it lies in stratum $X$ at the origin, and is less degenerate everywhere else.
These models can be constructed for any matrix by dropping, from its miniversal deformation~\cite{arnoldMatricesDependingParameters1971}, those parameters that merely shift the distinct eigenvalues.
The normal slice of an EP$n$ (stratum $\lambda^n$, codimension $c=2n-2$) is the companion form
\begin{equation}
\label{eq:nslice-epn-generic}
    \nslice{\lambda^n}(z)=\mqty(
    &\ddots&&
    \\
    &\ddots&1&
    \\
    &&0&1
    \\
    \ldots&z_{n-2}&z_{n-1}&0)
\end{equation}
that generalizes \cref{eq:ArnoldNF}, whose last row holds the $n-1$ non-trivial complex coefficients of the characteristic polynomial.
At the opposite extreme, the normal slice of an $n$-diabolic point (stratum $\lambda\lambda\lambda\ldots$, codimension $2n^2-2$) is the full traceless part of the matrix. 
That is, for two bands
\begin{equation}
\label{eq:DPslice}
    \nslice{\lambda\lambda}=\mqty(z_1&z_2\\z_3&-z_1) \qq{with} z=(z_1, z_2, z_3)\in\C^3
\end{equation}
is the normal slice for the $2$-diabolic point.
This can be equivalently expressed in terms of three complex Pauli components $\mathbf{d}\in\C^3$ and generalizes to the eight Gell-Mann components around the $3$-diabolic point.
To our knowledge, invariants were previously known only at these two extremes~\cite{delplaceSymmetryProtectedMultifoldExceptional2021,yoshidaWindingTopologyMultifold2025,yoshidaNonlinearFrequencyMomentumTopology2026,stalhammarAbelianSpectralTopology2025,iliasovTopologicalCharacterizationMultifold2026,sayyadProtectionAllNondefective2022,sayyadSymmetryprotectedExceptionalNodal2023}.
Between them lie the FEPs, the simplest being $\lambda^2\lambda$ at codimension $c=8$, with normal slice
\begin{equation}\label{eq:FEPslice}
    \nslice{\lambda^2\lambda}(z) = 
    \mqty(
        0   & 1   & 0\\
        z_1 & z_2 & z_3\\
        z_4 & 0   & -z_2
    ),
    \qquad z=(z_1,z_2,z_3,z_4)\in\C^4
\end{equation}
in three bands.

Since all points of a stratum look alike (see \cref{app:strata} for a detailed explanation), the normal slice captures any point of $X$.
As for the EP$3$, we remove the origin and retract the remainder onto the unit sphere $S^{c-1}$, whose maps from $(c-1)$-spheres are again classified by an integer degree.
Because the underlying space really is $\C^{c/2}$, there is a natural choice of sign for this invariant.
In more general models, degeneracies of type $X$ may occur at isolated points of a $c$-dimensional parameter space or as extended loci of codimension $c$.
In either case, after projecting out the directions along $X$, a small $(c-1)$-sphere around a point of the degeneracy, taken in the $c$ directions normal to it for an extended degeneracy, maps into the punctured normal slice, and the degree of this map is the universal degree of the degeneracy.

The universal degree can be computed as a generalized solid angle.
Writing $z=(z_1,\dots,z_{c/2})$ for the complex coordinates of the normal slice of some $X$, it is given by the integral
\begin{equation}\label{eq:degreeIntegral}
    \deg_X = \oint_{S^{c-1}} \omega\left[z(\bk)\right]
\end{equation}
over a small sphere around the degeneracy in parameter space, along which $z(\bk)$ are the slice coordinates of the family.
Here, the integrand is the form
\begin{equation}\label{eq:BochnerMartinelli}
    \omega = \frac{(c/2-1)!}{(2\pi i)^{c/2}}\,
    \frac{1}{\abs{z}^{c}}
    \sum_{j=1}^{c/2} \bar z_j\,\dd z_j\wedge\bigwedge_{k\neq j}\big(\dd\bar z_k\wedge\dd z_k\big)
\end{equation}
with $\bar z$ denoting the complex conjugate of $z$.
This form is closed away from the origin, reduces to the volume form on the unit sphere, normalized to a total solid angle of one. 
Notably, the integrand depends only on the slice coordinates, since neither the Jordan form nor the eigenvectors, which are ill-conditioned on the sphere, enter the computation.

For the case of an EP$2$, with $c=2$, the integrand \cref{eq:BochnerMartinelli} can be written as $\dd z/(2\pi i z)$, and the universal degree reduces to the familiar winding number.
For the case of an EP$3$, with codimension $c=4$, it reads $\omega = \dd z_1\wedge\dd z_2\wedge\big(\bar z_2\,\dd\bar z_1 - \bar z_1\,\dd\bar z_2\big)/\big(4\pi^2\abs{z}^4\big)$, and on the normal slice $\nslice{\lambda^3}$ of \cref{eq:ArnoldNF}, an integral on a sphere around the origin gives $1$.

For an EP$n$ in $n$ bands, the slice coordinates can be read off as the coefficients of the characteristic polynomial, and no diagonalization is required at all. 
The universal degree then reproduces the known winding numbers of EP$n$s, obtained as windings of the polynomial's resultants, or equivalently by mapping the surroundings of the EP$n$ to a Hermitian problem~\cite{delplaceSymmetryProtectedMultifoldExceptional2021,yoshidaWindingTopologyMultifold2025,stalhammarAbelianSpectralTopology2025}.

This latter mapping extends to every Jordan type, and expresses the universal degree as the winding number of a chiral Hermitian matrix.
Given $c$ mutually anticommuting Hermitian matrices $\Gamma_1,\dots,\Gamma_c$ with $\Gamma_\mu^2=\id$, the slice coordinates define
\begin{equation}\label{eq:auxHamiltonian}
    \mathcal{H}^{\text{aux}}(z) = \sum_{j=1}^{c/2}\left(\Re z_j\,\Gamma_{2j-1}+\Im z_j\,\Gamma_{2j}\right).
\end{equation}
Since $\mathcal{H}^{\text{aux}}(z)$ anticommutes with the product of all $\Gamma_\mu$, and squares to
$\big(\mathcal{H}^{\text{aux}}\big)^2=|z|^2\id$, it is gapped and chiral away from the origin, i.e., a class AIII Hamiltonian on the $(c-1)$-sphere, in odd dimension, classified by the winding number
\begin{equation}\label{eq:chiralWinding}
    W = -\frac{(c/2-1)!}{(c-1)!}\left(\frac{i}{2\pi}\right)^{c/2}
    \oint_{S^{c-1}}\tr\left[\left(Q^{-1}\dd Q\right)^{c-1}\right],
\end{equation}
where $Q$ is the off-diagonal block of $\mathcal{H}^{\text{aux}}$.

\subsubsection{Global: Universal Degree}

To understand this locally computed integer as a global topological invariant, we make precise in which space the surrounding sphere lives.
We begin with the closure $\overline{X}$ of the stratum, consisting of $X$ together with all strata that follow $X$ in the stratification diagram.
The sphere avoids precisely this set, and thus lives in its complement $\overline{X}^\complement = \C^{n\times n}\setminus\overline{X}$, meeting only less degenerate strata and, possibly, strata that are incomparable with $X$.
For the EP$2$ stratum, $\overline{X}^\complement$ is the space of non-degenerate matrices of \cref{sec:EP2Review}, and the degree is the abelian fingerprint of the braid invariants studied there~\cite{wojcikHomotopyCharacterizationNonHermitian2020,liHomotopicalCharacterizationNonHermitian2021,huKnotTopologyExceptional2022,wojcikEigenvalueTopologyNonHermitian2022}.
For all other strata, the codimension is $c\geq4$, which allows a stronger statement: the universal degree is the complete homotopy invariant of $(c-1)$-spheres in $\overline{X}^\complement$, i.e., all lower-dimensional spheres are trivial, there is an integer invariant classifying $(c-1)$-spheres, 
\begin{equation}
\label{eq:complementHomotopy}
    \pi_k\left(\overline{X}^\complement\right) = 0 \quad\text{for } k < c-1,
    \qquad
    \pi_{c-1}\left(\overline{X}^\complement\right) \cong \Z,
\end{equation}
and this integer is precisely the one calculated locally on the small sphere around $X$, $\deg_X$.
Intuitively, the space of all matrices $\C^{n\times n}$ is a vector space, so all its homotopy groups are trivial.
Removing $\overline{X}$ to construct \(\overline{X}^\complement\) is only visible to spheres of dimension $c-1$ and higher.
In analogy, removing the origin from $\R^3$ is detected by two-spheres around it [\(\pi_2(\R^3\setminus\{0\})=\Z\)], while all loops can still contract [\(\pi_1(\R^3\setminus\{0\})=0\)]. Removing instead an axis leads to non-contractible loops [\(\pi_1(\R^3\setminus\{(x,0,0)|x\in\R\})=\Z\)], but the space remains connected [\(\pi_0(\R^3\setminus\{(x,0,0)|x\in\R\})=0\)].
We make this argument rigorous in \cref{app:degree}.

The universal degree is therefore a global topological invariant, with all that entails:
no deformation can change it as long as the integration sphere avoids $\overline{X}$, so the degree of a large sphere is the sum of the degrees inside it, and a cluster of degeneracies can be removed locally if and only if this sum vanishes.
This holds although the sphere itself may pass through EP$2$s and other degeneracies.

In particular, the universal degree obeys a Nielsen--Ninomiya-type fermion-doubling theorem~\cite{nielsenAbsenceNeutrinosLattice1981,nielsenAbsenceNeutrinosLattice1981a} on closed and orientable parameter spaces, such as the Brillouin zones of lattice models, i.e., the degrees of each Jordan type sum to zero.
Generic models thus host EPs, DPs, FEPs, and all other higher degeneracies in pairs of opposite degree, just as Hermitian systems host Weyl points.

The universal degree is moreover stable, in the sense that it does not change when further bands are added.
As discussed in \cref{sec:low-band-stratification}, a degeneracy of type $X$ in a model with an additional, separate band belongs to the stratum $X\mu$, obtained by adding a simple eigenvalue $\mu$.
This assignment embeds the stratification diagram of $n$ bands into that of $n+1$ bands, leaving the codimension unchanged.
In addition, the normal slice of $X\mu$ matches that of $X$.
Since the integrand of \cref{eq:degreeIntegral} depends only on the slice coordinates, the universal degree and its evaluation are unchanged; an EP$3$ in a four-band model, for instance, has the same degree as in three bands.
This is stability in the sense of the $K$-theoretic classifications, and like $K$-theoretic invariants, the degree is abelian.
It is, however, stronger: a $K$-theoretic invariant is only defined up to the addition of bands, whereas the universal degree classifies the degeneracy at every fixed number of bands, and does not change when bands are added.

Having found the universal degree, and having shown that it is the complete invariant protecting every stratum beyond EP$2$s, one may think that the work is done.
The degree, however, is defined on a sphere that encloses the degeneracy in all $c$ directions of its normal slice.
For the EP$3$, the FEP, and the $3$-diabolic point, these spheres live in four-, eight-, and sixteen-dimensional parameter spaces, far beyond the three momentum dimensions accessible in crystals.
Higher-order degeneracies nevertheless abound in experiments, since symmetries reduce the codimension requirements, and coupling geometries can satisfy codimension constraints natively.
What such systems give access to are not spheres around a degeneracy in the space of all matrices, but loops and spheres in surrounding strata.
On these, invariants of the strata themselves are defined, some of which have been available all along but, to our knowledge, went unnoticed: 
the coloured braid of \cref{sec:detecting-ep3-coloured-braid} lives on a single loop on the surface of EP$2$s, is measured from the eigenvalues alone, and winds $d$ times around an EP$3$ of degree $d$.
The invariants of the strata thus complement the universal degree, being accessible in lower dimensions, and seemingly witness it.

\subsection{Stratum Homotopy}
\label{sec:stratum-homotopy}
To understand this new class of invariants, we first determine which invariants a stratum can carry at all, i.e., the homotopy groups of every stratum.
This is an extension of the calculation for EP$2$s in \cref{sec:ep2hom}, which reduces to known results about unitary groups.
We find a host of such invariants, both stable and unstable under the addition of bands: coloured braids, Berry phases quantized in fractions of $2\pi$, and Chern numbers.
We begin in \cref{subsec:Classify} by describing the strata in a topologically tractable way.
This allows us, in \cref{Sec:HomGrp}, to calculate all homotopy groups, which we do explicitly for $\pi_{1,2,3}$ in all strata for two- and three-band systems.
How these invariants relate to the universal degree, which the coloured braid only suggests, is the subject of \cref{sec:shadows}.

\subsubsection{Classification Space}
\label{subsec:Classify}
The classification space of a general stratum can be derived following a similar route as the one outlined in \cref{sec:ep2hom}.
A general stratum \(\mat(\lambda_1^{n_1}\lambda_2^{n_2}\ldots)\) consists of all matrices $H$ that can be brought to Jordan form $J_{n_1}(\lambda_1) \oplus J_{n_2}(\lambda_2) \oplus\dots$ by a similarity transformation of the form \cref{eq:JordanForm}, where the matrix $V\in \GL_n(\C)$ contains proper and generalized eigenvectors, and $n = \sum_{i=1}^p n_i$ denotes the total number of bands. 
As in the case of two bands, this decomposition is not unique; rescaling the choice of eigenvectors, for example, affects neither the Jordan form nor the resulting operator.
To obtain a unique description of the space of the stratum as a topological space, transformations between different representations must be quotiented out.

Beginning with the role of eigenvectors, we note that $H$ is invariant under transformations $V\to V V_S$, for all $V_S\in\GL_n(\C)$ that commute with $J_{n_1}(\lambda_1)\oplus\dots\oplus J_{n_p}(\lambda_p)$. 
The set of such matrices $V_S$ is known as the stabilizer group, here denoted $Z$. 
The part of the classification space $\mat(\ldots)$ related to the generalized eigenvectors thus becomes
\begin{equation}\label{eq:eigvec-space}
    \evec = \frac{\GL_n(\C)}{Z}.
\end{equation}

The specific form of the stabilizer depends on the form of the stratum. 
For the case of a single Jordan block, $J_n$, it can be written on the form
\begin{align}\label{eq:JordanCentralizer}
    V_S = a_1 \id + a_2 N + a_3 N^2 + \dots + a_{n} N^{n-1},
\end{align}
where $a_1\in \C\setminus\{0\}$, $a_i \in \C$ for $2\leq i \leq n$, and $N$ is a nilpotent matrix satisfying $N^n = 0$. 
The stabilizer is therefore homotopy equivalent to $Z(J_n) \simeq \GL_1(\C)$.

The stabilizer of the product of two Jordan blocks at \emph{different} energies is given by the product of their stabilizers
\begin{align}\label{eq:stabilizer-splitting}
    Z\left[J_n(\lambda)\oplus J_m(\mu)\right] = Z\left[J_n(\lambda)\right]\oplus Z\left[J_m(\mu)\right].
\end{align}
When Jordan blocks of the same size share eigenvalues, the stabilizer no longer splits as in \cref{eq:stabilizer-splitting}, making the stabilizer homotopy equivalent to (detailed calculations are provided in \cref{app:samesize}),
\begin{align}
    Z\left[J_m(\lambda)\oplus\dots\oplus J_m(\lambda)\right] \simeq \GL_k(\C),
\end{align}
where $k$ is the number of repeating blocks.
We further show in \cref{app:diffsize} that, while two blocks of different sizes sharing an eigenvalue do not split as in \cref{eq:stabilizer-splitting}, the topologically relevant part still splits. 
To illustrate what is topologically relevant, consider the stabilizer of the FEP $\lambda^2\lambda$ is given by 
\begin{align}
Z\left[J_2(\lambda)\oplus J_1(\lambda)\right] 
= \mqty(a_1^\times & a_2 & a_3 \\ 0 & a_1^\times & 0 \\ 0 & a_4 & a_5^\times),
\end{align}
with $a_1^\times,a_5^\times\in \C\setminus\{0\}$, and $a_2,a_3,a_4\in \C$.
The non-trivial topology is sourced by the nonzero complex numbers, while the contributions from the arbitrary complex numbers are trivially contractible.
Thus $Z\left[J_2(\lambda)\oplus J_1(\lambda)\right]\simeq \GL_1(\C)^2$.

The preceding observations make it natural to group the Jordan blocks into \emph{Jordan multiplets}, where each multiplet consists of $k_i \geq 1$ blocks of equal size $m_i$ sharing an eigenvalue.
In the labels of the strata, each factor $\lambda^{m}$ denotes one Jordan block of size $m$, equal letters denote the same eigenvalue, and repeated equal factors form a multiplet.
A Jordan multiplet with $k_i = 1$ thus corresponds to a single Jordan block, while a Jordan multiplet with $k_i \geq 2$ corresponds to repeated blocks.
For instance, the 3-diabolic point $\lambda\lambda\lambda$ corresponds to a single Jordan triplet ($k_1=3$) of size $m_1 = 1$-blocks, while the FEP $\lambda^2\lambda$ consists of two Jordan singlets, $k_1 = k_2 = 1$, of blocks of sizes $m_1=2$ and $m_2=1$.
Denoting the total number of Jordan multiplets by $q$, the total number of Jordan blocks is given by $p = \sum_{i=1}^q k_i$. 
In this notation, the stabilizer reads
\begin{align}\label{eq:StabilizerHomotopicalFull}
    Z \simeq \GL_{k_1}(\C) \times \dots \times \GL_{k_q}(\C).
\end{align}
Noteworthy is that the EP$2$ stratum $\lambda^2\mu$ consists of the same two multiplets as the FEP, i.e., $k_1 = k_2 = 1$ with $m_1=2$ and $m_2=1$, so that the two have homotopy equivalent stabilizers and eigenvector parts: the multiplets do not record whether blocks share an eigenvalue.

We now turn to the role of eigenvalues, $\eigval$, for the classification. 
Recall that when classifying EP$2$s in \cref{sec:EP2Review} the ordering of the eigenvalues and eigenvectors did not matter.
This subsequently led to quotienting out the permutation group, $S_n$.
In this more general setting, two eigenvalues are interchangeable if and only if they carry the same blocks, i.e., the same \emph{Jordan type of the eigenvalue}, given by the collection of Jordan multiplets at that eigenvalue. 
Otherwise, exchanging eigenvalues together with their corresponding generalized eigenvectors changes the operator.
Returning to the case of three bands once again, the three non-degenerate eigenvalues of $\lambda\mu\nu$, three Jordan singlets with $k_1=k_2=k_3=1$ and $m_1=m_2=m_3=1$, all have the same Jordan type and are interchangeable.
The EP$2$ stratum $\lambda^2\mu$, however, has a single block of size two at $\lambda$ and a single block of size one at $\mu$, so that the two eigenvalues have different Jordan types and are not interchangeable within the EP$2$ stratum.
We thus label the Jordan type of an eigenvalue by $\alpha$, and the number of distinct eigenvalues with Jordan type $\alpha$ by $L_{\alpha}$.
The allowed eigenvalue permutations form a subgroup 
\begin{equation}
    \permutations = \prod_\alpha S_{L_\alpha}
\end{equation}
of $S_r$ acting freely on the $r\leq n$ distinct eigenvalues.
The stratum therefore is
\begin{equation}
\label{eq:ConfigEqual}
    \mat(\lambda_1^{n_1}\ldots) 
    \simeq \frac{
        \conf_{r}(\C) \times \frac{
            \GL_n(\C)}{
            \GL_{k_1}(\C)  \times \cdots}}{ \prod_\alpha S_{L_\alpha} }
    = {\frac{\eigval \times \evec}{ \permutations }}.
\end{equation}
To summarize, a stratum is described by its $r$ distinct eigenvalues and $p$ Jordan blocks, the grouping of the blocks into $q$ multiplets of lengths $k_i$ and sizes $m_i$, which determines the eigenvector part, and the Jordan types $\alpha$ of the eigenvalues with their multiplicities $L_\alpha$, which determine the eigenvalue part.
In \cref{tab:2band-spaces} and \cref{tab:3band-spaces}, the classification spaces for the two-band and three-band cases are specifically listed.

\begin{table}
    \centering
    \caption{Stabilizer $Z$, unordered eigenvalue space $\eigval/\permutations$, and eigenvector space
    $\evec = \GL_2(\C)/Z$ for each stratum of the two-band Jordan stratification.
    Entries marked $a^\times$ denote nonzero complex numbers; unmarked entries are
    arbitrary complex numbers.}
    \label{tab:2band-spaces}
    \begin{tabular}{c|ccc}
         Structure & $Z$ & $\eigval/\permutations$ & $\evec$ \\
         \hline
         \(\lambda\mu\) &
            \(\operatorname{diag}(a^\times, b^\times)\) &
            \(\conf_2(\C)/S_2\) &
            \(\frac{\GL_2(\C)}{(\C^\times)^2}\)
         \\
         \(\lambda^2\) &
            \(\mqty(a_1^\times & a_2 \\ 0 & a_1^\times)\) &
            \(\conf_1(\C)\) &
            \(\frac{\GL_2(\C)}{\C^\times \times \C}\)
         \\
         \(\lambda\lambda\) &
            \(M \in \GL_2(\C)\) &
            \(\conf_1(\C)\) &
            \(\{\text{pt}\}\)
    \end{tabular}
\end{table}

\begin{table}
    \centering
    \caption{Stabilizer $Z$, unordered eigenvalue space $\eigval/\permutations$, and eigenvector space $\evec = \GL_3(\C)/Z$ for each stratum of the three-band Jordan stratification. Entries marked $a^\times$ denote nonzero complex numbers; unmarked entries are arbitrary complex numbers.}
    \label{tab:3band-spaces}
    \begin{tabular}{c|ccc}
         Structure & $Z$ & $\eigval/\permutations$ & $\evec$ \\
         \hline
         \(\lambda\mu\nu\) & 
            \(\operatorname{diag}(a^\times, b^\times, c^\times)\) &
            \(\conf_3(\C)/S_3
            \) & 
            \(\frac{\GL_3(\C)}{(\C^\times)^3}\)
         \\
         $\lambda^2\mu$ &
            \(\mqty(a_1^\times & a_2 \\ 0 & a_1^\times) \oplus (b^\times)\) &
            \(\conf_2(\C)\) & 
            \(\frac{\GL_3(\C)}{(\C^\times)^2 \times \C}\)
         \\
         $\lambda^3$ &
            \(\mqty(a_1^\times & a_2 & a_3 \\ 0 & a_1^\times & a_2 \\ 0 & 0 & a_1^\times)\) &
            \(\conf_1(\C)\) & 
            \(\frac{\GL_3(\C)}{\C^\times \times \C^2}\)
         \\
         $\lambda\lambda\mu$ &
            \(M \oplus (b^\times), \ M \in \GL_2(\C)\) &
            \(\conf_2(\C)\) & 
            \(\frac{\GL_3(\C)}{\GL_2(\C) \times \C^\times}\)
         \\
         \(\lambda^2\lambda\) &
            \(\mqty(a_1^\times & a_2 & a_3 \\ 0 & a_1^\times & 0 \\ 0 & a_4 & a_5^\times)\) &
            \(\conf_1(\C)\) & 
            \(\frac{\GL_3(\C)}{(\C^\times)^2 \times \C^3}\)
         \\
         \(\lambda\lambda\lambda\) &
            \(M \in \GL_3(\C)\) &
            \(\conf_1(\C)\) & 
            \(\{\text{pt}\}\)
    \end{tabular}
\end{table}

\subsubsection{Homotopy Groups}
\label{Sec:HomGrp}

Homotopy groups $\pi_d(Y)$ of some stratum $Y$ classify $d$-spheres in $Y$, up to deformations that stay within $Y$.
A non-trivial group element is an invariant measured on a loop or sphere within the stratum, which cannot be contracted without leaving it.
This allows us to conclude that the sphere must enclose and protect some non-trivial feature in parameter space, just as the braid on a loop around an EP$2$ and the Chern number on a sphere around a Weyl point do for non-degenerate matrices.
As in \cref{sec:ep2hom}, we first treat the eigenvalue and eigenvector parts of the classification space separately, and then combine them into the homotopy groups of $\mat(\ldots)$.

The eigenvalues of a matrix in a given stratum are $r$ distinct points in the complex plane, described by the configuration space
\begin{align}
   \eigval = \conf_{r}(\C).
\end{align}
Two eigenvalues are interchangeable if and only if they carry the same Jordan block shape, so the eigenvalue part of the classification space is the quotient $\eigval/\permutations$.
The only non-trivial homotopy of $\eigval/\permutations$ is the fundamental group $\pi_1(\eigval/\permutations) = \B_{(L_\alpha)} \subset \B_{r}$, the coloured braid group introduced in \cref{sec:detecting-ep3-coloured-braid}.
This puts no additional restrictions on the topological invariant protecting an EP$2$; the braiding of complex eigenvalues around an EP$2$ will be represented by elements in the full braid group $\B_{r}$.
For multifold EPs, however, the surrounding eigenvalue braiding is constrained: only braids that return each eigenvalue to a position of the same Jordan type are allowed, which live in the coloured braid subgroup $\B_{(L_\alpha)}$.

For the eigenvector part \evec, given by \cref{eq:eigvec-space}, the homotopy groups can be calculated using a long exact sequence of homotopy groups \cite{hatcherAlgebraicTopology2002}, explicitly given by,
\begin{align}
\label{eq:vectors-long-exact-sequence}
    \dots\xrightarrow[]{}\pi_2(Z)\xrightarrow[]{}\pi_2(\GL_{n})\xrightarrow[]{}\pi_2(\evec)\xrightarrow[]{}\pi_1(Z)\xrightarrow[]{\iota_*}\pi_1(\GL_{n})\xrightarrow[]{a}\pi_1(\evec)\xrightarrow[]{b}0 = \pi_0(Z).
\end{align}
This can be simplified by noting that $\pi_1(\GL_{n}) = \Z$, corresponding to the winding number of the determinant around the origin, and $\pi_2(\GL_{n}) =  0$. 
Furthermore, for the stabilizer $Z$ given by \cref{eq:StabilizerHomotopicalFull}, the fundamental group is $\pi_1(Z) = \Z^q$ while the second homotopy group vanishes. 
This reduces \cref{eq:vectors-long-exact-sequence} to
\begin{align}
    0\xrightarrow[]{f}\pi_2(\evec)\xrightarrow[]{g}\Z^q\xrightarrow[]{\iota_*}\Z\xrightarrow[]{a}{\pi_1(\evec)}\xrightarrow[]{b}0,
\end{align}
which resembles the long exact sequence for the EP$2$ case \cite{liHomotopicalCharacterizationNonHermitian2021}. 
The main difference comes from the specific form of the map $\iota_*$, which is induced by the inclusion $\iota \colon Z \hookrightarrow \GL_n(\C)$.
For the $i$th multiplet, the determinant of the embedded $\GL_{k_i}$ block takes the 
form $\det(M_i)^{m_i}$, so a loop with unit winding contributes $m_i$ to the total determinant winding. 
The induced map on fundamental groups is therefore
\begin{align}
    \iota_*: \Z^{q} &\to \Z\nonumber \\
    (c_1, \dots, c_{q}) &\mapsto m_1 c_1 + \dots + m_q c_q.
\end{align}
This map is surjective if and only if $\gcd(m_1, \dots, m_q) = 1$; in general, its image is the subgroup $\gcd(m_1, \dots, m_q)\,\Z \subset \Z$. Hence the first homotopy group of the eigenvector part is given by
\begin{align}\label{eq:fundamentalGroup}
    \pi_1(\evec) &= \frac{\Z}{\ker(a)} = \frac{\Z}{\im(\iota_*) } = \frac{\Z}{\gcd(m_1,\dots, m_q)\Z}= \Z_{\gcd(m_1,\dots, m_q)}.
\end{align}

This result generalizes the main result given in Ref.~\cite{hollerNonHermitianAdiabaticTransport2020}, where it was shown that the Berry phase in the space of EP$n$s is quantized as $2\pi/n$, that is, as a $\Z_n$ invariant. 
This invariant is explicitly given by the Berry connection $\gcd(m_1,\dots, m_q)^{-1}\Tr{A}$, where $A_{ij} = -\braket{u_i}{\dd u_j} $ for generalized eigenvectors $\ket{u}$ and their dual vectors $\bra{u}$. 
On a loop $H(t)$ in a stratum with Jordan blocks of sizes $m_1,\dots,m_q$, with $H(0) = H(1)$, the Berry phase is given by
\begin{align}\label{eq:ZnBerry}
    \phi = \frac 1i\oint \gcd(m_1,\dots, m_q)^{-1} \Tr{A},
\end{align}
quantized in units of $2\pi/\gcd(m_1,\dots, m_q)$ and defined modulo $2\pi$.

This topological invariant is unstable, since its quantization vanishes upon adding a flat band.
While a loop with Berry phase $\pi$ in the EP$2$ stratum $\lambda^2$ can only be contracted through a diabolic point in $\lambda\lambda$, this same loop becomes contractible within $\lambda^2\mu$, since the phase of the generalized eigenvectors can now be compensated by that of the eigenvector of the additional band.
Under geometric constraints that enforce even-order degeneracy, as in Ref.~\cite{liExceptionalDeficiencyNonHermitian2026}, all multiplets are even-sized, and a $\Z_2$ invariant remains stable.

We now turn to the second homotopy group. 
The long exact sequence of \cref{eq:vectors-long-exact-sequence} reduces to
\begin{align}
    0\xrightarrow[]{f}\pi_2(\evec)\xrightarrow[]{g}\Z^q\xrightarrow[]{\iota_*}
    \Z\xrightarrow[]{a}\Z_{\gcd(m_1,\dots, m_q)}\xrightarrow[]{b}0.
\end{align}
Since $\im(f) = 0$, the map $g$ is injective, which implies $\pi_2(\evec) \cong \ker(\iota_*)$. Since $\iota_*$ maps $(c_1, \dots, c_q) \mapsto \sum_i m_i c_i$, 
the kernel is the set of integer solutions to
\begin{align}
    \sum_{i=1}^q m_i c_i = 0,
\end{align}
which is the free abelian group of rank $q-1$, giving
\begin{align}
    \pi_2(\evec) = \left\{ c\in\Z^q| \textstyle\sum m_ic_i=0\right\} \cong \Z^{q-1}.
\end{align}
Here, $c_i$ is the Chern number of the bundle of eigenvectors of the $i$th multiplet.
Since the $m_i$ levels of generalized eigenvectors of its blocks span isomorphic bundles, the multiplet contributes $m_ic_i$ to the total Chern number of all bands, which vanishes.
This leaves $q-1$ independent Chern numbers.
The resulting stratum invariants are summarized in \cref{tab:invariants}, and their values for the two-band, three-band, and four-band strata in \cref{tab:2band-invariants,tab:3band-invariants,tab:4band-invariants}, respectively.

\begin{table}[htb]
    \centering
    \caption{Summary of the stratum invariants, by their origin in the eigenvalue ($\eigval/\permutations$) and eigenvector ($\evec$) parts of the classification space.}
    \label{tab:invariants}
    \renewcommand{\arraystretch}{1.4}
    \begin{tabular}{lcc}
        \toprule
        Origin & $\pi_1$ & $\pi_2$ \\
        \midrule
        Eigenvalue & Coloured braid $\B_{(L_\alpha)}$ & $0$ \\
        Eigenvector & Berry phase $\Z_{\gcd(m_1,\dots,m_q)}$ & Chern numbers $\Z^{q-1}$ \\
        \bottomrule
    \end{tabular}
\end{table}

The presence of the generalized eigenvectors makes it possible to also have higher-order homotopy groups, $\pi_d(\evec)$ for $d\geq3$. 
When all Jordan multiplets are of length $k_i = 1$, the higher-dimensional homotopy groups are given by 
\begin{align}
   \pi_d(\evec) = \pi_d(\GL_{n}) = \pi_d\left[\U(n)\right],\quad d\geq3.
\end{align}
For sufficiently many bands, $2n\geq d+1$, these groups do not depend on $n$, and are $\Z$ for odd $d$ and $0$ for even $d$.
This is stability in the physical sense: adding bands leaves these invariants unchanged.
In particular, $d=3$ lies in this range for every $n\geq2$, which is why $\pi_3=\Z$ for every stratum with $k_i=1$ in \cref{tab:2band-invariants,tab:3band-invariants,tab:4band-invariants}.
Before stabilizing, i.e., for fewer bands, the groups depend on $n$.
For $d=6$, for example, stability requires $n\geq4$, where $\pi_6\left[\U(n)\right]=0$, while $\pi_6\left[\U(3)\right]=\Z_6$.
The homotopy groups of unitaries are known for all $d$ that we use, but not for arbitrarily high $d$.

Strata with repeated blocks, $k_i\neq1$, behave differently, as the entries $\pi_3=0$ of $\lambda\lambda\mu$ and $\pi_3=\Z_2$ of $\lambda^2\lambda^2$ in the tables show, and have to be worked out case by case.
For three bands, this is relevant precisely for $\lambda\lambda\mu$ and $\lambda\lambda\lambda$.
For $\lambda\lambda\mu$, $\evec\simeq\U(3)/[\U(2)\times\U(1)]=\mathbb{CP}^2$, whose third and fourth homotopy groups vanish;
for the $3$-diabolic point $\lambda\lambda\lambda$, the stratum is contractible and all homotopy groups vanish.

We will now consider when and how the homotopy groups of $\mat(\ldots)$ split into the homotopy groups of the eigenvalue and eigenvector parts.
Since $\permutations$ acts freely on \eigval, this constitutes a principal bundle $\eigval \to \eigval/\permutations$. This yields an associated bundle $\mat(\ldots)\to \eigval/\permutations$ with fibres $\evec$.  
Since the higher homotopy groups of the eigenvalue part vanish, that is $\pi_d(\eigval)=0$ for $d\geq 2$, the long exact sequence of homotopy groups corresponding to the fibration gives
\begin{align}\label{eq:pi1Extension}
&\pi_d[\mat(\ldots)] = \pi_d(\evec)\quad \text{for } d\geq2 \\
    &0\to \Z_{\gcd(m_1,\dots, m_q)}\to\pi_1[\mat(\ldots)]\to \B_{(L_\alpha)}\to 0.
\end{align}
The fundamental group of a stratum thus combines the coloured braid in $\B_{(L_\alpha)}$ of the eigenvalues along the loop, with a Berry phase in $\Z_{\gcd(m_1,\dots,m_q)}$.
The Berry phase is a \emph{torsion} invariant, i.e., of finite order: traversing a loop $\gcd(m_1,\dots,m_q)$ times makes its Berry phase trivial.
In mathematical terms, $\pi_1\left[\mat(\ldots)\right]$ is an \emph{extension} of $\B_{(L_\alpha)}$ by $\Z_{\gcd(m_1,\dots,m_q)}$, which in general need not be a product of the two.
For every stratum, however, it is the direct product $\pi_1\left[\mat(\ldots)\right]\cong\B_{(L_\alpha)}\times\Z_{\gcd(m_1,\dots,m_q)}$, as we show in \cref{app:pi1}, so that braid and Berry phase are independent labels of every loop.

Invariants of different dimensions also interact.
Transporting a sphere along a loop within the stratum braids the bands, and thereby permutes their Chern numbers according to the permutation underlying the coloured braid, an action of $\pi_1$ on $\pi_2$.
In two bands, a loop of non-degenerate matrices around an EP$2$ exchanges the two bands, and thus reverses the sign of the Chern number, so that two degeneracies of Chern number $+1$ may annihilate after one of them has been carried around a curve of EP$2$s~\cite{sunAliceStringsNonHermitian2020}; this becomes relevant in \cref{ssec:same-source}.
Since coloured braids only exchange eigenvalues of the same Jordan type, Chern numbers are only exchanged within a Jordan type.
In three bands, the pure braids of $\lambda^2\mu$ therefore never permute them, while from four bands on, the exchange $\sigma_{\mu\nu}\in\B_{(1,2)}$ swaps the Chern numbers of $\mu$ and $\nu$, but leaves that of the Jordan block fixed.

Altogether, every stratum carries coloured braids of its eigenvalues, Berry phases quantized in units of $2\pi/\gcd(m_1,\dots,m_q)$, which are lost upon adding a band, $q-1$ Chern numbers, which the coloured braids permute, and higher homotopy groups inherited from the unitary groups (\cref{tab:invariants,tab:2band-invariants,tab:3band-invariants,tab:4band-invariants}).
We continue in \cref{sec:shadows}, showing which features these invariants detect.

\begin{table}
    \centering
    \caption{Homotopy groups of each stratum of the two-band Jordan
    stratification.}
    \label{tab:2band-invariants}
    \begin{tabular}{cc|ccc}
         Structure & Codim & \(\pi_1\) & \(\pi_2\) & \(\pi_3\)\\
         \hline
         \(\lambda\mu\) & $0$ &
            $\B_2$ & \(\Z^2\big|_{c_1+c_2=0}\) & \(\Z\)
         \\
         \(\lambda^2\) & $2$ &
            $\Z_2$ & \(0\) & \(\Z\)
         \\
         \(\lambda\lambda\) & $6$ &
            $0$ & \(0\) & \(0\)
    \end{tabular}
\end{table}

\begin{table}
    \centering
    \caption{First, second and third homotopy groups of each stratum of the
    three-band Jordan stratification.}
    \label{tab:3band-invariants}
    \begin{tabular}{cc|clc}
         Structure & Codim & \(\pi_1\) & \(\pi_2\) & \(\pi_3\)\\
         \hline
         \(\lambda\mu\nu\) & $0$ &
            $\B_3$ & \(\Z^3\big|_{c_1+c_2+c_3=0}\) & \(\Z\)
         \\
         $\lambda^2\mu$ &
            $2$ &
            $\B_{(1,1)}$ & \(\Z^2\big|_{2c_1+c_2=0}\) & \(\Z\)
         \\
         $\lambda^3$ &
            $4$ &
            $\Z_3$ & ~~\(0\) & \(\Z\)
         \\
         $\lambda\lambda\mu$ &
            $6$ &
            $\B_{(1,1)}$ & \(\Z^2\big|_{c_1+c_2=0}\) & \(0\)
         \\
         \(\lambda^2\lambda\) &
            $8$ &
            $0$ & \(\Z^2\big|_{2c_1+c_2=0}\) & \(\Z\)
         \\
         \(\lambda\lambda\lambda\) &
            $16$ &
            $0$ & ~~\(0\) & \(0\)
    \end{tabular}
\end{table}

\begin{table}
    \centering
    \caption{Homotopy groups of each stratum of the four-band Jordan
    stratification. The third column lists the Jordan multiplets as block sizes
    $m_i$ with multiplicities $k_i$, so that $Z\simeq\prod_i\GL_{k_i}(\C)$.
    $\B_{(\ldots)}$ denotes a coloured braid group, with the index representing a partition of strands into colours.
    }
    \begin{tabular}{cr|c|lll}
         Structure & Codim & $(m_i^{k_i})$ & \(\pi_1\) & \(\pi_2\) & \(\pi_3\)\\
         \hline
         \(\lambda\mu\nu\rho\) & $0$ & $(1,1,1,1)$ &
            $\B_4$ & \(\Z^4\big|_{c_1+c_2+c_3+c_4=0}\) & \(\Z\)
         \\
         \(\lambda^2\mu\nu\) & $2$ & $(2,1,1)$ &
            $\B_{(1,2)}$ & \(\Z^3\big|_{2c_1+c_2+c_3=0}\) & \(\Z\)
         \\
         \(\lambda^3\mu\) & $4$ & $(3,1)$ &
            $\B_{(1,1)}$ & \(\Z^2\big|_{3c_1+c_2=0}\) & \(\Z\)
         \\
         \(\lambda^2\mu^2\) & $4$ & $(2,2)$ &
            $\B_2\times\Z_2$ & \(\Z^2\big|_{2c_1+2c_2=0}\) & \(\Z\)
         \\
         \(\lambda^4\) & $6$ & $(4)$ &
            $\Z_4$ & ~~\(0\) & \(\Z\)
         \\
         \(\lambda\lambda\mu\nu\) & $6$ & $(1^2,1,1)$ &
            $\B_{(1,2)}$ & \(\Z^3\big|_{c_1+c_2+c_3=0}\) & \(0\)
         \\
         \(\lambda^2\lambda\mu\) & $8$ & $(2,1,1)$ &
            $\B_{(1,1)}$ & \(\Z^3\big|_{2c_1+c_2+c_3=0}\) & \(\Z\)
         \\
         \(\lambda^2\mu\mu\) & $8$ & $(2,1^2)$ &
            $\B_{(1,1)}$ & \(\Z^2\big|_{2c_1+c_2=0}\) & \(0\)
         \\
         \(\lambda^3\lambda\) & $10$ & $(3,1)$ &
            $0$ & \(\Z^2\big|_{3c_1+c_2=0}\) & \(\Z\)
         \\
         \(\lambda\lambda\mu\mu\) & $12$ & $(1^2,1^2)$ &
            $\B_2$ & \(\Z^2\big|_{c_1+c_2=0}\) & \(0\)
         \\
         \(\lambda^2\lambda^2\) & $14$ & $(2^2)$ &
            $\Z_2$ & ~~\(0\) & \(\Z_2\)
         \\
         \(\lambda\lambda\lambda\mu\) & $16$ & $(1^3,1)$ &
            $\B_{(1,1)}$ & \(\Z^2\big|_{c_1+c_2=0}\) & \(0\)
         \\
         \(\lambda^2\lambda\lambda\) & $18$ & $(2,1^2)$ &
            $0$ & \(\Z^2\big|_{2c_1+c_2=0}\) & \(0\)
         \\
         \(\lambda\lambda\lambda\lambda\) & $30$ & $(1^4)$ &
            $0$ & ~~\(0\) & \(0\)
    \end{tabular}
    \label{tab:4band-invariants}
\end{table}

\section{Topology II: Shadows, Sources, and Examples}
\label{sec:shadows}

We have now encountered two kinds of stratified invariants: the universal degree of \cref{sec:universal-degree}, which protects every degeneracy and is defined on a generic enclosing sphere, and the stratum invariants of \cref{sec:stratum-homotopy}, homotopy groups of a fixed stratum.
Considered separately, both fall short.
First, the universal degree cannot be expressed as, e.g., a familiar integral over eigenvectors, since the geometry around higher degeneracies is singular -- already the sphere around an EP$3$ meets EP$2$s, at which eigenvalues and eigenvectors coalesce.
Second, the degrees of different strata $\deg_X$ and $\deg_Y$ are independent of each other, and thus say nothing about how degeneracies of different types interact.
Third, a stratum invariant, measured on a loop or sphere within its stratum, does not by itself tell which degeneracy it encloses.
In this section we connect the two kinds of invariants, which resolves all three points.

In \cref{ssec:shadow-invariants}, we show that all stratum invariants are sourced by deeper strata, as a shadow of the universal degree.
In \cref{ssec:different-sources}, we show that this allows us to understand the interplay between different types of degeneracies.
We provide an example of the annihilation of EP$3$s that results in the pair-creation of bi-EP$2$s.
In \cref{ssec:same-source}, we show conversely that seemingly unrelated invariants of different strata are related when they share a deeper source, even if that source lies out of reach of a given model.
For exceptional rings in three dimensions, we relate the braid around the ring, the quantized Berry phase along it, and the Chern number on a sphere enclosing it, through a parity rule.
Further examples for the strata of two, three, and four bands, are collected in \cref{app:examples}.

\subsection{Shadow Invariants}
\label{ssec:shadow-invariants}

The small sphere around any degeneracy, on which its universal degree is defined, meets all the strata surrounding it, which is the obstruction of \cref{ssec:obstruction-ep3}.
Taken one at a time, however, these pieces are well-behaved. 
The intersection with each surrounding stratum, which we call the shadow of the degeneracy in that stratum, carries invariants of that stratum, so that every degeneracy induces stratum invariants in all the strata around it.
These induced invariants witness the universal degree in a way that can be computed from eigenvalues and eigenvectors, and conversely, every stratum invariant is sourced by deeper strata.
We make each of these statements precise in general, and then illustrate it for the troublesome EP$3$ of \cref{ssec:obstruction-ep3}.

\subsubsection{Shadows}
\label{sssec:sources}
Let $X$ and $Y$ be strata with $Y\to X$, i.e., $X$ is in the closure of $Y$, of codimensions $c_X$ and $c_Y$ respectively.
The universal degree of $X$ is defined on the small sphere $S^{c_X-1}$ in its normal slice (as defined in \cref{sec:universal-degree}), and we call its intersection with $Y$,
\begin{equation}
    \sh{X,Y} = S^{c_X-1}\cap Y,
\end{equation}
the shadow of $X$ in $Y$. 
This is a set of dimension $c_X-c_Y-1$.%
\footnote{In the theory of stratified spaces, $\sh{X,Y}$ is known as the link of $X$ in $Y$~\cite{goreskyStratifiedMorseTheory1988}. It is also equivalent to the concept of \emph{local holink}~\cite{quinnHomotopicallyStratifiedSets1988,millerStronglyStratifiedHomotopy2013}.}
The shadow lies in $Y$, so its homotopy groups map into those of $Y$, $\pi_k(\sh{X,Y})\to\pi_k(Y)$, and we call the resulting invariants of $Y$ the shadow invariants of $X$ in $Y$.
Adding $X$ to $Y$ trivializes the shadow invariants, since a sphere in $Y$ carrying one can then be contracted through $X$, which is why we say they are sourced by $X$.

As an example, consider the EP$3$, $X=\lambda^3$, of codimension four.
The three-sphere around it in its normal slice, \cref{eq:ArnoldNF}, meets two strata (\cref{fig:ep3}), the EP$2$s, $Y_1=\lambda^2\mu$, with relative codimension $c_X-c_{Y_1}=2$, and the non-degenerate matrices $Y_2=\lambda\mu\nu$ with relative codimension $4$.
The corresponding shadows are $\sh{X,Y_1}$, a single loop, knotted into a trefoil $K$, and its complement $\sh{X,Y_2}= S^3\setminus K$.
Calculating their homotopy groups, we find $\pi_1(\sh{X,Y_1})=\Z$ for the loop, and, for $\sh{X,Y_2}$, the trefoil knot group, which is isomorphic to the braid group $\B_3$.
All higher homotopy groups of both shadows vanish.

In the strata, the generator of $\pi_1(\sh{X,Y_1})$ becomes the full twist $A$, the eigenvalue winding of \cref{sec:detecting-ep3-coloured-braid}, which generates $\pi_1(Y_1)=\B_{(1,1)}$, while $\pi_1(\sh{X,Y_2})\cong\B_3$ maps isomorphically onto $\pi_1(Y_2)=\B_3$.
The EP$3$ thus sources the full fundamental groups of both strata, i.e., every braid of the three eigenvalues, but none of their higher homotopy groups, such as the Chern numbers in $\pi_2(\lambda\mu\nu)$.

\subsubsection{Shadows Witness the Degree}
\label{sssec:witness}

The shadow inherits the additivity of the degree, since a point degeneracy of universal degree $d$ wraps its shadow $d$ times.
In a given model, the small sphere around it in parameter space meets $Y$ either in a single copy of the shadow, wrapped $d$ times, or in several disconnected copies, each wrapped fewer times.
Together, these copies cover $\sh{X,Y}$ exactly $\deg_X=d$ times, counted in a sign-weighted way.
In this sense, shadow invariants witness the universal degree on a set of lower dimension.

Considering again the shadow of an EP$3$ in the EP$2$ stratum, along which the twofold-degenerate eigenvalue winds $d$ times completely around the third one.
Since the neighbourhood of a degree-$d$ EP$3$ looks like a $d$-fold wrapping of the surrounding sphere, the eigenvalues wind $d$ times around each other along it, which is the braid $A^d$.
Since $A$ generates $\pi_1(\lambda^2\mu)=\B_{(1,1)}\cong\Z$, the shadow invariant and the degree carry precisely the same information in three bands, and predict the same behaviour.

\subsubsection{Every Stratum Invariant Has a Source}
\label{sssec:sources-general}
We now turn this argument around, beginning from a $k$-dimensional sphere in the stratum $Y$, on which we have measured a non-trivial invariant in $\pi_k(Y)$. Assuming that this sphere can be contracted in parameter space, its non-trivial invariant implies that the contraction must necessarily leave $Y$.
The contraction sweeps through a $(k+1)$-dimensional ball in parameter space, and we call whatever features are encountered sources of the invariant.

A first hint at what these sources are comes from the space of matrices itself: there, the closure $\overline{Y}$, consisting of $Y$ and all deeper strata, is always contractible, and thus has trivial homotopy groups. This means that, in principle, every non-trivial invariant of $Y$ can be sourced by some deeper stratum.
In fact, among these deeper strata, we only need to consider those reached by the skeleton arrows derived in \cref{sec:stratification}.%
\footnote{Strata further away from $Y$ in the stratification diagram, e.g., $W$ with $Y\to X\to W$, only occur surrounded by degeneracies of the intermediate stratum $X$ (see \cref{app:strata}). Such configurations play a role only for higher homotopy groups ($k\geq3$), and are left for future work.}

\begin{figure}
    \centering
    \includegraphics[width=\linewidth]{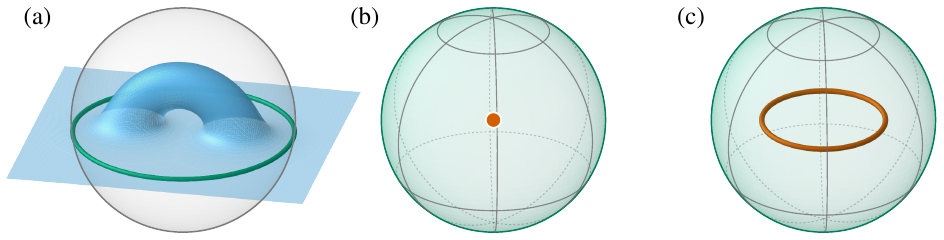}
    \caption{Sources of stratum invariants.
    A sphere within a stratum $Y$ (green) that carries a non-trivial invariant cannot be contracted within $Y$.
    Generically, this is because it encloses (a)~a handle in the locus of $Y$, enclosed by a one-sphere around both feet of the handle; or a deeper stratum (red), either (b)~as a point degeneracy, or (c)~as an extended degenerate locus, here a ring. A non-trivial invariant along this ring may again be thought of as case (a).
    }
    \label{fig:handles-and-loci}
\end{figure}

To see how this translates to parameter space, we consider codimensions. 
The contracting sphere sweeps out a $(k+1)$-dimensional ball, and thus generically meets a neighbouring stratum $X$ at isolated points if $c_X-c_Y=k+1$ [\cref{fig:handles-and-loci}(b)], along extended degeneracies if $c_X-c_Y$ is smaller [\cref{fig:handles-and-loci}(c)], and not at all otherwise.

In the first case, the sources are points, which contribute precisely the shadow invariants of \cref{sssec:sources}, and stratum invariants arise as shadow invariants directly.
In the second case, the neighbourhood of an extended degeneracy is not a small sphere and we discuss its treatment in \cref{ssec:same-source}.
Finally, the contraction may meet no deeper stratum at all, since the topology of the locus of $Y$ in parameter space, i.e., what shape $Y$ takes in parameter space, can itself obstruct it.
If $Y$ forms, e.g., a two-dimensional surface with a handle in parameter space, a loop around the handle cannot be contracted within $Y$ [\cref{fig:handles-and-loci}(a)]; if it forms a ring, as the EP$2$s of \cref{eq:exceptionalRing} do, the ring itself cannot.
As sources, such loops may carry non-trivial invariants in $\pi_1(Y)$, such as the commutator of the invariants along the two loops of the handle, or the Berry phase along the exceptional ring.
We can still understand these as shadow invariants of deeper strata in an iterative process, but their sources are absent from the model.

For the EP$3$, the normal slice, \cref{eq:ArnoldNF}, is itself a four-dimensional model in which this can be made explicit.
The loop $|a|=\rho$ on its surface of EP$2$s carries the full twist $A$, and contracts along $|a|\to0$ within this surface, which it leaves only at $a=0$, i.e., at the EP$3$.
The EP$3$ is the point source of the full twist, as $c_{\lambda^3}-c_{\lambda^2\mu}=2=k+1$ for a loop [\cref{fig:handles-and-loci}(b)].
The FEP discussed in \cref{eq:FEPslice} casts shadows in two neighbouring strata, the diabolic points and EP$3$s, which we discuss explicitly in \cref{app:FEP}.

\subsection{Relating Strata}
\label{ssec:different-sources}

\begin{figure}[t]
    \centering
    \includegraphics[width=0.75\linewidth]{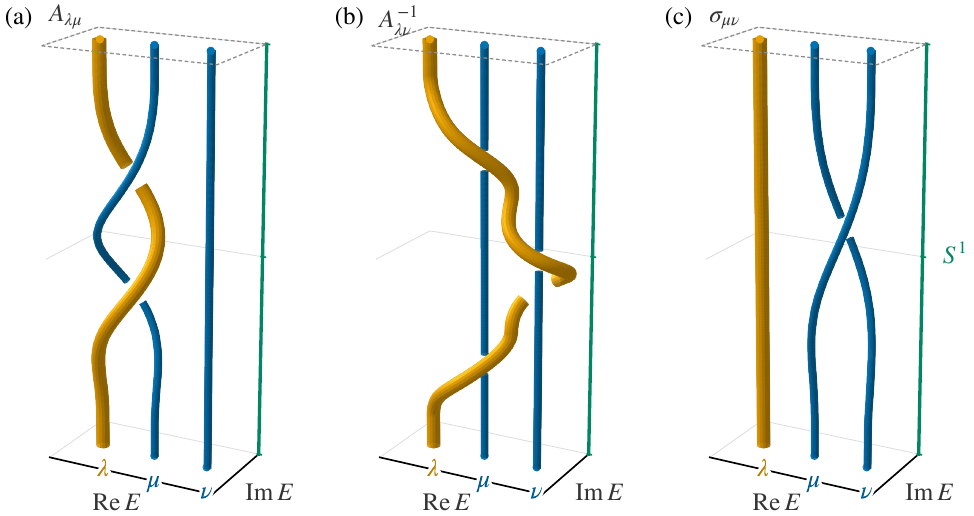}
    \caption{Coloured braids on loops in the stratum $\lambda^2\mu\nu$, form the group $\B_{(1,2)}$.
    One eigenvalue with a $2\times2$ Jordan block ($\lambda$, orange) and two simple eigenvalues ($\mu$ and $\nu$, blue), wind along loops $S^1$ in the stratum.
    Strands may wind around each other, but must return to positions of their own type.
    (a)~$A_{\lambda\mu}$: $\mu$ winds once around $\lambda$.
    (b)~$A_{\lambda\nu}^{-1}$: $\lambda$ winds once around $\nu$ in the opposite sense.
    (c)~$\sigma_{\mu\nu}$: the two simple eigenvalues exchange positions.
    These braids do not commute, which makes the four-band case richer than the three-band one.}
    \label{fig:coloured-braid}
\end{figure}

\begin{figure}[tbp]
    \centering
    \includegraphics[width=0.9\linewidth]{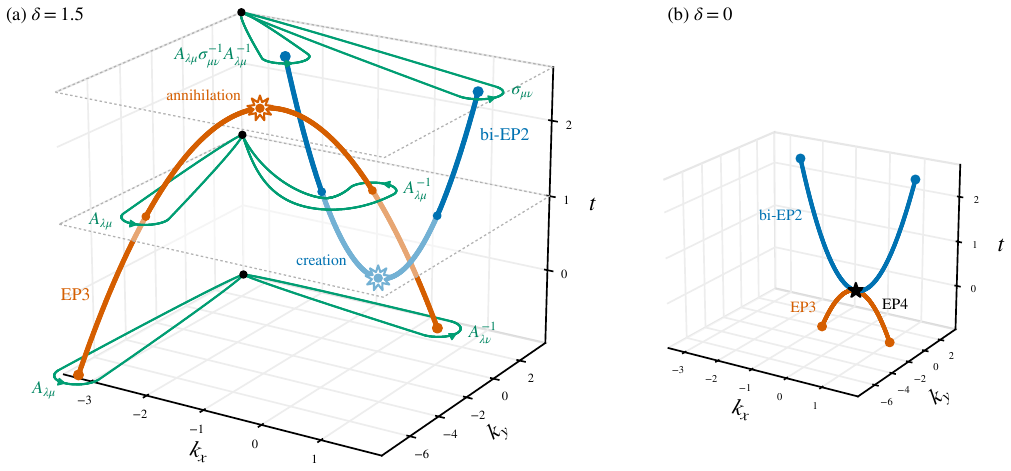}
    \caption{
    \emph{EP$3$ fusion}
    as the parameter $t$ (vertical) is tuned in the model of \cref{eq:EP3mergerModel}.
    The EP$3$s (orange) move along the parabola $k_y=\delta^2+2\delta k_x$, $t=\delta^2-(k_x+\delta)^2$; bi-exceptional points (bi-EP$2$, blue) on $k_y=0$, $t=k_x^2$.
    (a)~Generically ($\delta=1.5$), as two EP$3$s approach each other, a pair of bi-exceptional points is created at $t=0$, before the right EP$3$ passes between them at $t=\tfrac34\delta^2$ and annihilates the other at $t=\delta^2$.
    The topological charges, braids in $\pi_1(\lambda^2\mu\nu)$, are measured along loops (green) with a common base point.
    Initially, at $t=-1$, the EP$3$s carry charges $A_{\lambda\mu}$ and $A_{\lambda\nu}^{-1}$.
    After the pair-creation of bi-EP$2$s, at $t=1$ (translucent plane), the latter EP$3$ can wind around a bi-EP$3$, changing its invariant as $A_{\lambda\nu}^{-1} \to A_{\lambda\mu}^{-1}$.
    After this winding, the EP$3$s can annihilate, which they do at $t=2.7$. The remaining pair of bi-exceptional points carries $A_{\lambda\mu}\sigma_{\mu\nu}^{-1}A_{\lambda\mu}^{-1}$ and $\sigma_{\mu\nu}$, combining to the same total charge as for the initial time.
    (b)~Fine-tuning to $\delta=0$, the EP$3$s instead fuse at an EP$4$ (star), from which the bi-exceptional points emerge.
}
    \label{fig:ep3-merger}
\end{figure}

Since strata generally have several skeleton neighbours, a stratum invariant can have different sources.
The group relations of stratum invariants then allow us to relate the degrees of different sources.
We show this for the merger of EP$3$s in four bands, where the (abelian) universal degree and the (non-abelian) braid at first appear to contradict each other.

In four bands, the shadow of an EP$3$ on the surface of EP$2$s, now $X=\lambda^3\mu$ and $Y=\lambda^2\mu\nu$, is still a single loop, with a coloured braid invariant winding the double eigenvalue around a single one. 
However, the full stratum invariants $\pi_1(Y) $ form the non-abelian group $\B_{(1,2)}$, since the two simple eigenvalues $\mu$ and $\nu$ can be exchanged (\cref{fig:coloured-braid}).
Seen from the EP$2$ surface, there are two kinds of EP$3$, those with $\lambda$ merging with $\mu$, and those with $\lambda$ merging with $\nu$.
Correspondingly, their shadows carry twists $A_{\lambda\mu}$, in which $\mu$ winds once around $\lambda$, or $A_{\lambda\nu}$.
The EP$3$ degree is the number of times $\lambda$ winds around the other eigenvalues in total. 
This is $+1$ for both $A_{\lambda\mu}$ and $A_{\lambda\nu}$, and $0$ for the exchange $\sigma_{\mu\nu}$ of $\mu$ and $\nu$.
The braid thus determines the degree, but not vice versa.

Since the universal degree governs stability, we predict that two EP$3$s carrying $A_{\lambda\mu}$ and $A_{\lambda\nu}^{-1}$ can annihilate each other since their degrees $+1$ and $-1$ cancel.
Their braids, however, do not cancel, $A_{\lambda\mu}A_{\lambda\nu}^{-1}\neq1$.
Such a pair cannot simply annihilate: near any EP$3$, only $\lambda$ and its partner wind around each other, so no single EP$3$ can carry this commutator.
The degree thus says that the two EP$3$s can annihilate, and the braid that they cannot.
A similar conflict is known one stratum higher, for EP$2$s in three bands carrying the braids $\sigma_1$ and $\sigma_2^{-1}$, which have cancelling degrees but cannot annihilate~\cite{patilMeasuringKnotNonHermitian2022,konigBraidprotectedTopologicalBand2023,wangObservationBraidProtectedUnpaired2026}.

To see what happens instead, we make such a merger explicit in the model 
\begin{equation}\label{eq:EP3mergerModel}
    H^{\lambda^2\mu\nu}_{\text{merge}}(\bk,t) = \mqty(
        0 & 1 & 0 & 0\\
        0 & 0 & 1 & 0\\
        0 & 0 & 0 & 1\\
        a^2\left(g-a^2\right) & 2ag & 2a^2+g & 0
    ),
\end{equation}
with $a = -\tfrac{1}{2}\left[\delta+(1-i)k_x\right]$ and $g = k_y+i\left(t-k_x^2\right)$, $t\in\R$ a real fusion parameter, and $\delta\in\R$ a parameter that we fine-tune at the end.
At fixed $t$ and $\delta$, this is a two-dimensional model that lies entirely in the closure of the EP$2$s, $\lambda^2\mu\nu$, having eigenvalues $\lambda=-a$, twofold, and $\mu,\nu=a\pm\sqrt g$.
Its $(k_x,k_y)$-plane should thus be thought of as the EP$2$ surface of a generic model in four dimensions.
As we show in \cref{fig:ep3-merger}, two EP$3$s with opposite degrees but non-cancelling braids approach each other as $t$ increases.
Before they merge, a pair of bi-exceptional points, $\lambda^2\mu^2$, at which $\mu$ and $\nu$ form a second EP$2$, is created.
One of the EP$3$s then passes between these two points, a braiding process that affects its braid charge.
This allows the EP$3$s to annihilate, but in turn the bi-exceptional points no longer cancel.
They now carry the braid of the original EP$3$s, and cannot annihilate each other.

The creation of other degeneracies is topologically necessary, since they are required to carry the non-trivial coloured braid, after the EP$3$s have disappeared.
We illustrate this further by decreasing $\delta$, attempting to move the pair creation out of the way of the EP$3$s.
At $\delta=0$, the pair creation and the annihilation coincide: the two EP$3$s fuse into an EP$4$ at $t=0$, from which the bi-exceptional points emerge, and the commutator passes through the EP$4$ unchanged [\cref{fig:ep3-merger}(b)].
Decreasing $\delta$ further, the generic process reappears, with the roles of the two EP$3$s exchanged: the pair creation cannot be moved out of the way.
The EP$4$ is thus a fine-tuned point in a line of generic mergers.

The resolution lies in the skeleton arrows of the surface of EP$2$s: in the four-band stratification diagram, \cref{eq:fourbandstrat}, $\lambda^2\mu\nu$ has two of them at relative codimension two, to the EP$3$s and to the bi-exceptional points,
\begin{equation}\label{eq:fourbandcut}
\begin{tikzcd}[row sep=small, column sep = large]
	& {\lambda^2\mu\nu} & \\
	{\lambda^2\mu^2} && {\lambda^3\mu.}
	\arrow["{A_{\lambda\mu}\,,~A_{\lambda\nu}}", from=1-2, to=2-3]
	\arrow["{\sigma_{\mu\nu}}"', from=1-2, to=2-1]
\end{tikzcd}
\end{equation}
Each arrow is labelled by the shadow invariants that its target casts into $\pi_1(\lambda^2\mu\nu)=\B_{(1,2)}$.
The relations of this group therefore tie the two sources together: $A_{\lambda\mu}A_{\lambda\nu}^{-1}={A_{\lambda\mu}}{\sigma_{\mu\nu}^{-1}}{A_{\lambda\mu}^{-1}}~~{\sigma_{\mu\nu}}$ writes the combined shadow invariant of two EP$3$s of opposite degree in terms of $\sigma_{\mu\nu}$, the label of the other arrow. This resolves the apparent conflict between the two invariants.
The degree concerns the EP$3$s alone, and allows them to annihilate.
The braid, which concerns the full stratum, requires that this annihilation leaves something behind, here bi-exceptional points.
Instead of bi-exceptional points, a handle in the surface of EP$2$s, or more generally a change in the topology of the strata in parameter space, can carry these invariants [\cref{fig:handles-and-loci}(a)].
More generally, this is how relations between stratum invariants become (non-abelian) fusion rules for their sources.

The two sources are also related in a second way, as both skeleton arrows continue to the EP$4$,
\begin{equation}\label{eq:fourbandsquare}
\begin{tikzcd}[column sep=large, row sep=small]
	& {\lambda^2\mu\nu} & \\
	{\lambda^2\mu^2} & {\lambda^4} & {\lambda^3\mu.}
	\arrow[from=1-2, to=2-3]
	\arrow[from=1-2, to=2-1]
	\arrow[from=2-1, to=2-2]
	\arrow[from=2-3, to=2-2]
\end{tikzcd}
\end{equation}
The EP$3$s and the bi-exceptional points are both shadows of the EP$4$.
We show in the next section, using a simpler example, that a single such source relates the invariants of all its shadows.
This holds even when the model is not tuned to the EP$4$.

\subsection{Relating Shadows}
\label{ssec:same-source}

\begin{figure}[tbp]
    \centering
    \includegraphics[width=0.6\linewidth]{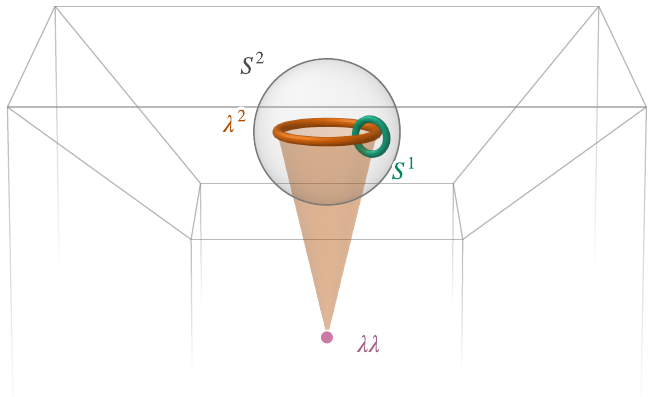}
    \caption{The exceptional ring as a shadow of the diabolic point.
    A tesseract, drawn as two concentric cubes and cut off below, represents the parameter space $(\bk,\epsilon)$ of $H_{\text{ER}}$ in \cref{eq:exceptionalRing}.
    Its top cell holds $\bk$-space at a fixed offset $\epsilon>0$, with the exceptional ring (red), a loop $S^1$ linking it (green), and an enclosing sphere $S^2$ (grey), as in \cref{fig:exceptional_ring}; its central cell holds $\epsilon=0$, with the diabolic point $\lambda\lambda$ (purple).
    The EP$2$s form a cone (translucent red) from the ring to the diabolic point.
    Since the ring is a slice of this cone, its Berry phase and the Chern number on $S^2$ are shadow invariants of the diabolic point, carried by $\sh{\lambda\lambda,\lambda^2}$ and $\sh{\lambda\lambda,\lambda\mu}$, respectively, while the braid on $S^1$ is the universal degree of the ring's EP$2$s.
    This model is fine tuned in that a single additional tuning parameter $\epsilon$ tunes to the diabolic point, where generically three are needed.}
    \label{fig:dp-cone}
\end{figure}

Since any stratum casts shadows into all strata surrounding it, we can relate the different induced shadow invariants to each other, even when the underlying source is not visible in parameter space.
We show this for exceptional rings, whose known invariants turn out to be shadows of a single source, the diabolic point.

At codimension $2$, EP$2$s generically form rings in three-dimensional parameter spaces, which are characterized by three invariants: winding of eigenvalues around them, the Berry phase along them, and the Chern number on an enclosing two-sphere.
The eigenvalue winding is the universal degree of the ring's EP$2$s, pointwise.
The Berry phase is a stratum invariant in $\pi_1(\lambda^2)=\Z_2$, sourced by the only deeper stratum, the diabolic point.
The Chern number is a stratum invariant in $\pi_2(\lambda\mu)$, but cannot be sourced by the EP$2$s, whose shadow, at $c_{\lambda^2}-c_{\lambda\mu}-1=1$, is too low-dimensional.
It must therefore be a shadow invariant of the diabolic point as well, even though the diabolic point, of codimension six, never occurs in three dimensions, and is not even connected to $\lambda\mu$ by a skeleton arrow.
The three invariants are thus of very different kinds, and a relation between them is not obvious.

To find such a relation, we generalize the model of \cref{eq:exceptionalRing} to the family
\begin{equation}\label{eq:ep2ring-family}
    H^{\text{ring}}_{p,q}(\bk) = \mqty(
        k_z^q+i\epsilon & (k_x-ik_y)^p\\
        (k_x+ik_y)^p & -k_z^q-i\epsilon
    ),
\end{equation}
with integers $p,q\geq1$, so that \cref{eq:exceptionalRing} is $H^{\text{ring}}_{1,1}$.
Each member hosts a single ring of EP$2$s, at $k_z=0$ and $k_x^2+k_y^2=|\epsilon|^{2/p}$, whose three invariants follow in closed form.
The EP$2$ winding around the ring is one if $q$ is odd and zero if $q$ is even, up to a sign set by $\epsilon$.
The Berry phase along the ring is $\phi=p\pi$, as the generalized eigenvector $\ket{u_1}=(1,-ie^{ip\theta})^T$ winds $p$ times, with $\theta$ the angle along the ring. 
The Chern number on a two-sphere enclosing the ring is $p$ if $q$ is odd and zero if $q$ is even, as follows from the Hermitian limit $\epsilon\to0$, in which the ring shrinks to a point.
Throughout, we find the relation $C=p\deg_{\lambda^2}$.
As topological invariants, the Berry phase is only defined modulo $2\pi$, and the Chern number only up to sign, since encircling an EP$2$ swaps the two bands, so that Chern numbers of different spheres can only be compared modulo two.
The remaining relation between the invariants that we want to explain in the following is
\begin{equation}\label{eq:parityRule}
    C \equiv \deg_{\lambda^2}\cdot\frac{\phi}{\pi} \pmod 2.
\end{equation}

To explain this relation, we must understand the model as a slice of the normal slice of a deeper stratum, even if that stratum is out of reach in parameter space.
In the rings of \cref{eq:ep2ring-family}, this is explicit, as the models collapse onto a diabolic point $\lambda\lambda$ for $\epsilon\to0$.
The full normal slice of the diabolic point, $\nslice{\lambda\lambda}$, consists of all traceless matrices $\mathbf{d}\cdot\boldsymbol{\sigma}$, with $\mathbf{d}\in\C^3$.
In it, the EP$2$s occupy the cone $\mathbf{d}\cdot\mathbf{d}=0$, so that $\sh{\lambda\lambda,\lambda^2}\cong\mathbb{RP}^3$.\footnote{Writing $\mathbf{d}=\mathbf{x}+i\mathbf{y}$, the conditions $\mathbf{d}\cdot\mathbf{d}=0$ and $|\mathbf{d}|=1$ require $\mathbf{x}$ and $\mathbf{y}$ to be orthogonal and of equal length, so that the shadow is the space of orthonormal frames $(\mathbf{x},\mathbf{y},\mathbf{x}\times\mathbf{y})$, i.e., $SO(3)\cong\mathbb{RP}^3$.}
For the exceptional ring of \cref{eq:exceptionalRing}, $\mathbf{d}=(k_x,k_y,k_z+i\epsilon)$, the model is a three-dimensional slice of $\nslice{\lambda\lambda}$, offset from the diabolic point by $\epsilon$, which cuts the cone in the ring, as illustrated in \cref{fig:dp-cone}.
The ring's Berry phase $\pi$ is the non-trivial loop in $\mathbb{RP}^3$, and its Chern number is carried by $\sh{\lambda\lambda, \lambda\mu}$, which contains a sphere around the Weyl point at $\epsilon=0$.
The ring is thus an extended source of the Chern number [\cref{fig:handles-and-loci}(c)], whose Berry phase is in turn sourced by the diabolic point.
As shadows of the same source, the two invariants are related, which explains the parity rule.
A sphere enclosing the ring can be deformed into the torus around it, the tube over the ring's loop in $\lambda^2$, wrapped $\deg_{\lambda^2}$ times, and since encircling an EP$2$ reverses the sign of the Chern number, this torus fixes only its parity, through the class of that loop in $\pi_1(\lambda^2)=\Z_2$, i.e., through the Berry phase.
In terms of cohomology, the parity rule is the cup product of the Berry class along the ring with the degree class around it (\cref{app:parity}).
In particular, an odd Chern number requires the eigenvalues to swap around the ring.

The parity rule allows us to understand the invariants of a ring as topological protection.
A non-zero Chern number on an enclosing sphere protects a ring, which can then only disappear after pairing with rings whose invariants cancel its own, but detecting it requires a sphere around the whole ring.
The Berry phase, in contrast, is measured along the ring alone.
It prevents a ring from shrinking, but a ring of vanishing degree can still disappear point-wise under a perturbation.
Only together with a non-zero degree does a Berry phase $\pi$ imply an odd Chern number by \cref{eq:parityRule}.
In this case, two local measurements, along and around the ring, detect its protection.
This local criterion, like the parity rule, is specific to two bands, since with a third band, $\pi_1(\lambda^2\mu)=\B_{(1,1)}$ has no torsion, the Berry phase is no longer an invariant, and only the Chern number protects a ring. 
Models illustrating this can be found in \cref{ssec:rings-three-bands}.

Considering a single (inaccessible) source thus allows us to relate different invariants in different strata and infer their topological protection properties.

\section*{Conclusion}
\addcontentsline{toc}{section}{Conclusion}

Beyond EP$2$s, no non-Hermitian degeneracy can be enclosed by a gapped sphere, so established homotopy methods do not apply, and mapping to an auxiliary Hermitian system helps only in part.
The distinction between gapped and gapless operators is thus too coarse, and its natural refinement is the Jordan stratification, which sorts operators by their Jordan type and connects the resulting strata by a directed graph of limits.
A topological analysis of this structure yields a universal degree for every Jordan type, which generalizes the windings of EP$2$s, EP$n$s, and diabolic points, extends to degeneracies such as fragmented EPs that have not been characterized topologically before, and, unlike the Hermitian mapping, survives the addition of bands.
This degree is conserved and, beyond EP$2$s, complete, so that degeneracies of the same type can annihilate if and only if their degrees cancel.
It thus obeys a Nielsen--Ninomiya-type theorem~\cite{nielsenAbsenceNeutrinosLattice1981,nielsenAbsenceNeutrinosLattice1981a,yangFermionDoublingTheorems2021};
on any closed, orientable parameter space such as a Brillouin zone, the degrees of each Jordan type sum to zero.

The strata themselves carry invariants of their own: coloured braids, Berry phases quantized in units of $2\pi/\gcd(m_1,\dots,m_q)$, and Chern numbers.
We have shown that each of them is a shadow invariant,
living where the small sphere around a deeper degeneracy meets one surrounding stratum, its shadow.
Around a point degeneracy, such as an EP$3$ with a shadow in the EP$2$s, shadow invariants witness its universal degree, and are computable from spectral properties. 
Extended degeneracies, such as exceptional rings, are instead protected by shadows of deeper strata, even when these lie out of reach of a given model.

The stratification thus joins all non-Hermitian degeneracies in the absence of symmetries into a single framework, in which shadows also relate degeneracies to each other in two directions.
Where degeneracies of different types cast shadows into the same stratum, the relations between their invariants become non-abelian fusion rules, which decide what remains when they merge: from four bands on, two EP$3$s of opposite degree may carry braids that do not cancel, so that their annihilation leaves behind a handle in the surface of EP$2$s or a pair of bi-exceptional points; with tuning, they instead fuse into an EP$4$, the common source of the EP$3$s and the bi-exceptional points. 
Degeneracies thus behave much like non-abelian defects in ordered media~\cite{merminTopologicalTheoryDefects1979}: the abelian degree fixes only the total, while the non-abelian shadow invariants decide what remains, which can depend on how the degeneracies are brought together.
This refines the picture of braid-protected merging~\cite{patilMeasuringKnotNonHermitian2022,konigBraidprotectedTopologicalBand2023,wangObservationBraidProtectedUnpaired2026}.
Conversely, shadows of a single source relate invariants in different strata, as we have shown for the Berry phase, braid, and Chern number parity along and around an exceptional ring.

Exceptional points are pursued for applications that rest on exactly the structure classified here.
Sensors exploit the splitting of eigenvalues under perturbations.
This is enhanced at EPs, an effect that grows with their order~\cite{hodaeiEnhancedSensitivityHigherorder2017,xiaoEnhancedSensingNondegraded2019,zhangHigherOrderExceptionalPoint2026}, and is set by the Jordan type~\cite{lidskiiPerturbationTheoryNonconjugate1966,sayyadCharacterizingAllNonHermitian2026,bidUniformResponseTheory2025}.
Encircling an EP exchanges modes~\cite{dopplerDynamicallyEncirclingExceptional2016,xuTopologicalEnergyTransfer2016}, and which modes are exchanged is recorded by the braid of eigenvalues along the loop, a shadow invariant for higher-order degeneracies.
In generic families, moreover, a nonzero universal degree guarantees that a higher-order degeneracy survives imperfections rather than dissolving into lower ones.
In open quantum systems, where the EPs of Liouvillians shape the relaxation dynamics~\cite{mingantiQuantumExceptionalPoints2019,naghilooQuantumStateTomography2019}, the same classification applies.

Our results therefore make concrete predictions for experiments.
First, the trefoil knot of EP$2$s that Patil \emph{et al.}~\cite{patilMeasuringKnotNonHermitian2022} mapped on a three-sphere around an EP$3$ is the shadow of the EP$3$ in the EP$2$s.
We have shown that the braid along this single loop witnesses the universal degree that protects the EP$3$, so that establishing its protection does not require the full three-sphere.
Second, the non-abelian fusion exemplified in our minimal model of EP$3$s requires only four modes and five control parameters.
There, the coloured braids of two EP$3$s of opposite degree, measured along loops, predict whether they annihilate cleanly or leave a handle or bi-exceptional points behind.
Third, the parity rule turns the Berry phase along an exceptional ring, a local measurement, into a constraint on the Chern number of any sphere enclosing it, which can be verified in a two-level system in three dimensions.

Beyond these results, the stratification turns unresolved problems about higher-order degeneracies into concrete questions about strata and their shadows, of which we highlight three.
The first concerns the non-abelian fusion rules: what relations are imposed beyond the merger of EP$3$s?
The second concerns the relations between shadows: what constraints are imposed by generalizations of the parity rule?
In Hermitian systems, invariants on lower degeneracies and their linking diagnose multifold nodes~\cite{iliasovTopologicalCharacterizationMultifold2026}; 
here, the natural next case is the FEP, whose shadows lie in the EP$3$s and the diabolic points.
Finally, in all cases worked out here, the shadow invariants determine the universal degree; it remains an open question whether they always do, which would make the degree computable from spectral properties on its shadows alone.

Our construction applies to all kinds of operators, from Hamiltonians, via the dynamical matrices of classical systems, to the Liouvillians of open quantum systems.
Many of these operators carry additional structure, such as the antilinear symmetry of Liouvillians or internal symmetries of Hamiltonians.
Similarity relations such as pseudo-Hermiticity~\cite{montagEssentialImplicationsSimilarities2024} lower the codimension of non-Hermitian degeneracies~\cite{mandalSymmetryHigherOrderExceptional2021,delplaceSymmetryProtectedMultifoldExceptional2021,sayyadRealizingExceptionalPoints2022}, so that higher-order exceptional points require only a few tunable parameters in, e.g., parity–time-symmetric platforms~\cite{hodaeiEnhancedSensitivityHigherorder2017,dingEmergenceCoalescenceTopological2016,xiaoEnhancedSensingNondegraded2019}.
Coupling geometries can achieve the same by keeping a model within a stratum, as for the exceptional deficiency of Ref.~\cite{liExceptionalDeficiencyNonHermitian2026}, a mechanism the stratification makes precise.
Symmetries, in contrast, change the stratification itself.
Symmetric strata are then defined by the constrained Jordan type, for instance the real Jordan type for parity–time symmetry.
Understanding their relations would extend the classification of non-degenerate symmetric operators~\cite{yangHomotopySymmetryNonHermitian2024} and of exceptional surfaces in parity–time-symmetric models~\cite{jiaTopologicalClassificationIntersection2023,huNonHermitianSwallowtailCatastrophe2023} to all degeneracies, as Ref.~\cite{iliasovTopologicalCharacterizationMultifold2026} does for the Altland–Zirnbauer classes with inversion in the Hermitian case.
While the miniversal deformations of symmetric matrices are known~\cite{yoshidaWindingTopologyMultifold2025}, the underlying stratification is then real rather than complex, so that relative codimensions can be odd, and the even codimension gaps on which our arguments rely are no longer guaranteed, which makes these cases a more subtle, if natural, extension.

Band topology has long rested on whether a gap closes, and on a gapped sphere around every point where it does.
For non-Hermitian degeneracies, the stratification refines the first into the Jordan type, and the second into a stratified sphere, assembled from the shadows of the degeneracy, which together carry its topology.

\subsection*{Acknowledgements}
The authors thank Henning Schomerus for insightful discussions.
JLKK and LR thank Guancong Ma, and JLKK further thanks Sjoerd de Vries.

\subsection*{Funding Information}
JLKK was supported by the Wallenberg Scholars programme (2023.0256), the project
Dynamic Quantum Matter (2019.0068) of the Knut and Alice Wallenberg Foundation,
the Göran Gustafsson Foundation for Research in Natural Sciences and Medicine, 
the programme Profi 8 – qSIME (365343) of the Research Council of Finland, and a Rector's Grant from the University of Jyväskylä.
LR acknowledges funding from
the Max Planck Society’s Lise Meitner Excellence Programme 2.0.
MS is supported by the Swedish Research Council (VR) under Grant No 2024.00272.

\clearpage
\appendix
\numberwithin{equation}{section}

\section{Stratification Arrows}
\label{app:weyr}

In \cref{ssec:connecting-strata}, we constructed the arrows of the stratification diagrams from two classes of limits, block-reshaping and eigenvalue-merging, and stated the full constraint on block-reshaping only in words.
In this appendix, we make both classes exact, such that the diagram can be computed for any number of bands.
Both are most conveniently expressed through the \emph{Weyr characteristic}, which, instead of listing the sizes of the Jordan blocks, counts the generalized eigenvectors level by level.
Generally speaking, the Weyr characteristic $\mathbf{w}$ is a sequence of integers characterizing the Jordan forms by counting the number and levels of generalized eigenvectors; for the eigenvalue $\lambda$, this  is a sequence of length $m$, \(\mathbf{w} = (w_{1}, w_{2},\dots w_m)\), counting the number of proper, first-order generalized, and so on, eigenvectors of \(\lambda\).
Alternatively and equivalently, $w_{j}$ may be thought of as counting the number of Jordan blocks of size $\geq j$.

The sequence $\mathbf{w}(\lambda)$ contains the same information as the block sizes $n_0\geq n_1\geq\dots$ of $\lambda$ used in the main text; thought of as partitions of the algebraic multiplicity of $\lambda$, the two are conjugate.
In the language of Refs.~\cite{starkovConvertingNonHermitianDegeneracies2026,sayyadCharacterizingAllNonHermitian2026}, $\mathbf{w}(\lambda)$ lists the column lengths of the Young diagram of a single eigenvalue $\lambda$.
For example, the codimensions of \cref{eq:codim} can equivalently be written as
\begin{equation}
    c = 2\sum_\lambda\left(\sum_j w_j^2(\lambda)-1\right)
\end{equation}
by noting $\sum_j w_j^2 = \sum_k (2k+1)\,n_k$.

To express the rules constraining arrows of \emph{block-reshaping} type, it is convenient to also define the cumulative Weyr characteristic $\mathbf{W}=(W_1,W_2,\dots)$, with $W_k=w_1+\dots+w_k$, which counts all generalized eigenvectors of $\lambda$ up to level $k$
(geometrically, this is $W_k(\lambda)=\dim\ker(H-\lambda)^k$).
The constraint then reads:
at a limit point, the cumulative \(\mathbf{W}\) cannot decrease.
Specifically, a sequence of matrices with Weyr characteristic $\{\mathbf{w}\}$ can converge to a matrix with the same eigenvalues and Weyr characteristics $\mathbf{w}'$ if and only if 
\begin{align} \label{eq:WCConstB}
    W_k \leq W'_k \quad \text{for all } k.
\end{align}
That the $W_k$ cannot decrease follows since the rank of $(H-\lambda)^k$ can only drop in a limit; that this condition is also sufficient was shown in Refs.~\cite{markusChangeJordanStructure1983,denboerSemistabilitySumsPartial1980}.
Reformulated in terms of Jordan block sizes, this rule is the main text's ``the $k$ largest blocks taken together cannot increase''.
The degeneracy manifolds of Refs.~\cite{starkovConvertingNonHermitianDegeneracies2026,sayyadCharacterizingAllNonHermitian2026} are orbits at fixed eigenvalues, so that their EP conversion is a block-reshaping arrow read upwards.

We now turn to \emph{eigenvalue-merging} arrows, which describe limits along which two eigenvalues converge thus adding algebraic multiplicities.
This allows mergers between Jordan blocks of the form \(\lambda^n\mu^m \to \lambda^{n+m}\).
The simplest such case, \(\lambda\mu\to\lambda^2\), describes the behaviour when parametrically approaching an EP$2$:
two distinct eigenvalues merge and the operator becomes non-diagonalizable in the limit, as in \cref{eq:toJordan}.
This coalescence of eigenvalues is the only way limits can increase the size of Jordan blocks.

Multiple such pairwise mergers are allowed simultaneously, e.g., as \(\lambda\mu\,\lambda\mu \to \lambda^2\lambda^2\), but there is no way to merge Jordan blocks starting at the same eigenvalue, e.g., \(\lambda\lambda\mu \not\to \lambda^3\).
The relevant arrow for the stratification skeleton then is of the type where the Jordan blocks are joined pairwise, ordered by size.
The largest block of \(\lambda\) merges with the largest block of \(\mu\), the second-largest blocks merge, and so on.
If more blocks of one eigenvalue remain without a partner, these remain at the same size.
In terms of the Weyr characteristic, this arrow is given by
\begin{equation}
    \mathbf{w}'({\lambda}) = \text{sort} \left(\mathbf{w}({\lambda}) \cup \mathbf{w}({\mu}) \right),
\end{equation}
or any stratum allowed to follow this under the rules for block-reshaping arrows.
In words, this corresponds to merging (and sorting) the two eigenvalues' Weyr characteristics; for example, the case of \(\lambda\mu\to\lambda^2\) corresponds to joining Weyr characteristics $1$ and $1$ to $(1,1)$.

Both rules act eigenvalue by eigenvalue, and every arrow is a sequence of eigenvalue mergers followed by block-reshaping, so that the two rules suffice to construct the skeleton and, by transitivity, the full stratification~\cite{edelmanGeometricApproachPerturbation1999}.
We now apply them to three bands.

Following the above procedure, we first calculate the Weyr characteristics of each possible Jordan type, which are found in \cref{tab:weyr}.
Starting at the non-degenerate case $\lambda\mu\nu$, the limit point $\lambda^2\mu$ is formed in the exact same way as in the case of two bands.
Formally, this procedure is done satisfying the eigenvalue-merging rule, merging $\mathbf{w}({\lambda})$ and $\mathbf{w}(\nu)$, both being $(1,0,0)$, into $\mathbf{w}'({\lambda})=(1,1,0)$ in agreement with \cref{eq:toJordan}.
Further merging the Jordan blocks and considering the limit point $\lambda^3$ of $\lambda^2 \mu$, the procedure is analogous; the new Weyr characteristic is formed by merging $\mathbf{w}(\lambda)=(1,1,0)$ and $\mathbf{w}(\mu)=(1,0,0)$ into $\mathbf{w}'(\lambda)=(1,1,1)$.
Alternatively, the $\lambda^2\mu$ structure can be ``split'' into $\lambda\lambda\mu$, in accordance with the block-reshaping rule.
Indeed, in $\lambda\lambda \mu$, shown in \cref{tab:weyr}, we find $\mathbf{W}(\lambda) = (2,2,2)$ and $\mathbf{W}(\mu)= (1,1,1)$, while in $\lambda^2 \mu$ we have $\mathbf{W}(\lambda)= (1,2,2)$ and $ \mathbf{W}(\mu)=(1,1,1)$; and cumulative Weyr characteristics do not decrease when approaching the limit point, in agreement with \cref{eq:to-diagonal}.
From the $\lambda\lambda\mu$, following the eigenvalue-merging rule, the FEP $\lambda^2\lambda$ is an appropriate limit point, where the Weyr characteristics $\mathbf{w}({\lambda}) = (2,0,0)$ and $\mathbf{w}({\mu})=(1,0,0)$ are merged to $\mathbf{w}'({\lambda}) = (2,1,0)$.
Finally, what remains is the splitting of $\lambda^3$ into $\lambda^2\lambda$, and the subsequent splitting into $\lambda \lambda \lambda$.
Following the block-reshaping rule, $\lambda\lambda\lambda$, which has $\mathbf{W}(\lambda)=(3,3,3)$, is a limit point of the FEP $\lambda^2\lambda$ with $\mathbf{W}(\lambda)=(2,3,3)$, which is in turn a limit point of $\lambda^3$ with $\mathbf{W}(\lambda)=(1,2,3)$.
The four-band diagram in \cref{eq:fourbandstrat} follows from the same rules.

\begin{table}
    \centering
    \caption{Weyr characteristics $\mathbf{w}(\lambda) = (w_{1}(\lambda), w_{2}(\lambda),w_{3}(\lambda))$ per eigenvalue \(\lambda\), and their cumulative sums for each stratum of the three-band Jordan stratification.}
    \label{tab:weyr}
    \begin{tabular}{c|c|c}
        Structure & $\mathbf{w}$ & \(\mathbf{W}\) (cumulative) \\
        \hline
        \(\lambda\mu\nu\) & 
            \(\mathbf{w}(\lambda) = \mathbf{w}(\mu) = \mathbf{w}(\nu) = (1,0,0)\) &
            \((1,1,1),\ (1,1,1),\ (1,1,1)\) \\
        \hline
        \(\lambda^2\mu\) & 
            \(\mathbf{w}(\lambda) = (1,1,0) \quad
            \mathbf{w}(\mu) = (1,0,0)\) &
            \((1,2,2),\ (1,1,1)\) \\
        \hline
        \(\lambda^3\) & 
            \(\mathbf{w}(\lambda) = (1,1,1)\) &
            \((1,2,3)\) \\
        \hline
        \(\lambda\lambda\mu\) & 
            \(\mathbf{w}(\lambda) = (2,0,0)
            \quad 
            \mathbf{w}(\mu) = (1,0,0)\) &
            \((2,2,2),\ (1,1,1)\) \\
        \hline
        \(\lambda^2\lambda\) & 
            \(\mathbf{w}(\lambda) = (2,1,0)\) &
            \((2,3,3)\) \\
        \hline
        \(\lambda\lambda\lambda\) & 
            \(\mathbf{w}(\lambda) = (3,0,0)\) &
            \((3,3,3)\) \\
    \end{tabular}
\end{table}

\section{Stratification Structure}
\label{app:structure}

In this appendix, we collect the structure of the Jordan stratification used in the main text, and prove \cref{eq:complementHomotopy}.

\subsection{Structure of the Strata}
\label{app:strata}
We say that a stratum $Y$ surrounds a stratum $X$, $Y\to X$, if $X$ lies in the closure $\overline{Y}$, and call $X$ the deeper of the two.
Each stratum is a smooth, connected complex submanifold of $\C^{n\times n}$, which is open in its closure but not closed~\cite{gibsonRegularitySegreStratification1976}.
Intuitively, it is connected since it is the image of a connected space, the invertible matrices $V$ together with the allowed configurations of distinct eigenvalues, under $H=VJV^{-1}$ as in \cref{eq:JordanForm}.
In systems with symmetries, this need no longer hold \cite{yangHomotopySymmetryNonHermitian2024}.
Its closure consists of the stratum together with all deeper strata~\cite{gibsonRegularitySegreStratification1976}, and it is invariant under rescaling, $H\mapsto t H$, so that it is a cone with the zero matrix at its tip, and hence contractible.
This is the frontier condition~\cite{gibsonRegularitySegreStratification1976}: strata touch all-or-nothing, so that if some matrices of a stratum $X$ are limits of matrices of $Y$, all of $X$ is; if one EP$3$ is a limit of EP$2$s, so is every EP$3$.
The complement of the closure, $\overline{X}^\complement$, is open, but should not be confused with the union of the strata surrounding $X$: it also contains strata incomparable to $X$, e.g. $\lambda\lambda\mu \not\in \overline{\lambda^3}$.

Locally, the stratification is as regular as one could hope: it satisfies Whitney's conditions~\cite{gibsonRegularitySegreStratification1976}, such that near any point of $X$, the space of matrices looks like a neighbourhood in $X$, times the normal slice of \cref{sec:universal-degree}. 
It also decomposes under direct sums; the normal slice at a Jordan form is composed of the normal slices at its Jordan blocks~\cite{gibsonRegularitySegreStratification1976}.
Therefore, the normal slice at a point in $X$ depends only on the Jordan type, and not on the specific point, and is given by Arnold's miniversal deformation~\cite{arnoldMatricesDependingParameters1971}.
Hence, the strata are homogeneous: all points of a stratum, and their neighbourhoods, look alike.

The same local structure applies within the normal slice itself: near a point of a surrounding stratum $Y\to X$, the normal slice of $X$ looks like the part of $Y$ it contains times the normal slice of $Y$.
The normal slice of $X$, and with it its shadows, thus contain copies of the normal slices of all strata surrounding $X$.
Finally, for Whitney stratifications, the shadow $\sh{X,Y}$ (known as link in the mathematical literature) is homotopy equivalent to the local homotopy link of Quinn~\cite{quinnHomotopicallyStratifiedSets1988}, which underlies the homotopy theory of stratified spaces.

\subsection{The Fundamental Group of a Stratum}
\label{app:pi1}

We prove that the fundamental group of every stratum $X=\mat(\ldots)$ is the direct product
\begin{equation}\label{eq:pi1Product}
    \pi_1(X) \cong \B_{(L_\alpha)}\times\Z_{\gcd(m_1,\dots,m_q)} .
\end{equation}
Braid and Berry phase are thus independent: every combination occurs, and a Berry phase is unchanged when it is carried around any braid.

We start from the exact sequence \cref{eq:pi1Extension}, which states that $\pi_1(X)$ is built from the braids $\B_{(L_\alpha)}$ and the Berry phases $\Z_{\gcd(m_1,\dots,m_q)}$, but not yet how it combines the two, and proceed in two steps.
We first show that $\pi_1(X)$ is a product at all, i.e., that every element is a unique pair of a braid and a Berry phase, by constructing a so-called \emph{section}.
We then show that this product is direct, i.e., that braids and Berry phases commute.

The relevant map in the sequence \cref{eq:pi1Extension} is $\rho\colon X\to\eigval/\permutations$, taking a matrix and returning its eigenvalues.
A section is a continuous map $s$ in the opposite direction,
\begin{equation}\label{eq:pi1Section}
\begin{tikzcd}
    1 \arrow[r] & T \arrow[r] & \pi_1(X) \arrow[r, "\rho_*"'] & \B_{(L_\alpha)} \arrow[r] \arrow[l, bend right=40, "s_*"'] & 1 ,
\end{tikzcd}
\end{equation}
with $\rho\circ s=\mathrm{id}$, where we denote by $T\cong\Z_{\gcd(m_1,\dots,m_q)}$ the Berry phases, embedded in $\pi_1(X)$.
By exactness, $T$ is the kernel of $\rho_*$, i.e., it consists of the loops along which the eigenvalues return without braiding.
We thus need a map $s$ that turns every configuration of eigenvalues consistently into one matrix of the stratum.
It induces a map $s_*$ that turns every coloured braid of eigenvalues into a reference loop of matrices with exactly this braid.
Any loop in $X$ is then made up of this reference loop, combined with a remainder in $T$ that carries no braid but a Berry phase, which makes $\pi_1(X)$ a semidirect product $T\rtimes\B_{(L_\alpha)}$.

Such a section is provided by the rational canonical form~\cite{omearaAdvancedTopicsLinear2011}.
For a configuration $\lambda_1,\dots,\lambda_r$ of distinct eigenvalues, let $a_{j,1}\geq a_{j,2}\geq\dots$ be the Jordan block sizes of $\lambda_j$ in decreasing order, with $a_{j,l}=0$ beyond its last block.
Let $K$ be the largest number of blocks at any eigenvalue, and define
\begin{equation}\label{eq:rationalCanonical}
    s(\lambda) = C(d_1)\oplus\dots\oplus C(d_K),
    \qq{for}
    d_l(x)=\prod_{j=1}^r (x-\lambda_j)^{a_{j,K+1-l}},
\end{equation}
and $C(d)$ the companion matrix of the monic polynomial $d$.
This $s$ is thus a normal form built only from the eigenvalues, without reference to eigenvectors.
Its entries are polynomials in the eigenvalues, and hence continuous.
By construction, they are symmetric under exchanging eigenvalues of the same Jordan type, which have equal $a_{j,l}$, so that $s$ is well defined on $\eigval/\permutations$.
A companion matrix has a single Jordan block for each distinct root, of the size of its multiplicity.
$s(\lambda)$ is therefore similar to the Jordan matrix with blocks $J_{a_{j,l}}(\lambda_j)$, and eigenvalues $\lambda$, thus lying in $X$.
Hence $\rho\circ s=\mathrm{id}$, and $\rho_*\circ s_*=\mathrm{id}$ on $\B_{(L_\alpha)}$, with base point $H_0=s(\lambda^{(0)})$.
Every loop class of matrices $x\in\pi_1(X)$ thus factors as
\begin{equation}\label{eq:pi1Factor}
    x = \nu(x)\,s_*\rho_*(x), \qquad \nu(x)= x\left[s_*\rho_*(x)\right]^{-1}\in T,
\end{equation}
i.e., into a loop within $T$, followed by the reference loop of rational canonical forms that carries its braid.

For this product to be direct, the order of its factors must not matter, i.e., $T$ must be \emph{central}: every element of $T$ must commute with every element of $\pi_1(X)$.
Physically, a Berry phase picked up before going around a braid must equal the one picked up after it.
To show that two loops $\gamma$ and $\theta$ commute, it suffices to find a map of a square into $X$ whose opposite edges are $\gamma$ and $\theta$, respectively, i.e., a torus in $X$ spanned by the two loops.
The boundary of the square, $\gamma\,\theta\,\gamma^{-1}\theta^{-1}$, is then contracted through its interior, so that $\gamma\,\theta=\theta\,\gamma$ in $\pi_1(X)$.

We construct such a torus for every $\theta\in T$, by first writing $\theta$ as a loop of similarity transformations.
By \cref{eq:fundamentalGroup}, the Berry phase of a loop of similarity transformations $G(t)$ is the winding of $\det G(t)$, modulo $\gcd(m_1,\dots,m_q)$.
With $H_0=V_0JV_0^{-1}$ as in \cref{eq:JordanForm}, the generator of $T$ is therefore represented by
\begin{equation}
    t\mapsto G(t)\,H_0\,G(t)^{-1}, \qquad G(t)=V_0\diag\left(e^{2\pi i t},1,\dots,1\right)V_0^{-1},
\end{equation}
as in the example of \cref{sssec:EP3-three-bands}, and every $\theta\in T$ by a power of it.
For any loop $\gamma$ in $X$ based at $H_0$, consider the map
\begin{equation}
    F(u,t)=G(t)\,\gamma(u)\,G(t)^{-1}, \qquad (u,t)\in[0,1]^2 ,
\end{equation}
which lies in $X$, since conjugation preserves the Jordan type.
Its edges are $F(u,0)=F(u,1)=\gamma(u)$ and $F(0,t)=F(1,t)=G(t)H_0G(t)^{-1}$.
$F$ thus contracts the loop around the boundary of the square, $\gamma\,\theta\,\gamma^{-1}\theta^{-1}$, within $X$.
Hence $[\gamma]\,\theta=\theta\,[\gamma]$ for all $[\gamma]\in\pi_1(X)$, i.e., $T$ is central.
Physically, a closed path of similarity transformations can be applied before, during, or after any other loop in the stratum, and the results are homotopic.

With $T$ central, the factorization \cref{eq:pi1Factor} is compatible with composition: since $\nu(y)$ commutes with $x$, $\nu(xy)=x\,\nu(y)\left[s_*\rho_*(x)\right]^{-1}=\nu(x)\,\nu(y)$.
The map $x\mapsto\big(\nu(x),\rho_*(x)\big)$ is therefore a homomorphism $\pi_1(X)\to T\times\B_{(L_\alpha)}$, with inverse $(\theta,b)\mapsto\theta\,s_*(b)$.
This proves \cref{eq:pi1Product}.

Along loops that exchange eigenvalues, the generalized eigenvectors return permuted, and \cref{eq:ZnBerry} does not apply.
The component $\nu(x)$ then serves as their Berry phase, relative to the reference loop $s_*\rho_*(x)$.

\subsection{The Degree is Universal}
\label{app:degree}

We now prove \cref{eq:complementHomotopy}: for a stratum $X$ of real codimension $c\geq4$, the complement $\overline{X}^\complement$ of its closure has trivial homotopy groups below degree $c-1$, and $\pi_{c-1}(\overline{X}^\complement)\cong\Z$, generated by the small sphere in the normal slice of $X$.
For the only stratum at $c=2$, the EP$2$ stratum, our proof gives only $H_1(\overline{X}^\complement)\cong\Z$, which records the total winding of the established EP$2$ braid invariants.

The complication for this proof lies in the fact that the closure $\overline{X}$ is not a manifold: it is singular precisely at the deeper strata, which form its \emph{frontier} $D=\overline{X}\setminus X$.
We therefore split the space of matrices along the strata as
\begin{equation}
\label{eq:matrixSpaceSplitting}
\begin{tikzcd}[column sep=large, execute at end picture={
    \draw[decorate, decoration={brace, amplitude=5pt}]
        ([xshift=-2pt]I.west) -- ([xshift=-2pt]I.west |- S.west)
        node[midway, left=7pt] {$\overline{X}^\complement$};
    \draw[decorate, decoration={brace, amplitude=5pt}]
        ([yshift=-4pt]D.south |- X.south) -- ([yshift=-4pt]X.south)
        node[midway, below=7pt] {$\overline{X}$};
    \draw[decorate, decoration={brace, amplitude=5pt}]
        ([xshift=5pt,yshift=4pt]S.north west) -- ([yshift=4pt]X.north |- S.north)
        node[midway, above=7pt] {$U=\C^{n\times n}\setminus D$};
}]
    |[alias=S]| \text{surrounding} & |[alias=X]| X & |[alias=D]| D \\
    |[alias=I]| \text{incomparable}
    \arrow[from=1-1, to=2-1]
    \arrow[from=1-1, to=1-2]
    \arrow[from=1-2, to=1-3]
\end{tikzcd}
\end{equation}
and begin with an argument for why the frontier may be removed.
This allows us to compute the homotopy groups of $\overline{X}^\complement=U\setminus X$, the complement of a smooth submanifold, with standard tools: a tubular neighbourhood, the Thom isomorphism, and the Hurewicz theorem.

\subsubsection{Removing the Frontier}
In \cref{sec:shadows}, we argued that the non-trivial topology of a stratum originates in what is removed from its contractible closure.
The same logic applies here, at the level of the whole space of matrices: $\C^{n\times n}$ is contractible, and the topology of $\overline{X}^\complement$ arises from removing $\overline{X}$.
We remove it in two stages, using that removing a set of codimension $q$ creates new topology only from degree $q-1$ on, just as removing a point from $\mathbb{R}^3$ creates a non-contractible two-sphere, but leaves every loop contractible.
The frontier, of codimension at least $c+2$, is therefore too thin to affect the homotopy groups up to degree $c$, while removing the smooth stratum $X$ of codimension $c$ afterwards creates exactly the class in degree $c-1$ that we are after.

By the frontier condition (\cref{app:strata}), the frontier $D$ is a union of strata deeper than $X$.
$D$ is closed, since $X$ is open in its closure.
Each of the strata in $D$ has codimension at least $c+2$: codimensions are even (\cref{eq:codim}), and they increase strictly from a stratum to any stratum in its closure, so that $D$ is a finite union of submanifolds of real codimension at least $c+2$.
By general position, a $k$-sphere in $\C^{n\times n}$ can be moved off $D$ whenever $k<c+2$, and its contraction, a $(k+1)$-dimensional ball, whenever $k+1<c+2$~\cite[Thm.~3.2.5]{hirschDifferentialTopology1976}.
As the space of matrices is contractible, every $k$-sphere in $U$ can thus be contracted within $U$ for $k\leq c$, i.e.,
\begin{equation}\label{eq:UConnected}
    \pi_k(U)=0 \qquad \text{for } k\leq c .
\end{equation}
Within $U$, the stratum $X$ is closed, as $\overline{X}\cap U=X$, and it is a smooth, connected submanifold of real codimension $c$ (\cref{app:strata}), whose normal bundle is complex, and hence oriented.
Its complement in $U$ is exactly $\overline{X}^\complement$, so that removing the frontier has reduced the problem to the complement of a smooth submanifold in a highly connected space.

\subsubsection{The Complement of a Smooth Submanifold}

Removing the smooth submanifold $X$ from $U$ now works like removing a point from $\mathbb{R}^c$: near $X$, the space looks like $X$ times its normal slice, and removing $X$ leaves, in each normal slice, the small sphere around it.
To make this precise, we use a tubular neighbourhood $N$ of $X$ in $U$~\cite[Thm.~4.5.2]{hirschDifferentialTopology1976}, a disc bundle over $X$ whose fibres are small discs in the normal slices.
By excision, removing $X$ only changes the topology within $N$, and the Thom isomorphism for its oriented normal bundle~\cite{hatcherAlgebraicTopology2002} gives
\begin{equation}
    H_k\big(U,\overline{X}^\complement\big) \cong H_k(N, N\setminus X) \cong H_{k-c}(X) .
\end{equation}
In the long exact sequence of the pair $(U,\overline{X}^\complement)$, the homology of $U$ vanishes in degrees $1\leq k\leq c$ by \cref{eq:UConnected}, so that the connecting map is an isomorphism,
\begin{equation}\label{eq:complementHomology}
    H_k\big(\overline{X}^\complement\big)\cong H_{k+1}\big(U,\overline{X}^\complement\big)\cong H_{k+1-c}(X), \qquad 1\leq k\leq c-1 .
\end{equation}
This vanishes for $k<c-1$, while for $k=c-1$ it is $H_0(X)\cong\Z$, as $X$ is connected.
The generator is the image of a single fibre of $N$, a small disc in the normal slice, whose boundary is precisely the small sphere on which we defined the universal degree in \cref{sec:universal-degree}; the complex orientation of the normal bundle fixes its sign, consistently with \cref{eq:BochnerMartinelli}.
For $c\geq4$, loops and their contractions, of dimensions one and two, can moreover be moved off $X$ by general position, so that $\overline{X}^\complement$ is simply connected, as $U$ is, and the Hurewicz theorem~\cite{hatcherAlgebraicTopology2002} turns \cref{eq:complementHomology} into \cref{eq:complementHomotopy}.

For the EP$2$ stratum, $c=2$, \cref{eq:complementHomology} still holds, but $\overline{X}^\complement$ is not simply connected, its fundamental group being the braid group; only its abelianization, $H_1(\overline{X}^\complement)\cong\Z$, the total winding of the braid, survives.

\subsection{Proof of the Parity Rule}
\label{app:parity}
We now prove the parity rule, \cref{eq:parityRule}, for a ring of EP$2$s in a two-band model.
The stratum $X=\lambda^2$ is that of the EP$2$s, of codimension $c=2$. 
Its frontier, i.e., the set of deeper strata in its closure, consists only of the diabolic points.
The space $U$ of $2\times2$ matrices without them, contains just $X$ and the non-degenerate matrices $\overline{X}^\complement=\lambda\mu$.
The proof proceeds in two steps: we first show that a two-sphere in $\lambda\mu$ is classified by its Chern number modulo two, and that this class is determined, for the boundary of a thin tube around a loop in $\lambda^2$, by the Berry phase of the loop; we then deform the sphere around exceptional ring $R$ into such a boundary.

Transport around an EP$2$ exchanges the two bands, and thereby reverses the sign of the Chern number, so that a two-sphere of non-degenerate matrices determines its Chern number only modulo two.
Topologically, this is the statement that $H_2(\lambda\mu)\cong\Z_2$, which we derive from the long exact sequence of the pair $(U,\lambda\mu)$, as for \cref{eq:complementHomology}, one degree higher.
By the Thom isomorphism, a relative class in $H_3(U,\lambda\mu)\cong H_1(\lambda^2)$ is a loop in $\lambda^2$, thickened by small discs normal to it, and the connecting map $H_3(U,\lambda\mu)\to H_2(\lambda\mu)$ takes it to its boundary: the torus around the loop.
This map is an isomorphism if the neighbouring groups $H_3(U)$ and $H_2(U)$ vanish, which they do, since $U$, the space of $2\times2$ matrices without the diabolic points, is $\C^4$ without a complex line, and thus homotopic to $S^5$.
Hence $H_2(\lambda\mu)\cong H_1(\lambda^2)=\Z_2$: every two-sphere of non-degenerate matrices is, up to homology, the torus around a loop in $\lambda^2$, and its Chern number modulo two is determined by the class of that loop, i.e., by its Berry phase.

Now consider a sphere enclosing the ring $R$.
Removing a thin tube around the ring, the sphere can be deformed into the torus $T_R$ around it, without changing its Chern number.
This torus is the tube over the loop $R$ in $\lambda^2$, wrapped $\deg_{\lambda^2}$ times, since the small loop around the ring winds $\deg_{\lambda^2}$ times around the EP$2$s.
Its Chern number modulo two is therefore $\deg_{\lambda^2}$ times that of a single wrapping, $\phi/\pi$, which is \cref{eq:parityRule}.

In terms of cohomology, the rule pairs two classes on $T_R$: the Berry class $\beta\in H^1(\lambda^2;\Z_2)$, evaluated along the ring, and the winding $\theta$ of the eigenvalues, evaluated on the small loop $S^1$ around it,
\begin{equation}\label{eq:parityRuleCup}
    C \equiv \big\langle \beta\smile\theta,\,[T_R]\big\rangle
      = \big\langle\beta,[R]\big\rangle\,\big\langle\theta,[S^1]\big\rangle
      = \frac{\phi}{\pi}\cdot\deg_{\lambda^2} \pmod 2 .
\end{equation}
Since $\beta$ takes values in $\Z_2$, this relation cannot be lifted to integers, which is why it fixes only the parity of the Chern number.

\section{Stabilizers of General Jordan Forms}
\label{app:stabilizer}
In this appendix, we derive the homotopy type of the stabilizer $Z$ stated in \cref{eq:StabilizerHomotopicalFull}, as well as the form of its determinant, which determines the map $\iota_*$ in \cref{Sec:HomGrp}.
Since Jordan blocks with different eigenvalues decouple (see \cref{eq:stabilizer-splitting}) it is sufficient to consider blocks that all share the same eigenvalue $\lambda$, that is, the Jordan form $J_{n_1}(\lambda)\oplus\dots\oplus J_{n_p}(\lambda)$.
Each Jordan block decomposes as $J_m(\lambda) = \lambda\id_m + N_m$, where $N_m = J_m(0)$ is the nilpotent $m\times m$ matrix, with ones on the superdiagonal and zeros elsewhere, satisfying $N_m^m = 0$.
Since $\lambda\id$ commutes with every matrix, a matrix commutes with $J_{n_1}(\lambda)\oplus\dots\oplus J_{n_p}(\lambda)$ if and only if it commutes with $N_{n_1}\oplus\dots\oplus N_{n_p}$; the stabilizer therefore does not depend on the value of $\lambda$.

A matrix $V_S$ commutes with $J_{n_1}(\lambda)\oplus\dots\oplus J_{n_p}(\lambda)$ if and only if it has the block form~\cite{omearaAdvancedTopicsLinear2011}
\begin{equation}\label{eq:GeneralCentralizer}
    V_S = \begin{pmatrix}
        V_{11} & \dots & V_{1p}\\
        \vdots & \ddots & \vdots\\
        V_{p1} & \dots & V_{pp}
    \end{pmatrix},
\end{equation}
where the block $V_{ij}$ has size $n_i\times n_j$ and is of the form
\begin{equation}\label{eq:NonSquareCentralizer}
    V_{ij} =
    \begin{cases}
        U, & n_i = n_j,\\[2pt]
        \begin{pmatrix} 0 & U \end{pmatrix}, & n_i < n_j,\\[2pt]
        \begin{pmatrix} U \\ 0 \end{pmatrix}, & n_i > n_j.
    \end{cases}
\end{equation}
Here, $U$ is a square upper triangular Toeplitz matrix of size $\min(n_i,n_j)$, that is, an upper triangular matrix that is constant along each diagonal.
Equivalently, $U$ is a polynomial in the nilpotent matrix $N$ of the same size,
\begin{equation}\label{eq:ToeplitzPolynomial}
    U = u_1\id + u_2 N + u_3 N^2 + \dots, \qquad u_1, u_2, \ldots \in \C,
\end{equation}
where the sum terminates since $N^{\min(n_i,n_j)} = 0$, exactly as for a single Jordan block in \cref{eq:JordanCentralizer}.
In particular, blocks of the same size are polynomials in the same matrix $N$, and therefore commute with each other.

Beyond this commutation requirement, matrices must be invertible in order to lie in the stabilizer $Z$.
We therefore compute $\det V_S$ below, beginning with Jordan blocks of different sizes (\cref{app:diffsize}) and concluding with blocks of the same size (\cref{app:samesize}).
In both cases, the determinant depends only on the leading coefficients $u_1$ of some of the blocks, while all remaining coefficients are free complex numbers.
These can be continuously set to zero without changing the determinant, so $Z$ is homotopy equivalent to the group formed by the leading coefficients alone; this is the topologically relevant part referred to in \cref{subsec:Classify}.

\subsection{Different Size Blocks} \label{app:diffsize}
We first consider two Jordan blocks $J_{n_1}(\lambda)\oplus J_{n_2}(\lambda)$ of different sizes sharing an eigenvalue, choosing without loss of generality $n_1 > n_2$.
We denote the four blocks $V_{11}$, $V_{12}$, $V_{21}$, and $V_{22}$ of \cref{eq:GeneralCentralizer} by $A$, $B$, $C$, and $D$, so that
\begin{equation}\label{eq:2x2Centralizer}
    V_S = \begin{pmatrix}
        A & B\\
        C & D
    \end{pmatrix}.
\end{equation}
By \cref{eq:NonSquareCentralizer}, the off-diagonal blocks are
\begin{equation}
    B = \begin{pmatrix} \tilde B \\ 0_{(n_1-n_2)\times n_2} \end{pmatrix}, \qquad
    C = \begin{pmatrix} 0_{n_2\times(n_1-n_2)} & \tilde C \end{pmatrix},
\end{equation}
where $A$ is a polynomial in $N_{n_1}$, while $\tilde B$, $\tilde C$, and $D$ are polynomials in $N_{n_2}$,
\begin{align}
    A &= a_1\id_{n_1} + a_2 N_{n_1} + \dots + a_{n_1}N_{n_1}^{n_1-1}, \nonumber\\
    \tilde B &= b_1\id_{n_2} + b_2 N_{n_2} + \dots + b_{n_2}N_{n_2}^{n_2-1}, \nonumber\\
    \tilde C &= c_1\id_{n_2} + c_2 N_{n_2} + \dots + c_{n_2}N_{n_2}^{n_2-1}, \nonumber\\
    D &= d_1\id_{n_2} + d_2 N_{n_2} + \dots + d_{n_2}N_{n_2}^{n_2-1}.
\end{align}
For example, for the FEP $\lambda^2\lambda$, that is, $J_2(\lambda)\oplus J_1(\lambda)$, this gives the stabilizer discussed in \cref{subsec:Classify},
\begin{equation}
    V_S = \begin{pmatrix}
        a_1 & a_2 & b_1\\
        0 & a_1 & 0\\
        0 & c_1 & d_1
    \end{pmatrix},
\end{equation}
whose determinant is $a_1^2 d_1$.

In general, the determinant is
\begin{equation}\label{eq:DiffSizeDet}
    \det V_S = a_1^{n_1} d_1^{n_2}.
\end{equation}
To see this, note that $V_S$ commutes with $N=N_{n_1}\oplus N_{n_2}$, and therefore maps each $\ker N^\ell$ into itself; in a basis adapted to $\ker N\subset\ker N^2\subset\dots$, it is block upper triangular.

The matrix $V_S$ is therefore invertible if and only if $a_1 \neq 0$ and $d_1 \neq 0$, while all other coefficients are arbitrary complex numbers.
Setting these to zero continuously does not change the determinant and deforms $V_S$ into $a_1\id_{n_1}\oplus d_1\id_{n_2}$, so
\begin{equation}
    Z\left[J_{n_1}(\lambda)\oplus J_{n_2}(\lambda)\right] \simeq \GL_1(\C)\times\GL_1(\C),
\end{equation}
in agreement with \cref{eq:StabilizerHomotopicalFull} for two singlets.
Moreover, by \cref{eq:DiffSizeDet}, a loop along which $a_1$ and $d_1$ wind $l_1$ and $l_2$ times around the origin gives a determinant that winds $n_1 l_1 + n_2 l_2$ times, which is the map $\iota_*$ of \cref{Sec:HomGrp}.
The same reasoning extends to any number of blocks of pairwise different sizes, with one factor $\GL_1(\C)$ per block.

\subsection{Same Size Blocks} \label{app:samesize}
We now consider $k$ Jordan blocks of the same size $m$ sharing an eigenvalue, $J_m(\lambda)\oplus\dots\oplus J_m(\lambda)$.
In the language of \cref{subsec:Classify}, they form a single Jordan multiplet.
In the simplest case, $m=1$, this is the diagonal matrix $\lambda\id_k$, which commutes with every matrix, so the stabilizer consists of all invertible matrices,
\begin{equation}
    Z\left[J_1(\lambda)\oplus\dots\oplus J_1(\lambda)\right] = \GL_k(\C).
\end{equation}

For larger blocks, we start with two blocks, $J_m(\lambda)\oplus J_m(\lambda)$, and write $V_S$ in terms of the blocks $A$, $B$, $C$, and $D$ as in \cref{eq:2x2Centralizer}.
By \cref{eq:NonSquareCentralizer}, all four blocks are now polynomials in the same matrix $N_m$, $A = a_1\id_m + a_2 N_m + \dots + a_m N_m^{m-1}$, and similarly for $B$, $C$, and $D$ with coefficients $b_i$, $c_i$, and $d_i$.
In particular, the blocks commute with each other, so the determinant simplifies to
\begin{equation}
    \det V_S = \det(AD - BC).
\end{equation}
Since products of polynomials in $N_m$ are again polynomials in $N_m$, so is $AD - BC$, with constant term $a_1 d_1 - b_1 c_1$.
For $m = 2$, for example,
\begin{align}
    AD - BC &= (a_1 d_1 - b_1 c_1)\id_2 + (a_1 d_2 + a_2 d_1 - b_1 c_2 - b_2 c_1) N_2 \nonumber\\
    &= \begin{pmatrix}
        a_1 d_1 - b_1 c_1 & a_1 d_2 + a_2 d_1 - b_1 c_2 - b_2 c_1\\
        0 & a_1 d_1 - b_1 c_1
    \end{pmatrix}.
\end{align}
In general, $AD - BC$ is upper triangular with $a_1 d_1 - b_1 c_1$ in all $m$ diagonal entries, and therefore
\begin{equation}\label{eq:SameSizeDet}
    \det V_S = (a_1 d_1 - b_1 c_1)^m = (\det M)^m, \qquad
    M = \begin{pmatrix} a_1 & b_1\\ c_1 & d_1 \end{pmatrix},
\end{equation}
where $M$ is the matrix formed by the leading coefficients of the four blocks.

For $k>2$ blocks, the argument of \cref{app:diffsize} applies directly: $V_S$ maps each $\ker N^\ell$ into itself, and its diagonal block on each of the $m$ quotients $\ker N^\ell/\ker N^{\ell-1}$ is the $k\times k$ matrix $M$ of leading coefficients of the blocks $V_{ij}$, so that again $\det V_S=(\det M)^m$.

The matrix $V_S$ is therefore invertible if and only if $M \in \GL_k(\C)$, while all other coefficients are arbitrary.
Setting these to zero continuously does not change the determinant and leaves only the leading coefficient in each block, so
\begin{equation}
    Z\left[J_m(\lambda)\oplus\dots\oplus J_m(\lambda)\right] \simeq \GL_k(\C),
\end{equation}
independently of $m$.
The block size enters only through the determinant: by \cref{eq:SameSizeDet}, a loop along which $\det M$ winds $l$ times around the origin gives a determinant $\det V_S$ that winds $ml$ times, so the inclusion maps $\pi_1[\GL_k(\C)] = \Z$ onto $m\Z$.
This is the factor $m_i$ in the map $\iota_*$ of \cref{Sec:HomGrp}.

Combining both cases, the blocks at each eigenvalue fall into groups of equal size, which are the Jordan multiplets of \cref{subsec:Classify}: a group of $k_i$ blocks of common size $m_i$ is a multiplet of length $k_i$ and size $m_i$.
A general Jordan form with $q$ multiplets therefore has $\det V_S = \prod_{i=1}^q (\det M_i)^{m_i}$, with $M_i\in\GL_{k_i}(\C)$ the leading coefficients of the $i$th multiplet, and the stabilizer is given by \cref{eq:StabilizerHomotopicalFull}.

\section{Further Examples}
\label{app:examples}
\begin{table}[tbp]
\centering
\caption{The degeneracies of this section.
In generic families, each degeneracy $X$ of codimension $c$ is protected by its universal degree $\deg_X$, defined on the sphere $S^{c-1}$ around it in its normal slice (\cref{sec:universal-degree}).
The shadow invariants are the footprints that $X$ leaves in its surrounding strata, listed by stratum and homotopy group (\cref{sec:shadows}).
For EP$2$s, the shadow is the full loop around them, and the abelianization $\mathrm{Ab}$ of their braid is their universal degree.}
\label{tab:field-guide}
\small
\renewcommand{\arraystretch}{1.25}
\begin{tabular}{l c c p{0.42\linewidth} l}
\hline
Degeneracy & $c$ & $\deg_X$ on & Shadow invariants & Models \\
\hline
\multicolumn{5}{l}{\emph{Two bands}} \\
EP$2$, $\lambda^2$ & 2 & $S^1$ & $\lambda\mu$: $\pi_1=\B_2\cong\Z$ (braid$=\deg_{\lambda^2}$) & $H^{\text{ring}}_{p,q}$ \\
DP, $\lambda\lambda$ & 6 & $S^5$ & $\lambda^2$: $\pi_1=\Z_2$ (Berry phase), $\pi_3=\Z$ \newline $\lambda\mu$: $\pi_2=\Z$ (Chern number) & via rings \\
\hline
\multicolumn{5}{l}{\emph{Three bands}} \\
EP$2$, $\lambda^2\mu$ & 2 & $S^1$ & $\lambda\mu\nu$: $\pi_1=\B_3$ (braid, $\mathrm{Ab}=\deg_{\lambda^2\mu}$) & $H_{\text{ER},3}$ \\
EP$3$, $\lambda^3$ & 4 & $S^3$ & $\lambda^2\mu$: $\pi_1=\B_{(1,1)}\cong\Z$ (pure braid) & $H^{\lambda^2\mu}_{\text{EP3}}$, $H^{\lambda^2\mu}_{\text{rec}}$ \\
DP, $\lambda\lambda\mu$ & 6 & $S^5$ & $\lambda^2\mu$: $\pi_3=\Z$ \newline $\lambda\mu\nu$: $\pi_2=\Z$ (Chern number) & \\
FEP, $\lambda^2\lambda$ & 8 & $S^7$ & $\lambda\lambda\mu$: $\pi_1=\B_{(1,1)}\cong\Z$ (pure braid) \newline $\lambda^3$: $\pi_1=\Z_3$ (Berry phase), $\pi_3=\Z$ & $H^{\lambda^3}_{\text{FEP}}$, $H^{\lambda\lambda\mu}_{\text{FEP}}$, $H^{\lambda^3}_{\Z_3}$ \\
3-DP, $\lambda\lambda\lambda$ & 16 & $S^{15}$ & $\lambda^2\lambda$: $\pi_2=\Z$ (Chern number), $\pi_3=\Z$ & \\
\hline
\multicolumn{5}{l}{\emph{Four bands}} \\
EP$3$, $\lambda^3\mu$ & 4 & $S^3$ & $\lambda^2\mu\nu$: $\pi_1=\B_{(1,2)}$ (coloured braid) & $H^{\lambda^2\mu\nu}_{\text{merge}}$ \\
$\lambda^2\mu^2$ & 4 & $S^3$ & $\lambda^2\mu\nu$: $\pi_1=\B_{(1,2)}$ (exchange $\sigma_{\mu\nu}$) & $H^{\lambda^2\mu\nu}_{\text{merge}}$ \\
EP$4$, $\lambda^4$ & 6 & $S^5$ & $\lambda^2\mu^2$: $\pi_1=\B_2\times\Z_2$ (braid, Berry phase) & $H^{\lambda^2\mu^2}_{\text{EP4}}$, $H^{\lambda^4}_{\Z_4}$ \\
\hline
\end{tabular}
\end{table}
 
Having established the universal degree and the shadow invariants of the Jordan stratification, we now apply them to the strata of two, three, and four bands, following the stratification diagrams.
\Cref{tab:field-guide} summarizes the result.
Any generically occurring degeneracy is protected by its universal degree, defined on a small sphere in its normal slice. 
The shadow invariants are what it leaves in the less degenerate strata around it, and thus what can be measured on loops and spheres within them.
For each degeneracy, we state these and illustrate them in explicit models.
In this way, the established invariants of exceptional points reappear as shadow invariants (braids, Chern numbers, and quantized Berry phases), while the same scheme extends to degeneracies that have not been classified before, such as fragmented exceptional points.

\subsection{Two Bands}
\label{sec:2bandTopologyAgain}
As we have seen previously, the case of two eigenvalues hosts two different kinds of degeneracies: EP$2$s, where two eigenvalues coalesce into a single Jordan block, $\lambda^2$, and diabolic points, $\lambda\lambda$, where two eigenvalues coincide but the operator remains diagonalizable.
The classification reviewed in \cref{sec:EP2Review} captures the codimension-two EP$2$s, but, similarly to the case of multifold EPs, misses the codimension-six diabolic points.
\Cref{eq:ThreeBandStrat} indicates that the space of diabolic points $\lambda\lambda$ lies in the closure of the space of EPs $\lambda^2$, which again is in the closure of the space of non-degenerate matrices $\lambda\mu$.
Their shadow invariants are summarized in the Jordan stratification diagram
\begin{equation}
\begin{tikzcd}[column sep=huge]
	{\lambda\mu} \\
	{\lambda^2} & {\lambda\lambda,}
	\arrow["{\B_2\cong\Z}"', from=1-1, to=2-1]
	\arrow["{\substack{\pi_1(\lambda^2)=\Z_2\\ \pi_3(\lambda^2)=\Z}}"', from=2-1, to=2-2]
	\arrow["{\pi_2(\lambda\mu)=\Z}", dashed, from=1-1, to=2-2]
\end{tikzcd}
\end{equation}
where each arrow is labelled by the shadow invariants that the deeper stratum leaves in the surrounding one; the dashed arrow follows from the other two, but is drawn since it carries the Chern number.
 
\subsection{Three Bands}
\label{sec:threebandagain}
With the addition of a third band, the Jordan stratification becomes somewhat more involved.
The lowest homotopy groups of the (now six) strata are presented in \cref{tab:3band-invariants}.
The focus of this section is to explain these topological features, and provide select useful illustrations of them in concrete example models.
The complete Jordan stratification diagram takes the form
\begin{equation}
    \begin{tikzcd}[column sep=huge]
	{\lambda\mu\nu} \\
	{\lambda^2\mu} & {\lambda\lambda\mu} \\
	{\lambda^3} & {\lambda^2\lambda} & {\lambda\lambda\lambda,}
	\arrow["{\B_3}"', from=1-1, to=2-1]
	\arrow["{\pi_3(\lambda^2\mu)=\Z}"', from=2-1, to=2-2]
	\arrow["{\pi_2(\lambda\mu\nu)}", dashed, from=1-1, to=2-2]
	\arrow["{\B_{(1,1)}}"', from=2-1, to=3-1]
	\arrow["{\B_{(1,1)}}", from=2-2, to=3-2]
	\arrow["{\pi_2(\lambda\lambda\mu)}", dashed, from=2-2, to=3-3]
	\arrow["{\substack{\pi_1(\lambda^3)=\Z_3\\ \pi_3(\lambda^3)=\Z}}"', from=3-1, to=3-2]
	\arrow["{\pi_2(\lambda^2\lambda)=\Z}"', from=3-2, to=3-3]
\end{tikzcd}
\end{equation}
where each arrow is labelled by the shadow invariants that the deeper stratum leaves in the surrounding one.
As in two bands, the dashed arrows carry the Chern numbers.
However, the $\Z_2$ Berry phase of two bands is absent from the arrow $\lambda^2\mu\to\lambda\lambda\mu$, trivialized on the addition of a third band.
 
Below we dissect this diagram arrow by arrow, starting with the most common degeneracies and following the diagram.
As in two bands, we first present the invariants of the EP$2$s and of their rings, and then trace them to the diabolic points.
The EP$3$s and FEPs then repeat this pattern one level deeper.

\subsubsection{Rings in Three Bands}
\label{ssec:rings-three-bands}

The most common degeneracies are still the codimension-two EP$2$s, $\lambda^2\mu$, emerging as degeneracies in the $\lambda\mu\nu$ stratum.
The notable difference compared to the case of two bands manifests in the corresponding fundamental group of the $\lambda\mu\nu$ stratum surrounding the EP$2$.
This is now given by the braid group of three strands, $\B_3$, instead of $\B_2 \cong \Z$; the charges of the EP$2$s become non-abelian. 
EP$2$s are special in this respect: being the second least degenerate stratum, they are surrounded by non-degenerate matrices alone, so that their shadow $\sh{\lambda^2\mu,\lambda\mu\nu}$ is the full loop around them, and their shadow invariant is the complete braid.
The universal degree retains only the braid's abelian part, the total number of exchanges (see \cref{sec:universal-degree}).
EP$2$s whose degrees cancel may still carry braids that do not, such as $\sigma_1$ and $\sigma_2^{-1}$.
For EP$2$s, it is therefore the non-abelian braid rather than the degree that decides whether they can annihilate upon merging~\cite{patilMeasuringKnotNonHermitian2022,konigBraidprotectedTopologicalBand2023,wangObservationBraidProtectedUnpaired2026}; for all deeper strata, the universal degree is the complete invariant on the full sphere around them [see \cref{eq:complementHomotopy}].
While the Chern numbers given by the $\pi_2$-group remain, still carried by the shadow of the diabolic points (now $\sh{\lambda\lambda\mu,\lambda\mu\nu}$), an additional difference comes from the stratum corresponding to the EP$2$ space itself, $\lambda^2\mu$.
The unstable $\Z_2$ torsion-type invariant has been replaced by the pure braid group on two strands, $\B_{(1,1)}$, which is stable.
This pure braid is the shadow invariant of the EP$3$s.
What it implies for EP$2$ rings is discussed with the diabolic points below.

\begin{figure}[tbp]
    \centering
    \includegraphics[width=\linewidth]{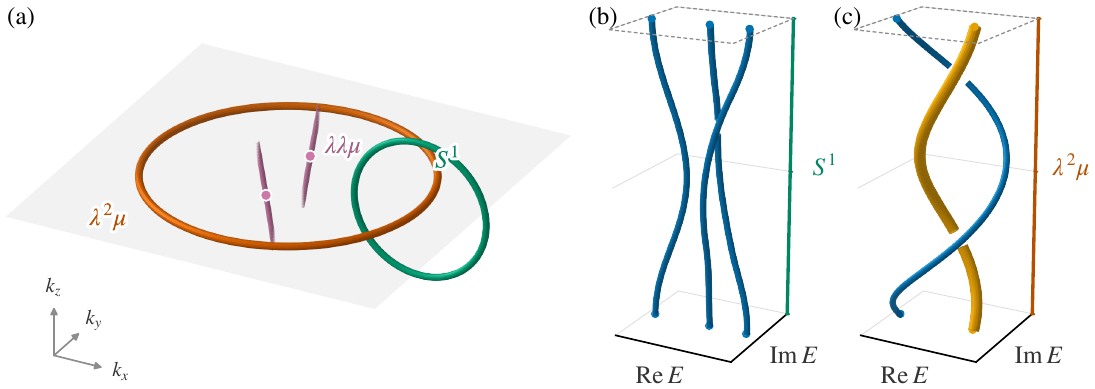}
    \caption{The EP$2$ ring of the three-band model $H_{\text{ER},3}$ in \cref{eq:threeBandEP2ring}.
    (a)~The ring (red) in the plane $k_z=0$ (grey), with a loop $S^1$ (green) linking it.
    Since the third band is decoupled, the model also hosts two lines of diabolic points $\lambda\lambda\mu$ (purple), at which the third eigenvalue meets one of the other two; they thread the ring, piercing its plane at the two marked points, and are absent in generic models.
    (b)~Along $S^1$, $\lambda_1$ and $\lambda_2$ exchange while $\lambda_3$ stays apart: the generator $\sigma_1\in\B_3$.
    (c)~Along the ring itself, the twofold eigenvalue $\lambda_1=\lambda_2$ (orange) and $\lambda_3$ (blue) wind once around each other: the full twist in $\B_{(1,1)}$, as in \cref{fig:ep3}(c).
    The time axis of each braid is the loop it runs along.}
    \label{fig:ep2ring-3band}
\end{figure}

These features are present in the example model 
\begin{align}\label{eq:threeBandEP2ring}
    H_{\text{ER},3}(\mathbf{k}) = \begin{pmatrix}
        k_x+ik_y  & 1 & 0\\
        k_x^2+k_y^2-\epsilon^2+ik_z & k_x+ik_y  & 0\\
        0 & 0 & -2(k_x+ik_y )
    \end{pmatrix}.
\end{align}
This three-band model hosts a ring of EP$2$s in the $k_z=0$ plane at $ k_x^2+k_y^2=\epsilon^2$ (\cref{fig:ep2ring-3band}~(a)). 
On the EP$2$ ring, the eigenvalues may be parametrized as
\begin{equation}
    \lambda_1=\lambda_2 = |\epsilon|e^{i2\pi t}, \quad \lambda_3 = -2|\epsilon|e^{i2\pi t},
\end{equation}
with $k_x+ik_y=|\epsilon|e^{i2\pi t}$, and $0\leq t \leq 1$.
Along the loop defined by varying $t$, $\lambda_{1,2}$ exchange places with $\lambda_3$ twice, thus forming a pure braid of two strands; this braid is illustrated in \cref{fig:ep2ring-3band}~(c).
The $\B_3$-invariant becomes apparent upon tracking the eigenvalues along the loop defined by $(k_x,k_y,k_z) = \left[r\cos(2\pi t)+\epsilon,0,r\sin(2\pi t)\right]$, which winds around the EP$2$ ring.
This braid invariant is also depicted in \cref{fig:ep2ring-3band}~(b).

\subsubsection{Diabolic Points}
Next comes the codimension-six diabolic point $\lambda\lambda\mu$, which is found to emerge as a codimension-four degeneracy in $\lambda^2\mu$. 
Since this merely marks a change within the $2\times 2$ Jordan block, the corresponding topological properties are largely the same as for the diabolic point in two-band systems studied in \cref{ssec:same-source}: its normal slice, and thus its universal degree, are unchanged (see \cref{sec:universal-degree}), its shadow invariant in $\lambda^2\mu$ is given by the third homotopy group $\pi_3(\lambda^2\mu)=\pi_3\left[\U(3)\right]=\Z$, and $\sh{\lambda\lambda\mu,\lambda\mu\nu}$ still carries the Chern number.

One difference is the $\Z_2$ Berry phase.
Since $\pi_1(\lambda^2\mu)=\B_{(1,1)}$ has no torsion, the loop with Berry phase $\pi$ in $\sh{\lambda\lambda\mu,\lambda^2\mu}\cong\mathbb{RP}^3$ becomes contractible in $\lambda^2\mu$, as the phase of the generalized eigenvectors can be compensated by that of the third band (see \cref{Sec:HomGrp}).
EP$2$ rings in three bands are therefore protected by their universal degree and Chern number alone, and the parity rule of \cref{eq:parityRule} has no three-band counterpart: 
the exceptional ring of \cref{eq:exceptionalRing} and $H^{\text{ring}}_{2,1}$, with a third band added far away, carry neither a conserved Berry phase nor a pure braid along the ring, but have Chern numbers one and two.

The pure braid along the ring of $H_{\text{ER},3}$, in contrast, is a shadow invariant of the EP$3$s. 
It prevents the ring from contracting trivially, but not from shrinking onto an EP$3$.
Unlike the diabolic point, such an EP$3$ is of codimension four, and is therefore met by generic one-parameter deformations of three-dimensional families, in which the ring can shrink onto an EP$3$.

\subsubsection{Threefold Exceptional Points}\label{sssec:EP3-three-bands}
\begin{figure}[tbp]
    \centering
    \includegraphics[width=\linewidth]{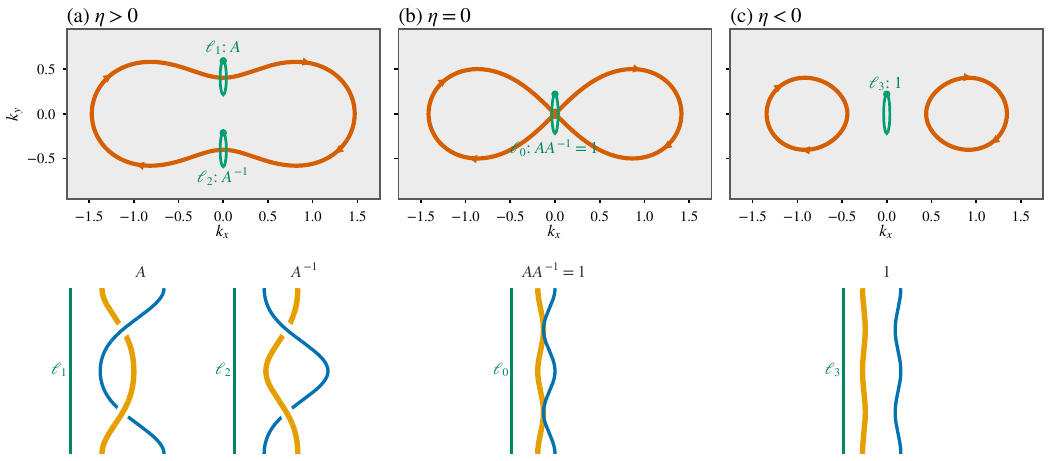}
    \caption{EP$3$ rings and their reconnection in the model of \cref{eq:cassiniModel}, for $c=1$ and $\eta=0.35$, $0$, and $-0.35$.
    Top: the ring $a_{\text{rec}}(\mathbf{k})=0$ (red) in the plane $k_z=0$ (grey), a loop winding around it in the right-handed sense carries the full twist $A\in\B_{(1,1)}$, which witnesses the universal degree of its EP$3$s [cf.~\cref{fig:ep3}(c)].
    The loops $\ell_i$ (green) lie in planes of constant $k_x$.
    Bottom: eigenvalues along each loop $\ell_i$, with the loop as the time axis (green), $\mathrm{Re}\,E$ to the right, and $\mathrm{Im}\,E$ into the page.
    Twofold degenerate eigenvalue $-a_{\text{rec}}$ shown in orange, and single $2a_{\text{rec}}$ in blue.
    (a)~A single ring with a waist. Its two segments at the waist are antiparallel, so $\ell_1$ and $\ell_2$ carry $A$ and $A^{-1}$.
    (b)~At $\eta=0$, the segments touch. The crossing is an ordinary EP$3$, a single $3\times3$ Jordan block, and the loop $\ell_0$ around it carries $AA^{-1}=1$.
    (c)~After the reconnection, a loop $\ell_3$ at the same position as $\ell_0$ encloses no EP$3$ and carries the trivial braid, while each of the two rings, by its orientation, still carries the full twist $A$.
    }
    \label{fig:ring-reconnection}
\end{figure}

Moving further along the stratification diagram, the second most common degeneracies are the EP$3$s, the $\lambda^3$ stratum.
They are protected by their universal degree, and their shadow invariants, the coloured braids in $\pi_1(\lambda^2\mu)$, have already been discussed intuitively and formally in \cref{sec:detecting-ep3-coloured-braid} and \cref{Sec:HomGrp}, respectively.
For three bands, this braid coincides with the universal degree.
Since the twofold and the simple eigenvalue cannot be exchanged, the braids lie in the coloured braid group $\B_{(1,1)}$, which is the pure braid group on two strands.
This group is abelian, $\B_{(1,1)}\cong\Z$, generated by the full twist $A$, in which the two eigenvalues wind once around each other, so that the braid carries no information beyond the degree: an EP$3$ of degree $d$ is surrounded by the braid $A^d$.
The Chern numbers of $\lambda^2\mu$, in contrast, cannot be sourced by EP$3$ points, which as point sources only leave invariants on odd-dimensional spheres.
Neither can they be sourced by the diabolic points $\lambda\lambda\mu$, at which the eigenvector of the simple eigenvalue $\mu$, and with it its Chern number, remains well defined; they are instead sourced by the deeper strata $\lambda^2\lambda$ or $\lambda\lambda\lambda$, at which $\mu$ merges with $\lambda$.
A model hosting a ring of EP$3$s can be constructed by inserting \cref{eq:ep3-ep2-parametrization} into \cref{eq:ArnoldNF}, which gives the family
\begin{align}\label{eq:EP2surfaceFamily}
    H^{\lambda^2\mu}(a) = \mqty(
        0&1&0\\
        0&0&1\\
        2a^3&3a^2&0
    ),\qquad a\in\C,
\end{align}
with eigenvalues $-a$, $-a$ and $2a$, so that it is an EP$2$ for $a\neq0$ and the Jordan block $J_3$ for $a=0$.
Each model below is obtained by choosing a function $a(\bk)$; for a ring of EP$3$s, we take
\begin{align}\label{eq:EP3ringModel}
    H^{\lambda^2\mu}_{\text{EP3}}(\bk) = H^{\lambda^2\mu}\left[a_{\text{EP3}}(\bk)\right],\qquad
    a_{\text{EP3}}(\bk)= k_x^2+k_y^2-\epsilon^2+i k_z,
\end{align}
with $\epsilon\in\R$ nonzero.
The EP$3$ ring and the braid on a loop linking it are illustrated in \cref{fig:ring-reconnection}.
The braid is the full twist, a non-trivial pure braid, so that the ring has universal degree one and is thus pointwise stable.
The ring is, however, not protected against shrinking.
On the ring, $a_{\text{EP3}}=0$ and the operator is the constant Jordan block $J_3$, so that no invariant lives along the ring.
Since $H^{\lambda^2\mu}_{\text{EP3}}$ depends on $\bk$ only through $a_{\text{EP3}}\in\C^\times$ away from the ring, all its Chern numbers vanish, in agreement with numerical evaluation.
Indeed, tuning $-\epsilon^2$ through zero shrinks the ring to a single EP$3$ at the origin, where it disappears.
 
The pointwise degree does not, however, fix the shape of the ring, nor even its topology.
If we instead take
\begin{equation}\label{eq:cassiniModel}
    H^{\lambda^2\mu}_{\text{rec}}(\bk)=H^{\lambda^2\mu}\left[a_{\text{rec}}(\bk)\right],\qquad
    a_{\text{rec}}(\bk) = (k_x^2+k_y^2)^2 - 2c^2(k_x^2-k_y^2) - \eta + ik_z ,
\end{equation}
with $c>0$, the EP$3$s form a single ring with a waist for $\eta>0$, a figure-eight at $\eta=0$, and two rings for $-c^4<\eta<0$, as illustrated in \cref{fig:ring-reconnection}.
The two segments at the waist are antiparallel, so loops linking them in the same sense carry opposite braids, $A$ and $A^{-1}$, and a loop enclosing both carries the trivial braid.
The segments can therefore meet and reconnect, at an ordinary EP$3$ and without a deeper stratum.

As in two bands, a further invariant is measured along a ring itself, in the form of $\pi_1(\lambda^3)=\Z_3$, a quantized Berry phase.
On this ring, $a_{\text{EP3}}=0$, and $H^{\lambda^2\mu}_{\text{EP3}}$ is the constant Jordan block $J_3$, so that its Berry phase is trivial.
A non-trivial torsion invariant is induced by transforming it, when constrained to the ring, as
\begin{align}
    H^{\lambda^3}_{\Z_3}(t)=V(t)\, H^{\lambda^2\mu}_{\text{EP3}}(\bk)\, V(t)^{-1}
\end{align} 
with $V(t)= \diag{(e^{i2\pi t},1,1)}$ and $k_x+ik_y = |\epsilon| e^{i2\pi t}$.
The generalized eigenvectors on the ring take the form
\begin{equation}
    \ket{u_1} = \begin{pmatrix}
        e^{i2\pi t} \\
        0\\0
    \end{pmatrix}, \quad  \ket{u_2} = \begin{pmatrix}
        0\\1 \\
        0
        \end{pmatrix}, \quad  \ket{u_3} = \begin{pmatrix}
        0\\0\\1
        \end{pmatrix}.
\end{equation}
Using \cref{eq:ZnBerry}, these give rise to a non-trivial Berry phase, $\phi = -2\pi/3\mod{2\pi}$, when travelling once around the EP$3$ ring.

\subsubsection{Fragmented Exceptional Points}\label{app:FEP}
Of a previously uninvestigated nature is the FEP stratum $\lambda^2\lambda$, marking a threefold eigenvalue degeneracy split into two distinct Jordan blocks of size two and one, respectively.
In the stratification diagram, it is the first stratum reached by two skeleton arrows, originating from $\lambda^3$ and $\lambda\lambda\mu$.
As a consequence, it has shadows in both of these neighbouring strata.
By restricting its normal slice, $\nslice{\lambda^2\lambda}$ of \cref{eq:FEPslice}, to either neighbouring stratum we obtain each shadow, and the induced invariants, explicitly.

In the normal slice, the diabolic points are given by $z_1=2z_2^2$ and $z_3=z_4=0$.
Parametrizing them by $z_2=2s$, the restricted normal slice is, up to a change of basis,
\begin{equation}
   H^{\lambda\lambda\mu}_{\text{FEP}}(s) = J_2(0)\oplus J_1(0) +  \begin{pmatrix}
        s&0&0\\
        9s^2&s&0\\
        0&0&-2s
    \end{pmatrix},
    \quad s\in\C,
\end{equation}
a diabolic point with twofold eigenvalue $-2s$ and simple eigenvalue $4s$ for every $s\neq0$.
At fixed distance, $s=\text{const}~ e^{i\theta}$, this is a single loop, the shadow $\sh{\lambda^2\lambda,\lambda\lambda\mu}\cong S^1$.
Along it, the twofold and the simple eigenvalue wind once around each other.
Hence, the induced shadow invariant is a coloured braid, the full twist in the pure braid group $\B_{(1,1)}$.
This group being abelian, the braid coincides with the universal degree, similar to the case of EP$3$s in the main text.

The other surrounding stratum, the EP$3$s, lie at $z_1=-z_2^2$ and $z_3z_4=z_2^3$ in the normal slice.
They are parametrized by $(z_2,z_3,z_4)=(uv,u^3,v^3)$, with $(u,v)\in\C^2$, with the identification of points $(u,v)\simeq(\zeta u,\zeta^{-1}v)$ for $\zeta=e^{i2\pi/3}$.
Pulled back to $(u,v)$, the restricted normal slice is captured by
\begin{equation}
    H^{\lambda^3}_{\text{FEP}}(u,v) =
    \begin{pmatrix}
        u v & 1 & 0 \\
        -3u^2v^2 & u v & 2u^3 \\
        4v^3 & 0 & -2u v
    \end{pmatrix},
    \quad (u,v) \in \C^2,
\end{equation}
a single $3\times3$ Jordan block, i.e., an EP$3$, everywhere except at the origin, where it is the FEP.
At fixed distance, $|u|^2+|v|^2=\rho^2$, this is a three-sphere, and with the identification above, the shadow is its quotient $\sh{\lambda^2\lambda,\lambda^3}\cong S^3/\Z_3$.
Its fundamental group, $\pi_1(\sh{\lambda^2\lambda,\lambda^3})=\Z_3$, induces precisely the Berry phase of EP$3$s as shadow invariants, and the loop of EP$3$s used in \cref{sssec:EP3-three-bands} is its generator.
Conceptually, this bears many similarities to the torsion invariant within the $\lambda^2$ stratum of the two-band case, see \cref{tab:2band-invariants}: just as that Berry phase is a shadow invariant of the diabolic point, this one is a shadow invariant of the FEP $\lambda^2\lambda$, the next stratum along the stratification diagram.
The shadow also carries an invariant of $\pi_3(\lambda^3)=\Z$, which we calculate using the generalized eigenvectors
\begin{equation} \label{eq:genevFEP}
\ket{u_3} =
\mqty(
    -\bar u\bar v^2\\
    \bar v\\
    \bar u^2),
\quad 
\ket{u_2} = H^{\lambda^3}_{\text{FEP}}\ket{u_3},
\quad
\ket{u_1} = H^{\lambda^3}_{\text{FEP}}\ket{u_2},
\end{equation}
which form a basis on every sphere around the FEP.
The invariant on the three-sphere of fixed radius $\rho$ is the winding number~\cite{nakaharaGeometryTopologyPhysics2018}
\begin{equation}
W=-\frac{1}{24\pi^2}\int_{S^3_\rho}\Tr[(V^{-1}d V)^3], \quad V = \begin{pmatrix} \ket{u_1},\ket{u_2},\ket{u_3}\end{pmatrix},
\end{equation}
which we numerically evaluate to be $3$.
Since every map from a three-sphere to the shadow lifts to the threefold cover $(u,v)$, whose sphere is that of this model, every sphere around the FEP within the EP$3$s has a winding $W=3k$, with $k\in\Z$.
An FEP of universal degree $d$ wraps its shadow $d$ times, so that $W=3\deg_{\lambda^2\lambda}$.
The value $W=3$ reflects $\deg_{\lambda^2\lambda}=1$, and is not a sign of the FEP splitting into simpler constituents.

Both shadow invariants witness the same universal degree.
Whether they obey further relations, as the Berry phase and the Chern number of a ring do through \cref{eq:parityRule}, remains open, as does the question whether the FEP, through rings of EP$3$s, also sources the Chern numbers of $\lambda^2\mu$, or whether these are sourced only by the 3-diabolic point.
 
\subsubsection{3-Diabolic Points}
Finally, the most degenerate stratum in the three-band case is $\lambda\lambda\lambda$. 
These threefold degeneracies are of codimension sixteen, and they are located on the $\lambda^2\lambda$ stratum, which is itself of real codimension eight; the 3-diabolic points are therefore of codimension eight within $\lambda^2\lambda$. 

It is interesting to consider how the 3-diabolic point is included in the $\lambda^2\lambda$ stratum.
The difference of codimension of the two strata is eight, so that the shadow $\sh{\lambda\lambda\lambda,\lambda^2\lambda}$ is seven-dimensional; but $\pi_7(\lambda^2\lambda)=0$. 
Consequently, 3-diabolic points cannot be enclosed by seven-dimensional spheres in $\lambda^2\lambda$: their seven-dimensional shadow $\sh{\lambda\lambda\lambda,\lambda^2\lambda}$ is not a sphere, and cannot be wrapped by one.
Similar things have been observed in different setups when studying the topological properties associated to diabolic points in systems subject to parity-time symmetry~\cite{yangHomotopySymmetryNonHermitian2024}. 
There, the diabolic points lie on cone-shaped sheets of EP$2$s, which makes the expected $\pi_1$-invariant trivial; they are instead protected by a non-trivial $\pi_0$-valued invariant.
 
Drawing intuition from this cone, we turn to investigate if the 3-diabolic points are protected by any lower-order homotopy groups.
Indeed, this turns out to be the case: 3-diabolic points are protected by the Chern numbers $\pi_2(\lambda^2\lambda)=\Z$ calculated in the surrounding $\lambda^2\lambda$ stratum, as well as by $\pi_3(\lambda^2\lambda)=\Z$.
In generic models with parameter space dimensions between 10 and 15, the Chern number instead lives on extended FEP loci that are forbidden from shrinking, just like exceptional rings with a non-trivial Berry phase.
Given these immensely high dimension requirements, we expect little intuition to be gained from concrete models hosting this exotic degeneracy.

\subsection{Four Bands}
\label{sec:fourbandclassification}
Importantly, much from the observations made in the two- and three-band cases carries over to the four-band case: in agreement with the explanation in \cref{sec:universal-degree}, adding a separate band, $X\mapsto X\mu$, leaves the normal slice of every stratum, and with it its universal degree and its shadows, unchanged.
What may change are the strata in which these shadows lie, and thus the shadow invariants they carry: the quantized Berry phases inherited from three bands are lost, as for the diabolic point in three bands, while the braids may become non-abelian, as they do for the EP$3$s.
The resulting merger of EP$3$s is discussed in \cref{ssec:different-sources}; here, we describe the two deeper strata that appear there, the bi-exceptional points $\lambda^2\mu^2$ and the EP$4$s.

\subsubsection{Bi-Exceptional Points and \texorpdfstring{EP$4$}{EP4}s}
The stratum $\lambda^2\mu^2$ is markedly different from those studied previously in that it is the first situation where both an eigenvalue and an eigenvector part contribute to the fundamental group, respectively as a $\B_2$ braid and a $\Z_2$ torsion group.
The latter is the Berry phase of a single $2\times2$ Jordan block, a shadow invariant of $\lambda^2\mu\mu$, at which one of the two blocks splits, just as the Berry phase in two bands is a shadow invariant of the diabolic point.
Points of $\lambda^2\mu^2$ also occur on the surface of EP$2$s, $\lambda^2\mu\nu$, as EP$2$s of $\mu$ and $\nu$ carrying the exchange $\sigma_{\mu\nu}$, which is their role in the merging of EP$3$s discussed in \cref{ssec:different-sources}.

Merging the two eigenvalues of $\lambda^2\mu^2$ yields an EP$4$, which is also reached from the EP$3$s, $\lambda^3\mu$, and from the EP$2$s, $\lambda^2\mu\nu$.
Its normal slice $\nslice{\lambda^4}$ consists of the companion matrices of traceless quartic polynomials $p(x)$, and restricting it to each of these strata amounts to a factorization of $p$.

Restricted to $\lambda^2\mu^2$, $p(x)=(x^2-w)^2$ with $w\in\C$, and the normal slice is
\begin{equation}
 H^{\lambda^2\mu^2}_{\text{EP4}}(w)=
  \begin{pmatrix}
    0       & 1 & 0  & 0\\
    0       & 0 & 1  & 0\\
    0       & 0 & 0  & 1\\
    -w^{2}  & 0 & 2w & 0
  \end{pmatrix},
  \label{eq:EP4model}
\end{equation}
whose eigenvalues $\pm\sqrt{w}$ each carry a single $2\times2$ Jordan block for $w\neq0$, while for $w=0$ it is the Jordan block $J_4$, the EP$4$.
At fixed distance, $w=\epsilon e^{2\pi it}$, this is a single loop, the shadow $\sh{\lambda^4,\lambda^2\mu^2}\cong S^1$, along which the two Jordan blocks are exchanged. 
The induced shadow invariant is the braid generating of $\B_2$.

Restricted to $\lambda^3\mu$, $p(x)=(x-a)^3(x+3a)$ with $a\in\C$, and at fixed distance, $|a|=\rho$, the shadow $\sh{\lambda^4,\lambda^3\mu}\cong S^1$ is again a loop, along which the threefold eigenvalue $a$ and the simple eigenvalue $-3a$ wind once around each other: the full twist in $\B_{(1,1)}$, which, as for the EP$3$s of three bands, coincides with the universal degree.

Restricted to $\lambda^2\mu\nu$, $p(x)=(x-a)^2(x^2+2ax+b)$ with $(a,b)\in\C^2$, from which the EP$3$s, at $b=-3a^2$, and the bi-exceptional points, at $b=a^2$, are removed.
At fixed distance, these two curves meet the three-sphere in two loops, linked twice, a $(2,4)$ torus link, so that the shadow $\sh{\lambda^4,\lambda^2\mu\nu}$ is the complement of this link in $S^3$, whose fundamental group is $\B_{(1,2)}$.
The EP$4$ thus sources all coloured braids on the surface of EP$2$s, both those of the EP$3$s and the exchange of the bi-exceptional points, which is why it is the common, underlying, source of the merger in \cref{ssec:different-sources}.

Along the EP$4$s themselves, $\pi_1(\lambda^4)=\Z_4$ is the quantized Berry phase.
As for the EP$3$s, this is a shadow invariant of the FEP $\lambda^3\lambda$, the next stratum along the stratification diagram.
A loop of EP$4$s that shrinks onto such an FEP is given by
\begin{equation}
  H_{\Z_4}^{\lambda^4}(t)=
  \begin{pmatrix}
    0 & \delta e^{2\pi i t} & 0 & 0\\
    0 & 0 & 1 & 0\\
    0 & 0 & 0 & 1\\
    0 & 0 & 0 & 0
  \end{pmatrix},
\end{equation}
with $\delta>0$, which collapses onto the FEP $J_1(0)\oplus J_3(0)$ for $\delta\to0$, and along which the generalized eigenvectors are
\begin{equation}
    \ket{u_1} = \begin{pmatrix}
        \delta e^{i2\pi t} \\
        0\\0\\0
    \end{pmatrix}, 
    \quad  \ket{u_2} = \begin{pmatrix}0\\1 \\0\\0\end{pmatrix}, 
    \quad  \ket{u_3} = \begin{pmatrix}0\\0\\1\\0 \end{pmatrix},
    \quad  \ket{u_4} = \begin{pmatrix}0\\0\\0\\1 \end{pmatrix}.
\end{equation}
Again employing \cref{eq:ZnBerry}, the Berry phase along the loop defined by $0\leq t\leq 1$ yields a non-trivial result, $\phi = -\pi/2 \mod 2\pi$, a generator of $\Z_4$.
As in two and three bands, this invariant relies on the number of bands: adding a fifth band sets $\gcd(m_1,\dots,m_q)$ to one, and the $\Z_4$ Berry phase is lost.

\printbibliography
\end{document}